\documentclass{article}
\usepackage{authblk}
\usepackage{graphicx}
\usepackage{amsmath,amssymb}
\usepackage{amsfonts}
\usepackage{bm, bbm, upgreek}
\usepackage{xcolor}
\definecolor{winterteal}{rgb}{0,0.4,0.6}
\usepackage{hyperref}
\hypersetup{
    colorlinks,
    linkcolor={winterteal},
    citecolor={winterteal},
    urlcolor={winterteal}
}
\usepackage{multirow}
\usepackage{booktabs}
\usepackage[
backend=biber,
style=alphabetic,
sorting=ynt,
natbib=true
]{biblatex}
\usepackage{geometry}
\usepackage{array}
\usepackage[section]{placeins}

\DeclareSourcemap{
  \maps[datatype=bibtex]{
    \map{
      \step[fieldset=abstract, null]
      \step[fieldset=issn, null]
      \step[fieldsource=doi, match=\regexp{\Ahttps?://(dx\.)?doi\.org/}, replace={}]
      \step[fieldsource=edition, match=\regexp{\A(\d+)(st|nd|rd|th)\Z}, replace=\regexp{$1}]
      \step[fieldsource=edition, match=\regexp{\A([A-Za-z]+)\Z}, replace=\regexp{$1\x20ed.}]
      \step[fieldsource=title, match=\regexp{:\s+([A-Z])}, replace=\regexp{:\x20\{$1\}}]
    }
    \map{
      \step[fieldsource=doi, final]
      \step[fieldset=url, null]
    }
  }
}
\DeclareFieldFormat[article,inbook,incollection,inproceedings,patent,thesis,unpublished]{titlecase}{\ifcurrentfield{title}{\MakeSentenceCase{#1}}{#1}}

\AtBeginDocument{\setlength{\cmidrulewidth}{0.4pt}\setlength{\aboverulesep}{2pt}\setlength{\belowrulesep}{2pt}\setlength{\cmidrulekern}{3pt}}
\makeatletter\def\fps@table{htbp}\makeatother

\makeatletter
\newcounter{savesecnumdepth}

\newcommand{\backsection}[2][\backsectionname]{\begingroup\par\small
  \setcounter{savesecnumdepth}{\value{secnumdepth}}%
  \setcounter{secnumdepth}{0}%
  \vskip6pt\noindent\textbf{#1.} #2\par
  \setcounter{secnumdepth}{\value{savesecnumdepth}}%
  \endgroup}
\makeatother

\newcommand\Nus{\mbox{\textit{Nu}}}
\newcommand\Pen{\mbox{\textit{Pe}}}
\newcommand\bnabla{\boldsymbol{\nabla}}
\newcommand\upi{\pi}
\DeclareMathAlphabet\mathsfbi{OT1}{lmss}{bx}{sl}
\renewcommand\Delta{\varDelta}
\renewcommand\Phi{\varPhi}
\renewcommand\Psi{\varPsi}
\renewcommand\Omega{\varOmega}

\makeatletter
\AfterEndEnvironment{abstract}{\setlength{\parskip}{\baselineskip}}
\g@addto@macro\@floatboxreset{\setlength{\parskip}{0pt}}
\g@addto@macro\@afterheading{\vskip-\parskip}
\renewcommand\section{\@startsection{section}{1}{\z@}{-\dimexpr 3.5ex-\baselineskip\relax \@plus -1ex \@minus -.2ex}{2.3ex \@plus .2ex}{\normalfont\Large\bfseries}}
\renewcommand\subsection{\@startsection{subsection}{2}{\z@}{-\dimexpr 3.25ex-\baselineskip\relax \@plus -1ex \@minus -.2ex}{1.5ex \@plus .2ex}{\normalfont\large\bfseries}}
\renewcommand\subsubsection{\@startsection{subsubsection}{3}{\z@}{-\dimexpr 3.25ex-\baselineskip\relax \@plus -1ex \@minus -.2ex}{1.5ex \@plus .2ex}{\normalfont\normalsize\bfseries}}
\makeatother
\title{Simultaneous optimization of fluid flows and wall shapes for heat transfer enhancement in channels}
\author[1]{Shivani Prabala \thanks{sprabala@umich.edu}}
\author[1]{Silas Alben \thanks{alben@umich.edu}}
\affil[1]{Department of Mathematics, University of Michigan, Ann Arbor, MI 48109, USA}
\date{}

\begin{document}

\maketitle
\begin{abstract}
We optimize steady, incompressible, two-dimensional fluid flows in channels, together with the shapes of the channel walls, to enhance convective heat transfer. Both walls are hot, and cold fluid is pumped through the channel at a fixed input power, $\Pen^{2}$, where the P\'eclet number $\Pen$ measures heat transport by advection relative to thermal diffusion. Over $\Pen = 10^{2}$--$10^{6}$, we maximize $\Nus_{\mathrm{v}}$, the heat carried out of the channel by the flow. We use two constructions for the walls, Chebyshev-based sinusoidal walls whose lower-wall position and channel height are bounded using $A_{\mathrm{max}}$ (Construction 1), and B-spline walls confined to the bounding box of an optimum of Construction 1 (Construction 2). At low $\Pen$ the optimal channels are straight or sloping, and at higher $\Pen$ they wind up and down with decreasing wavelength. We give scaling laws in $\Pen$ for the mean channel widths, the wavelengths, and the total wall lengths of the optima. For Construction 1, $\Nus_{\mathrm{v}} \propto A_{\mathrm{max}}^{0.25}\Pen^{0.49}$. Construction 2 follows nearly the same scaling, with $\Nus_{\mathrm{v}}$ up to 19\% larger than that of Construction 1 in the same box. Our results provide idealized wall and flow designs that serve as benchmarks for enhancing heat transport in cooling channels.
\end{abstract}

\section{Introduction}
\label{SectionIntro}
The rapid growth of high-performance computing, artificial intelligence (AI), and cloud-based services has greatly increased the heat generated by data centers \citep{HABIBIKHALAJ20171165}. Modern AI chips now produce more heat than air cooling alone can remove, which has driven a transition toward liquid cooling \citep{AZARIFAR2024123112}. In direct-to-chip cooling, coolant flows through small channels inside a cold plate mounted on the processor \citep{HEYDARI2024122122}. Microchannels etched into the chip itself were introduced by \citet{TuckermanPease1981}, and designing them together with the electronics has increased the heat removed per unit pumping power fifty-fold over straight microchannels \citep{vanErp2020}. Computational optimization of the channel geometry has improved heat exchangers while limiting the pressure drop \citep{zhang2025dualms}. Here we optimize both the wall shape and the flow to maximize the convective heat transfer at a given pumping power.

In laminar channel flow, heat transfer is often limited by the thermal boundary layers along the walls \citep{ShahLondon1978}, which a change of wall shape can thin or interrupt through separation, recirculation, and mixing \citep{WebbKim2005, Bergles2002, Manglik2003}. In experiments, vortices fill the furrows of a wavy channel above a critical Reynolds number \citep{Stephanoff1980} and a wavy wall traps slowly recirculating fluid in its troughs in steady laminar flow \citep{Nishimura1984}. The onset of mixing between two sinusoidal walls coincides with a large increase in the local heat transfer \citep{Rush1999}. The enhanced heat transfer and pressure drop due to corrugation of channels were studied by \citet{Elshafei2010} and \citet{Pehlivan2013}.

In analytical solutions for steady laminar flow in channels and tubes with sinusoidal walls, the mean Nusselt number stays close to the straight-channel value except at the largest Reynolds number and amplitude, where the dissipation increases sharply \citep{chow1972laminar, chow1973heat}, and in computations the flow in a furrowed channel forms a vortex in each furrow above a critical Reynolds number \citep{Sobey1980}. Unsteady flow can also enhance heat transfer \citep{WebbKim2005,wang2025vortices,alben2025enhancing}. Resonant forcing of the flow in a grooved channel can roughly double the Nusselt number \citep{Ghaddar1986}, while self-sustained oscillations in communicating channels can increase the heat transfer to nearly three times that of a flat channel at the same pumping power \citep{AmonMikic1990}. Oscillations in periodic wavy passages can replace the fluid near the walls with fluid from the core \citep{WangVanka1995}. Others have varied the Reynolds number, amplitude, wavelength, spacing, and phase of prescribed wavy walls \citep{WangChen2002, ZhangKunduManglik2004, Bahaidarah02032005, Bahaidarah2007, Castelloes2010}, the Prandtl number \citep{MehtaPati2020}, and the flow regime \citep{Esfandiary2025}. \citet{KimKim2004} optimized the shape of ribs in a turbulent channel, and \citet{Fabbri2000} optimized the shape of a corrugated wall for a fixed wall volume and pressure drop, obtaining up to $30\%$ more heat transfer than with the best flat wall of the same volume.
For parallel plates cooled by laminar forced convection, there is an optimal plate spacing at a fixed pressure drop \citep{BejanSciubba1992} or pumping power \citep{MereuSciubbaBejan1993}. Topology optimization, which optimizes the interface between fluid and solid for a flow that obeys its governing equations, has also been applied to conjugate heat transfer \citep{AlexandersenAndreasen2020}.

In three dimensions, secondary flows can enhance heat transfer through longitudinal vortices over corrugated walls \citep{GoldsteinSparrow1977}, Dean vortices in curved and wavy channels \citep{ChengAkiyama1970, Sui2012}, and helical vortices in the troughs of wavy-plate fins \citep{Manglik2005}. Ribbed channels and wavy channels of finite width have been studied \citep{Sato1992, Comini2003}. The induced vortices increase the viscous dissipation, which motivates optimizing the wall shape and the flow together at a fixed power.

In many of these studies, the wall shape belongs to a prescribed family with a small number of parameters. A separate line of work treats the flow itself as the optimized quantity, requiring only that it be incompressible and have a fixed viscous power, written $\Pen^{2}$ in dimensionless form, which defines a P\'eclet number $\Pen$. For this ``wall-to-wall'' optimal transport problem between a hot and a cold wall \citep{Hassanzadeh2014}, the Nusselt number increases no faster than $\Pen^{2/3}$, a rate that branching flows reach up to logarithms \citep{TobascoDoering2017}, and steady optima have been computed in two \citep{Souza2020, Alben2023} and three dimensions \citep{Motoki2018}, and for cooling in other two-dimensional geometries \citep{Alben2017JFM}. In steady Rayleigh--B\'enard convection between no-slip walls, the rolls whose horizontal period maximizes the heat transport become narrower as the Rayleigh number increases, and they transport more heat than turbulent convection at comparable parameters \citep{WenGoluskinDoering2022}. Wall shape can also change how heat transfer scales. Sinusoidal roughness can bring Rayleigh--B\'enard convection close to the ``ultimate regime'' \citep{Toppaladoddi2017}, though the scaling returns to nearly the classical one at larger Rayleigh numbers \citep{Zhu2017}. For a channel with two hot walls and a cold throughflow, \citet{Alben2017} found nearly unidirectional optimal flows with $\Nus \sim \Pen^{2/5}$, against $\Pen^{1/3}$ for Poiseuille flow, and unsteady perturbations of optimal unidirectional flows increase $\Nus$ by up to $56\%$ at the same average power \citep{AlbenPrabalaGodek2024}.

\citet{Alben_2024} optimized wall shapes and steady flows together for the heat transfer between two walls at different temperatures, and found that above a critical P\'eclet number non-flat walls outperform flat ones, with $\Nus \sim \Pen^{2/3}$. In flows through straight channels at a fixed power, we found optimal flows with finger-like structures that increase the area of contact between hot and cold fluid \citep{PrabalaAlben2026}. Here we optimize the wall shapes and the steady flow together for flow through a channel heated by two sidewalls, to our knowledge for the first time. We use two constructions of the walls, Chebyshev series composed with a sine function, which bounds the walls by a maximum amplitude $A_{\mathrm{max}}$ (Construction 1), and shapes given by B-splines that vary freely within the bounding box of an optimum of Construction 1 (Construction 2). We find that narrow, winding channels enhance heat transport, with further gains from the wider range of shapes allowed by Construction 2. The resulting shapes and flows provide idealized benchmarks for channel design.
\section{Model}
\label{SectionFormulation}
\subsection{Governing equations and boundary conditions}
\label{SectionIII}

\begin{figure}[!ht]
    \centering
    \includegraphics[width=\linewidth]{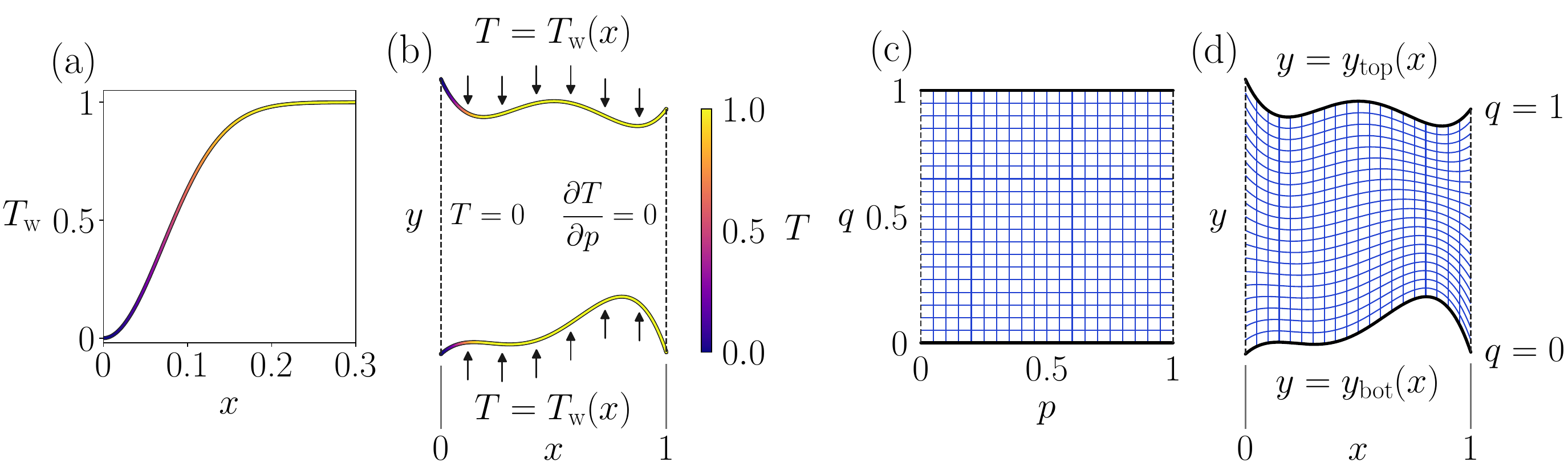} 
    \caption{(\textit{a}) The wall temperature $T_{\mathrm{w}}(x) = 1 - \mathrm{e}^{-x^{2}/\delta^{2}}$, with $\delta = 0.1$, plotted near the inlet ($x = 0$). (\textit{b}) The boundary conditions on a sample channel: $T = 0$ at the inlet, $T = T_{\mathrm{w}}(x)$ on the walls, and $\partial T/\partial p = 0$ at the outlet. (\textit{c}) The coordinates $(p, q)$ of \eqref{eq:pq}, with lines of constant $p$ and of constant $q$ at intervals of 0.05, and (\textit{d}) the same lines in the channel of (\textit{b}), where the walls are the lines $q = 0$ and $q = 1$, and the dashed lines at the inlet and the outlet are $p = 0$ and $p = 1$.}
    \label{fig:bc}
\end{figure}

We optimize steady, incompressible flows together with the wall shapes of a two-dimensional channel (figure~\ref{fig:bc}). Lengths are scaled by the horizontal length of the channel, $L_x$, so the inlet and the outlet are at $x = 0$ and $x = 1$. The fluid occupies the region $\Omega$ between the lower wall $y = y_{\mathrm{bot}}(x)$ and the upper wall $y = y_{\mathrm{top}}(x)$, and the local height of the channel is $H(x) = y_{\mathrm{top}}(x) - y_{\mathrm{bot}}(x) > 0$. We use the coordinates
\begin{equation}
    p = x, \qquad q = \frac{y - y_{\mathrm{bot}}(x)}{H(x)},
    \label{eq:pq}
\end{equation}
which map $\Omega$ onto the unit square, with the lower and upper walls at $q = 0$ and $q = 1$ and the inlet and outlet at $p = 0$ and $p = 1$, respectively (figure~\ref{fig:bc}(\textit{c},\,\textit{d})).

The fluid temperature field $T(x,y)$ satisfies the steady advection--diffusion equation
\begin{equation}
    \boldsymbol{u} \boldsymbol{\cdot} \bnabla T - \kappa \nabla^2 T = 0,
    \label{eqn:adv-diff}
\end{equation}
where $\boldsymbol{u} = (u,v)$ is the fluid velocity and $\kappa$ the thermal diffusivity. The boundary conditions (figure~\ref{fig:bc}(\textit{b})) are $T=0$ at the inlet, $T=T_{\mathrm{w}}(x)$, defined below, on both walls, and $\partial T/\partial p=0$ at the outlet. Temperature is scaled so that it is 0 at the inlet and 1 on the walls away from the inlet ($x \gg \delta$), and velocity is scaled by $\kappa/L_x$, so that \eqref{eqn:adv-diff} is dimensionless with $\kappa=1$.

The outflow condition sets the derivative of $T$ to zero along lines of constant $q$ at the outlet, which are the streamlines of the flow at the outlet, as we will explain. Thus the outlet temperature is that of the fluid just upstream. The lines of constant $q$ are not horizontal where the walls have nonzero slope. By the chain rule, at the outlet,
\begin{equation}
    \frac{\partial T}{\partial p} = \frac{\partial T}{\partial x} + \big(y_{\mathrm{bot}}'(1) + q\,H'(1)\big)\frac{\partial T}{\partial y}.
\end{equation}
When the walls have nonzero slope at $x = 1$, $\partial T/\partial x$ may be nonzero even though $\partial T/\partial p = 0$. Heat can therefore be conducted through the outlet, as well as convected by the flow. This term will be called $\Nus_{\mathrm{out}}$ in the heat balance \eqref{eq:heat-balance} below, and it comes from conduction across the outlet. The outflow condition neglects only conduction along the streamlines, which is weak compared with advection at large $\Pen$.  
When the walls are horizontal at the outlet, the outflow condition is $\partial T/\partial x = 0$, which \citet{Papanastasiou1992} compare with other outflow conditions and which we used for straight channels \citep{PrabalaAlben2026}.

The wall temperature profile is prescribed as
\begin{equation}
T_{\mathrm{w}}(x) = 1 - \exp\!\left(-\frac{x^2}{\delta^2}\right),
\end{equation}
where $\delta = 0.1$ smooths the jump in temperature at the corners where the inlet meets the walls.
\subsubsection{Energy dissipation for viscous flow}
The viscous power, the rate at which the flow dissipates energy, is $\mathcal{P} = 2 \mu L_z \iint e_{ij}^2 \, \mathrm{d}x \, \mathrm{d}y$, where $\mu$ is the dynamic viscosity, $L_z$ is the width of the domain normal to the plane, and $e_{ij} = \frac{1}{2} (\partial_i u_j + \partial_j u_i)$ is the strain-rate tensor \citep{acheson1990elementary}. We write the velocity in terms of a stream function $\psi(x, y)$, $u = \partial_y \psi$ and $v = -\partial_x \psi$, so that the flow is incompressible. Scaling the power by $\mu L_z \kappa^2 / L_x^2$ then gives the dimensionless power
\begin{equation}
    \mathcal{P}[\psi] = \iint_{\Omega} \Big[ \big(\partial_{xx}\psi - \partial_{yy}\psi\big)^{2} + 4\big(\partial_{xy}\psi\big)^{2} \Big]\, \mathrm{d}x\, \mathrm{d}y.
    \label{eq:power-psi}
\end{equation}

\subsection{Stream function}
\label{SectionIV}
The stream function is defined in the $(p,q)$ coordinates so that it satisfies the no-slip conditions on the walls, $q=0$ and $q=1$, for any wall shape. Before normalization it is $\psi = \psi_1 + \psi_2$. The first part is Poiseuille flow along the channel,
\begin{equation}
    \psi_1(q) = \psi_{\text{top,min}} \left(3q^2 - 2q^3 \right),
\end{equation}
where the constant $\psi_{\text{top,min}}$ sets the strength of this base flow. The second is a combination of Chebyshev polynomials in $p$ and $q$ whose coefficients $B_{jk}$ are optimized,
\begin{equation}
    \psi_2(p, q) = \left[ \sum_{j=1}^{M_{2}} \sum_{k=1}^{N_{2}} B_{jk} P_j(p) Q_k(q) \right] \left(1 - \mathrm{e}^{-\frac{p^4}{\delta^4}}\right),
    \label{eq:psi2}
\end{equation}
with $M_{2}$ and $N_{2}$ modes in $p$ and $q$. As defined in appendix B of \citet{Alben2023}, each $P_j$ is a combination of the Chebyshev polynomials $C_1,\ldots,C_{j+4}$ of \S~\ref{SectionWallShape} that vanishes, with its first derivative, at the inlet and the outlet (figure~\ref{fig:bases-cheb}(\textit{b})), and each $Q_k$ vanishes, with its first derivative, on the walls. Thus $\psi$ obeys the no-slip conditions on the walls and matches the Poiseuille flow part, $\psi_1$, at the inlet and the outlet. The last factor of \eqref{eq:psi2} keeps the flow close to Poiseuille flow where $T_{\mathrm{w}}$ increases, which keeps the optimizer from placing eddies close to the inlet \citep{PrabalaAlben2026}.

We fix the viscous power by normalizing $\psi$. Multiplying $\psi$ by a constant $c$ multiplies its power \eqref{eq:power-psi} by $c^{2}$,
so the stream function
\begin{equation}
    \Psi = \frac{\Pen\,\psi}{\sqrt{\mathcal{P}[\psi]}}
    \label{eq:psi-normalized}
\end{equation}
has exactly the power $\Pen^{2}$ for every shape of the walls and every choice of the coefficients $B_{jk}$. Note that, at the outlet, $ \partial_p \psi = \partial_p \Psi = 0$. Thus, at the outlet, the lines of constant $q$ are indeed streamlines, as was mentioned when we described the convective $\partial_p T = 0$ condition there.

\subsection{Wall shape}
\label{SectionWallShape}
\subsubsection{Construction 1: Chebyshev-based sinusoidal wall profiles}
\label{SectionConstruction1}
\begin{figure}[!ht]
    \centering
    \includegraphics[width=\linewidth]{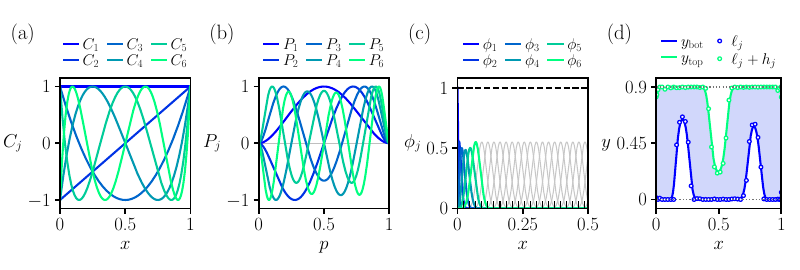}
    \caption{(\textit{a}) The first six wall modes of Construction 1, the Chebyshev polynomials $C_j(x)$ of degree $j - 1$ on $0 \le x \le 1$. (\textit{b}) The first six flow modes $P_j(p)$ along the channel \eqref{eq:psi2}, each scaled so that its largest absolute value is 1. Each $P_j$ is a polynomial of degree $j + 3$ that is zero, with zero slope, at the inlet and the outlet, and the modes $Q_k(q)$ across the channel are the same polynomials in $q$, zero with zero slope at the walls. (\textit{c}) The $K = 48$ B-splines $\phi_j(x)$ from which the walls of Construction 2 are built, polynomials of degree five between the knots (ticks on the $x$-axis). Only $0 \le x \le 1/2$ is shown, since the basis is symmetric about $x = 1/2$. The first six are in color and the others are in gray. Their sum (dashed) is 1 at every $x$. (\textit{d}) The walls of the optimum of Construction 2 at $A_{\mathrm{max}} = 0.2$ and $\Pen = 10^{4}$ (figure~\ref{fig:c2-stream-a}(\textit{a}3)), drawn to scale in its box $0 \le y \le H_{\mathrm{box}} = 0.900$ (dotted). The circles are the coefficients $\ell_j$ of the lower wall and $\ell_j + h_j$ of the upper wall, each plotted at the mean of the five inner knots of its B-spline $\phi_j$.}
    \label{fig:bases-cheb}
    \label{fig:bases-bspline}
\end{figure}

The lower wall $y_{\mathrm{bot}}(x)$ and the channel height $H(x)$ are set by two vectors of coefficients, $\boldsymbol{A}_{1} = [a_{11}, \ldots,\allowbreak a_{1,M_{0} + 1}]$ and $\boldsymbol{A}_{2} = [a_{21}, \ldots, a_{2,M_{0} + 1}]$:
\begin{gather}
    y_{\mathrm{bot}}(x) = A_{\mathrm{max}} \sin(b_{1}(x)), \hspace{0.2 in} b_{1}(x) = \sum\limits_{j = 1}^{M_{0} + 1} a_{1j}C_{j}(x),
    \label{eq:ybot} \\
    H(x) = H_{\mathrm{min}} + A_{\mathrm{max}} (1 + \sin(b_{2}(x))), \hspace{0.2 in} b_{2}(x) = \sum\limits_{j = 1}^{M_{0} + 1} a_{2j}C_{j}(x),
    \label{eq:H}
\end{gather}
and $y_{\mathrm{top}} = y_{\mathrm{bot}} + H$. Here $A_{\mathrm{max}}$ is the largest amplitude of the lower wall, $H_{\mathrm{min}} = \max\{0.1, 0.1A_{\mathrm{max}}\}$ is the smallest allowed height of the channel, and $C_{j}(x)$ is the Chebyshev polynomial of the first kind of degree $j-1$, rescaled from $[-1, 1]$ to $0 \le x \le 1$ (figure~\ref{fig:bases-cheb}(\textit{a},\,\textit{b}) shows the first several wall modes $C_j$ and flow modes $P_j$). Each sum has $M_0 + 1$ terms, the constant $C_1$, and then $M_0$ modes that vary with $x$. Unlike the flow modes, the wall modes are not constrained at the ends of the channel, so the walls may meet the inlet and the outlet with nonzero height and slope. The sines give the following bounds:
\begin{equation}
    -A_{\mathrm{max}} \le y_{\mathrm{bot}}(x) \le A_{\mathrm{max}}, \quad
    H_{\mathrm{min}} \le H(x) \le H_{\mathrm{min}} + 2A_{\mathrm{max}},
    \label{eq:sine-bounds}
\end{equation}
so the channel lies in the box $-A_{\mathrm{max}} \le y \le 3A_{\mathrm{max}} + H_{\mathrm{min}}$, of height $4A_{\mathrm{max}} + H_{\mathrm{min}}$.

\subsubsection{Construction 2: box-confined B-spline walls}
\label{SectionConstruction2}

Construction 1 limits the wall shapes in two specific ways. The lower wall stays in the lower half of the box, and the channel height cannot exceed $H_{\mathrm{min}} + 2A_{\mathrm{max}}$, about half the box, so only a relatively wide channel, with height equal to about half the box, can reach the top of the box. Construction 2 constrains the channel to lie within the same box, but allows for a wider range of shapes, including narrow channels that reach the top of the box. For an optimum of Construction 1, let
\begin{equation}
    H_{\mathrm{box}} = \max_{x} y_{\mathrm{top}}(x) - \min_{x} y_{\mathrm{bot}}(x)
    \label{eq:Hbox}
\end{equation}
be the height of its bounding box. In Construction 2 both walls lie in the strip $0 \le y \le H_{\mathrm{box}}$, which is this bounding box up to a vertical shift, and the channel height keeps the floor $H \ge H_{\mathrm{min}}$. Otherwise the walls are free. To impose these limits exactly, we write the lower wall and the channel height as sums of B-splines,
\begin{equation}
    y_{\mathrm{bot}}(x) = \sum_{j=1}^{K} \ell_{j}\,\phi_{j}(x), \qquad
    H(x) = \sum_{j=1}^{K} h_{j}\,\phi_{j}(x), \qquad
    y_{\mathrm{top}}(x) = y_{\mathrm{bot}}(x) + H(x),
    \label{eq:spline-walls}
\end{equation}
where $\phi_1, \ldots, \phi_K$ ($K = 48$) are quintic B-splines on $0 \le x \le 1$ \citep{deBoor2001}, with interior knots at $x = k/43$, $k = 1, \ldots, 42$, and six-fold knots at $x = 0$ and $x = 1$. Each $\phi_j$ is nonzero only on an interval of length at most $6/43$, so each coefficient changes the walls locally. As in Construction 1, sine functions impose the bounds. With two variables $\sigma_j$ and $\tau_j$ for each $j$ ($2K = 96$ in all), the coefficients are
\begin{equation}
    h_{j} = H_{\mathrm{min}} + (H_{\mathrm{box}} - H_{\mathrm{min}})\,\frac{1 + \sin\sigma_{j}}{2}, \qquad
    \ell_{j} = (H_{\mathrm{box}} - h_{j})\,\frac{1 + \sin\tau_{j}}{2}.
    \label{eq:box-variables}
\end{equation}
Since $\sin\sigma_j$ and $\sin\tau_j$ lie between $-1$ and $1$, $h_j$ lies between $H_{\mathrm{min}}$ and the full height of the box, and $\ell_j$ between 0 and the height that remains, $H_{\mathrm{box}} - h_j$, so the channel can be anywhere in the box. Hence $0 \le \ell_j \le \ell_j + h_j \le H_{\mathrm{box}}$ and $h_j \ge H_{\mathrm{min}}$ for every $j$, and since the B-splines are nonnegative and sum to one at every $x$, the walls obey the same bounds,
\begin{equation}
    0 \le y_{\mathrm{bot}}(x) \le y_{\mathrm{top}}(x) \le H_{\mathrm{box}}, \qquad
    H(x) \ge H_{\mathrm{min}}, \qquad 0 \le x \le 1.
    \label{eq:box-bounds}
\end{equation}
Figure~\ref{fig:bases-bspline}(\textit{c},\,\textit{d}) shows the B-splines and, for one optimum, how the walls follow their coefficients.

For each $\Pen$ from $10^{2}$ to $10^{6}$, Construction 2 is optimized in the boxes of four optima of Construction 1 in table~\ref{tab:best-nuv}, those at $A_{\mathrm{max}} = 0.2$, 0.4, 0.8, and 1.6, with the same floor $H_{\mathrm{min}}$ (appendix~\ref{AppendixRunsC2} gives the details). For comparison with Construction 1, each optimum of Construction 2 is labeled by $A_{\mathrm{max}}$, which defines its box height rather than the allowed amplitudes of its walls, as for Construction 1. 

\subsection{Objective function}
\label{SectionObjective}
The total heat that enters the fluid from the hot walls is the Nusselt number
\begin{equation}
    \Nus = \int_{\mathrm{walls}} \frac{\partial T}{\partial n}\, \mathrm{d}s,
\end{equation}
where $n$ is the distance normal to the walls, positive in the direction out of the fluid, 
and $s$ is the arc length along the walls. Since the problem is steady, this heat must leave the channel either with the flow at the outlet or by conduction through the inlet and the outlet. 
 Integrating \eqref{eqn:adv-diff} over $\Omega$ and applying the divergence theorem with the boundary conditions gives
\begin{equation}
\begin{aligned}
    &\underbrace{\int_{y_{\mathrm{bot}}(0)}^{y_{\mathrm{top}}(0)} \partial_{x} T\, \mathrm{d}y}_{\Nus_{\mathrm{in}}}
    + \underbrace{\int_{y_{\mathrm{bot}}(1)}^{y_{\mathrm{top}}(1)} T\, \partial_{y}\Psi\, \mathrm{d}y}_{\Nus_{\mathrm{v}}}
    \underbrace{-\int_{y_{\mathrm{bot}}(1)}^{y_{\mathrm{top}}(1)} \partial_{x} T\, \mathrm{d}y}_{\Nus_{\mathrm{out}}}
   - \underbrace{\int_{\mathrm{walls}} \frac{\partial T}{\partial n}\, \mathrm{d}s}_{\Nus} = 0,
\end{aligned}
\end{equation}
or equivalently,
\begin{equation}
    \Nus = \Nus_{\mathrm{in}} + \Nus_{\mathrm{v}} + \Nus_{\mathrm{out}},
    \label{eq:heat-balance}
\end{equation}
where $\Nus_{\mathrm{v}}$ is the heat carried out of the channel by the flow, and
$\Nus_{\mathrm{in}}$ and $\Nus_{\mathrm{out}}$ are the signed outward conductive heat fluxes through the inlet and the outlet. The outlet term vanishes when the walls are horizontal at $x = 1$. Most optima have sloped walls there, and in most of them $\Nus_{\mathrm{out}} < 0$, indicating that heat is conducted in through the outlet. Over the 168 optima of Construction 1 at $\Pen \le 10^{5}$, one for each $A_{\mathrm{max}}$, $M_0$, and $\Pen$, the magnitude of $\Nus_{\mathrm{out}}$ has a median of $6\%$ of $\Nus_{\mathrm{v}}$
and is at most $32\%$. For the optima of Construction 2 it is larger (\S~\ref{SectionBoxGain}). In preliminary optimizations, maximizing $\Nus$ often produced channels with highly pinched regions, in which the flow was nearly stagnant and heat was mainly transported by diffusion to the inlet boundary. This would heat the nearly stagnant fluid there, so such cases are not modeled well by our $T = 0$ inlet boundary condition, which assumes a substantial flow through the channel. 
We therefore instead maximize the heat carried out of the channel by the flow,
\begin{equation}
\Nus_{\mathrm{v}} = \int_{y_{\mathrm{bot}}(1)}^{y_{\mathrm{top}}(1)} T\,\partial_y \Psi \, \mathrm{d}y,
\label{eq:Nuv}
\end{equation}
which is small for spurious optima with nearly stagnant flow.

\section{Numerical method}
\label{SectionSineNumerics}
We solve \eqref{eqn:adv-diff} for $T$ by finite differences on a mapped mesh, compute the gradient of $\Nus_{\mathrm{v}}$ with respect to the walls and the flow by the adjoint method, and optimize with a quasi-Newton algorithm from several starting designs.

\subsection{Coordinate mapping and non-uniform mesh}
\label{SectionII}

To handle different wall shapes, we solve the equations on the square computational domain $(p,q)\in[0,1]\times[0,1]$. The map 
\begin{equation}
    x = p,
    \qquad
    y = y_{\mathrm{bot}}(p) + q H(p),
    \label{eq:mapping}
\end{equation}
takes this square onto the channel $\Omega$ (figure~\ref{fig:bc}(\textit{c},\,\textit{d})). The map is one-to-one since $H(x)\ge H_{\mathrm{min}} > 0$ in both constructions. Derivatives with respect to $x$ and $y$ follow from derivatives with respect to $p$ and $q$ by the chain rule applied to \eqref{eq:pq}, 
 for which $\partial p/\partial x = 1$, $\partial p/\partial y = 0$, $\partial q/\partial x = -\big(y_{\mathrm{bot}}'(p) + q\,H'(p)\big)/H(p)$, and $\partial q/\partial y = 1/H(p)$, so that
\begin{equation}
    \frac{\partial}{\partial x} = \frac{\partial}{\partial p} - \frac{y_{\mathrm{bot}}'(p) + q\,H'(p)}{H(p)}\,\frac{\partial}{\partial q},
    \qquad
    \frac{\partial}{\partial y} = \frac{1}{H(p)}\,\frac{\partial}{\partial q}.
    \label{eq:chain-xy}
\end{equation}
The advection and diffusion operators can thus be written in the $(p,q)$ coordinates. Through the chain rule, these operators depend on the walls as well as on the flow.
\begin{figure}[!ht]
    \centering
    \includegraphics[width=\linewidth]{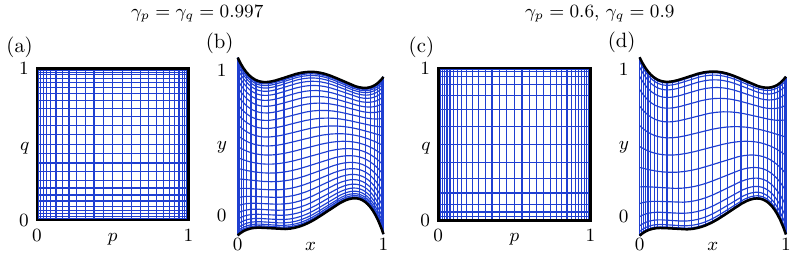}
    \caption{The two non-uniform meshes \eqref{eq:stretch}, (\textit{a},\,\textit{c}) in the computational coordinates $(p,q)$ and (\textit{b},\,\textit{d}) mapped to the channel of figure~\ref{fig:bc}(\textit{b}). Panels (\textit{a},\,\textit{b}) show that of the second-order finite differences, with $\gamma_{p} = \gamma_{q} = 0.997$, and (\textit{c},\,\textit{d}) that of the fourth-order finite differences, with $\gamma_{p} = 0.6$ and $\gamma_{q} = 0.9$, drawn with $m = n = 32$ and $(m, n) = (32, 16)$, respectively, so that the lines can be seen.}
    \label{fig:comp-domain}
\end{figure}

We use a structured, non-uniform mesh (figure~\ref{fig:comp-domain}), as in \citet{PrabalaAlben2026}, to resolve the gradients near the walls. A sinusoidal term clusters the points of a uniform mesh near the boundaries,
\begin{equation}
    p_{i} = p_{\mathrm{uniform},i} - \frac{\gamma_{p}}{2\upi}\sin(2\upi p_{\mathrm{uniform},i}),
    \qquad
    q_{j} = q_{\mathrm{uniform},j} - \frac{\gamma_{q}}{2\upi}\sin(2\upi q_{\mathrm{uniform},j}),
    \label{eq:stretch}
\end{equation}
where $p_{\mathrm{uniform},i} = i/m$, $i = 0, \ldots, m$, and $q_{\mathrm{uniform},j} = j/n$, $j = 0, \ldots, n$, and the factors $\gamma_{p}$ and $\gamma_{q}$ set the amount of stretching. The mesh has $m + 1$ points along the channel and $n + 1$ across it, and we call it an $m \times n$ mesh.

For Construction 1 at $\Pen \le 10^{5}$ we take $\gamma_{p} = \gamma_{q} = 0.997$ and second-order finite differences, with three-point stencils for first derivatives and four-point stencils for second derivatives, with $m = n = 256$ at $\Pen \le 10^{3.5}$ and $m = n = 384$ at $\Pen = 10^{4}$--$10^{5}$. At $\Pen = 10^{5.5}$ and $10^{6}$, where the channels are narrower, we use fourth-order finite differences with $\gamma_{p} = 0.6$ and $\gamma_{q} = 0.9$, on meshes with $m \times n = 448 \times 224$ and $512 \times 256$ (appendix~\ref{AppendixSine}). For Construction 2 we use these fourth-order finite differences at every $\Pen$, with $m \times n = 192 \times 96$ at $\Pen \le 10^{3}$, $256 \times 128$ at $\Pen = 10^{3.5}$ and $10^{4}$, $320 \times 160$ at $10^{4.5}$, $384 \times 192$ at $10^{5}$, $448 \times 224$ at $10^{5.5}$, and $512 \times 256$ at $10^{6}$.

We re-evaluate each optimum on finer meshes, by solving for $T$ again with its walls and flow held fixed, and keep only those that are well resolved (appendices~\ref{AppendixSineMeshes} and~\ref{AppendixBoxMeshes}). 
From the optimization mesh to the finest mesh, $\Nus_{\mathrm{v}}$ changes by at most $1.0\%$ for Construction 1 and $0.082\%$ for Construction 2. Where we use the fourth-order finite differences, we report $\Nus_{\mathrm{v}}$ on a finer mesh than that of the optimization.

\subsection{Computing the gradient of \texorpdfstring{$\Nus_{\mathrm{v}}$}{Nu\_v} using the adjoint method}
\label{SectionAdjoint}

We compute the gradient of $\Nus_{\mathrm{v}}$ with respect to the design variables by the adjoint method \citep{martins2021engineering}, first for Construction 1 and then for Construction 2. For Construction 1 the design variables are the wall coefficients $\boldsymbol{A}_1$ and $\boldsymbol{A}_2$ and the flow coefficients $B_{jk}$, which form the design vector
\begin{equation}
    \boldsymbol{z} =
    \begin{bmatrix}
        \boldsymbol{A}_1 \\
        \boldsymbol{A}_2 \\
        \boldsymbol{B}
    \end{bmatrix},
    \label{eq:design-vector}
\end{equation}
with $N_{z} = 2(M_0 + 1) + M_{2}N_{2}$ entries. The wall coefficients give the vectors $\boldsymbol{y}_{\mathrm{bot}}$ and $\boldsymbol{H}$ of the wall values at the mesh points $p_i$, whose derivatives with respect to the coefficients follow from \eqref{eq:ybot} and \eqref{eq:H},
\begin{equation}
    \frac{\partial y_{\mathrm{bot}}(p_i)}{\partial a_{1j}} = A_{\mathrm{max}}\cos\big(b_1(p_i)\big)\,C_j(p_i),
    \qquad
    \frac{\partial H(p_i)}{\partial a_{2j}} = A_{\mathrm{max}}\cos\big(b_2(p_i)\big)\,C_j(p_i).
    \label{eq:dwalldA}
\end{equation}

Let $\boldsymbol{\psi}$ be the vector of the values of $\psi = \psi_1 + \psi_2$ at the mesh points. We approximate the integral in \eqref{eq:power-psi} by the trapezoidal rule and the derivatives by finite-difference matrices,
\begin{align}
    \mathcal{P} &\approx \boldsymbol{\psi}^{\mathrm{T}}\mathsfbi{M}\,\boldsymbol{\psi}, \nonumber\\
    \mathsfbi{M} &\equiv (\mathsfbi{D}_{xx} - \mathsfbi{D}_{yy})^{\mathrm{T}}\,\mathsfbi{W}\,(\mathsfbi{D}_{xx} - \mathsfbi{D}_{yy}) + 4\,\mathsfbi{D}_{xy}^{\mathrm{T}}\,\mathsfbi{W}\,\mathsfbi{D}_{xy}.
    \label{eq:Mmat}
\end{align}
Here $\mathsfbi{W}$ is the diagonal matrix of the trapezoidal weights, each multiplied by the local height $H(p_i)$, since $\mathrm{d}x\,\mathrm{d}y = H\,\mathrm{d}p\,\mathrm{d}q$, and $\mathsfbi{D}_{xx}$, $\mathsfbi{D}_{yy}$, and $\mathsfbi{D}_{xy}$ are the finite-difference matrices for the second derivatives in $x$ and $y$ and the mixed derivative.
We build these matrices, and those for the first derivatives, $\mathsfbi{D}_{x}$ and $\mathsfbi{D}_{y}$, from the finite-difference matrices for the derivatives in the computational coordinates, $\mathsfbi{D}_{p}$, $\mathsfbi{D}_{q}$, $\mathsfbi{D}_{pp}$, $\mathsfbi{D}_{qq}$, and $\mathsfbi{D}_{pq} = \mathsfbi{D}_{p}\mathsfbi{D}_{q}$, which are the same for every channel. The chain rule \eqref{eq:chain-xy}, applied once for the first derivatives and twice for the second, gives
\begin{equation}
\begin{aligned}
    \mathsfbi{D}_{x} &= \mathsfbi{D}_{p} + \operatorname{diag}(q_{x})\,\mathsfbi{D}_{q}, \\
    \mathsfbi{D}_{y} &= \operatorname{diag}(1/H)\,\mathsfbi{D}_{q}, \\[4pt]
    \mathsfbi{D}_{xx} &= \mathsfbi{D}_{pp} + 2\operatorname{diag}(q_{x})\,\mathsfbi{D}_{pq} + \operatorname{diag}(q_{x}^{2})\,\mathsfbi{D}_{qq} + \operatorname{diag}(q_{xx})\,\mathsfbi{D}_{q}, \\
    \mathsfbi{D}_{yy} &= \operatorname{diag}(1/H^{2})\,\mathsfbi{D}_{qq}, \\
    \mathsfbi{D}_{xy} &= \operatorname{diag}(1/H)\,\mathsfbi{D}_{pq} + \operatorname{diag}(q_{x}/H)\,\mathsfbi{D}_{qq} - \operatorname{diag}(H'/H^{2})\,\mathsfbi{D}_{q}.
\end{aligned}
    \label{eq:D-xy}
\end{equation}
Here $\operatorname{diag}(f)$ is the diagonal matrix with the values of $f$ at the mesh points on its diagonal, and the derivatives of $q$ along $x$ are
\begin{equation}
\begin{aligned}
    q_{x} &= \frac{\partial q}{\partial x} = -\frac{y_{\mathrm{bot}}' + q\,H'}{H}, \\
    q_{xx} &= \frac{\partial q_{x}}{\partial x} = -\frac{y_{\mathrm{bot}}'' + q\,H''}{H} + \frac{2\,(y_{\mathrm{bot}}' + q\,H')\,H'}{H^{2}}.
\end{aligned}
    \label{eq:qx-qxx}
\end{equation}
The walls thus enter $\mathsfbi{D}_{x}, \ldots, \mathsfbi{D}_{xy}$ only through these diagonal factors. At $\Pen = 10^{5.5}$ and $10^{6}$ the power is instead integrated by Gauss--Legendre quadrature, with the derivatives of $\psi$ evaluated exactly from the modes and the slopes and curvatures of the walls from the wall functions.

The normalized stream function \eqref{eq:psi-normalized} at the mesh points is
\begin{equation}
    \boldsymbol{\Psi} = \frac{\Pen\,\boldsymbol{\psi}}{\sqrt{\boldsymbol{\psi}^{\mathrm{T}}\mathsfbi{M}\,\boldsymbol{\psi}}},
    \label{eq:Psi-discrete}
\end{equation}
which has power $\Pen^2$, and the discretized advection--diffusion equation is the residual equation
\begin{equation}
    \boldsymbol{r}(\boldsymbol{y}_{\mathrm{bot}}, \boldsymbol{H}, \boldsymbol{\Psi}, \boldsymbol{T}) \equiv \big(\mathsfbi{U}\mathsfbi{D}_{x} + \mathsfbi{V}\mathsfbi{D}_{y} - \mathsfbi{D}_{xx} - \mathsfbi{D}_{yy}\big)\boldsymbol{T} = \boldsymbol{0}.
    \label{eq:residual}
\end{equation}
Here $\boldsymbol{T}$ is the vector of the $N_{T} = m(n-1)$ unknown values of $T$, at all the mesh points except the inlet and the walls, and $\mathsfbi{U}$ and $\mathsfbi{V}$ are the diagonal matrices of the velocities at the mesh points,
\begin{equation}
    \mathsfbi{U} = \operatorname{diag}(\mathsfbi{D}_{y}\boldsymbol{\Psi}), \qquad \mathsfbi{V} = -\operatorname{diag}(\mathsfbi{D}_{x}\boldsymbol{\Psi}).
    \label{eq:uv-discrete}
\end{equation}
The temperature is fixed at the inlet and on the walls by the boundary conditions, and the rows of the residual at the outlet are replaced by the outflow condition $\partial T/\partial p = 0$.

Equation \eqref{eq:residual} defines $\boldsymbol{T}$ implicitly as a function of $\boldsymbol{y}_{\mathrm{bot}}$, $\boldsymbol{H}$, and $\boldsymbol{\Psi}$. By the chain rule, the derivatives of $\Nus_{\mathrm{v}}$ with respect to the three blocks of $\boldsymbol{z}$ are
\begin{align}
    \frac{\mathrm{d}\Nus_{\mathrm{v}}}{\mathrm{d}\boldsymbol{B}} &= \Big(\frac{\partial\Nus_{\mathrm{v}}}{\partial\boldsymbol{\Psi}} + \frac{\partial\Nus_{\mathrm{v}}}{\partial\boldsymbol{T}}\frac{\partial\boldsymbol{T}}{\partial\boldsymbol{\Psi}}\Big)\frac{\partial\boldsymbol{\Psi}}{\partial\boldsymbol{B}}, \nonumber\\
    \frac{\mathrm{d}\Nus_{\mathrm{v}}}{\mathrm{d}\boldsymbol{A}_1} &= \bigg[\Big(\frac{\partial\Nus_{\mathrm{v}}}{\partial\boldsymbol{\Psi}} + \frac{\partial\Nus_{\mathrm{v}}}{\partial\boldsymbol{T}}\frac{\partial\boldsymbol{T}}{\partial\boldsymbol{\Psi}}\Big)\frac{\partial\boldsymbol{\Psi}}{\partial\boldsymbol{y}_{\mathrm{bot}}} + \frac{\partial\Nus_{\mathrm{v}}}{\partial\boldsymbol{T}}\frac{\partial\boldsymbol{T}}{\partial\boldsymbol{y}_{\mathrm{bot}}}\bigg]\frac{\partial\boldsymbol{y}_{\mathrm{bot}}}{\partial\boldsymbol{A}_1}, \nonumber\\
    \frac{\mathrm{d}\Nus_{\mathrm{v}}}{\mathrm{d}\boldsymbol{A}_2} &= \bigg[\Big(\frac{\partial\Nus_{\mathrm{v}}}{\partial\boldsymbol{\Psi}} + \frac{\partial\Nus_{\mathrm{v}}}{\partial\boldsymbol{T}}\frac{\partial\boldsymbol{T}}{\partial\boldsymbol{\Psi}}\Big)\frac{\partial\boldsymbol{\Psi}}{\partial\boldsymbol{H}} + \frac{\partial\Nus_{\mathrm{v}}}{\partial\boldsymbol{T}}\frac{\partial\boldsymbol{T}}{\partial\boldsymbol{H}}\bigg]\frac{\partial\boldsymbol{H}}{\partial\boldsymbol{A}_2}.
    \label{eq:dNudz}
\end{align}
The flow coefficients change $\Nus_{\mathrm{v}}$ only through $\boldsymbol{\Psi}$, while the wall coefficients change it both through $\boldsymbol{\Psi}$ and through the derivative matrices in the residual. Here $\partial\Nus_{\mathrm{v}}/\partial\boldsymbol{T}$ is $1\times N_{T}$, $\partial\boldsymbol{T}/\partial\boldsymbol{\Psi}$ is $N_{T}\times(m+1)(n+1)$, $\partial\boldsymbol{T}/\partial\boldsymbol{y}_{\mathrm{bot}}$ and $\partial\boldsymbol{T}/\partial\boldsymbol{H}$ are $N_{T}\times(m+1)$, $\partial\boldsymbol{\Psi}/\partial\boldsymbol{B}$ is $(m+1)(n+1)\times M_{2}N_{2}$, and $\partial\boldsymbol{y}_{\mathrm{bot}}/\partial\boldsymbol{A}_1$ and $\partial\boldsymbol{H}/\partial\boldsymbol{A}_2$ are $(m+1)\times(M_0+1)$.

To find the derivatives of $\boldsymbol{T}$, note that any change of the walls or of the flow must be matched by a change of $\boldsymbol{T}$ that keeps $\boldsymbol{r} = \boldsymbol{0}$, so that
\begin{equation}
    \mathrm{d}\boldsymbol{r} = \frac{\partial\boldsymbol{r}}{\partial\boldsymbol{y}_{\mathrm{bot}}}\,\mathrm{d}\boldsymbol{y}_{\mathrm{bot}} + \frac{\partial\boldsymbol{r}}{\partial\boldsymbol{H}}\,\mathrm{d}\boldsymbol{H} + \frac{\partial\boldsymbol{r}}{\partial\boldsymbol{\Psi}}\,\mathrm{d}\boldsymbol{\Psi} + \frac{\partial\boldsymbol{r}}{\partial\boldsymbol{T}}\,\mathrm{d}\boldsymbol{T} = \boldsymbol{0}.
    \label{eq:dr}
\end{equation}
Hence
\begin{equation}
    \frac{\partial\boldsymbol{r}}{\partial\boldsymbol{T}}\frac{\partial\boldsymbol{T}}{\partial\boldsymbol{\Psi}} = -\frac{\partial\boldsymbol{r}}{\partial\boldsymbol{\Psi}},
    \qquad
    \frac{\partial\boldsymbol{r}}{\partial\boldsymbol{T}}\frac{\partial\boldsymbol{T}}{\partial\boldsymbol{y}_{\mathrm{bot}}} = -\frac{\partial\boldsymbol{r}}{\partial\boldsymbol{y}_{\mathrm{bot}}},
    \qquad
    \frac{\partial\boldsymbol{r}}{\partial\boldsymbol{T}}\frac{\partial\boldsymbol{T}}{\partial\boldsymbol{H}} = -\frac{\partial\boldsymbol{r}}{\partial\boldsymbol{H}}.
    \label{eq:drdT}
\end{equation}
Solving \eqref{eq:drdT} for the derivatives of $\boldsymbol{T}$ and substituting into \eqref{eq:dNudz}, each of them appears in the form
\begin{equation}
    \frac{\partial\Nus_{\mathrm{v}}}{\partial\boldsymbol{T}}\frac{\partial\boldsymbol{T}}{\partial\boldsymbol{\xi}} = -\frac{\partial\Nus_{\mathrm{v}}}{\partial\boldsymbol{T}}\Big(\frac{\partial\boldsymbol{r}}{\partial\boldsymbol{T}}\Big)^{-1}\frac{\partial\boldsymbol{r}}{\partial\boldsymbol{\xi}}, \qquad \boldsymbol{\xi} = \boldsymbol{\Psi},\ \boldsymbol{y}_{\mathrm{bot}},\ \boldsymbol{H}.
    \label{eq:dNudz1}
\end{equation}

Computed directly, \eqref{eq:dNudz1} needs one linear solve for each column of $\partial\boldsymbol{r}/\partial\boldsymbol{\Psi}$, $\partial\boldsymbol{r}/\partial\boldsymbol{y}_{\mathrm{bot}}$, and $\partial\boldsymbol{r}/\partial\boldsymbol{H}$. The adjoint method instead solves a single system, with $\partial\Nus_{\mathrm{v}}/\partial\boldsymbol{T}$ on the right-hand side, so its cost does not increase with the number of design variables, and the dense derivatives of $\boldsymbol{T}$ are never formed. It computes the product of the first two factors on the right-hand side of \eqref{eq:dNudz1},
\begin{equation}
    \boldsymbol{\eta}^{\mathrm{T}} = \frac{\partial\Nus_{\mathrm{v}}}{\partial\boldsymbol{T}}\Big(\frac{\partial\boldsymbol{r}}{\partial\boldsymbol{T}}\Big)^{-1},
    \label{eq:eta}
\end{equation}
where $\boldsymbol{\eta}$ is the adjoint vector. Multiplying \eqref{eq:eta} on the right by $\partial\boldsymbol{r}/\partial\boldsymbol{T}$ and transposing gives the adjoint equation,
\begin{equation}
    \Big(\frac{\partial\boldsymbol{r}}{\partial\boldsymbol{T}}\Big)^{\mathrm{T}}\boldsymbol{\eta} = \Big(\frac{\partial\Nus_{\mathrm{v}}}{\partial\boldsymbol{T}}\Big)^{\mathrm{T}}.
    \label{eq:adjoint}
\end{equation}
Its solution $\boldsymbol{\eta}$ gives the derivatives of $\Nus_{\mathrm{v}}$ with respect to $\boldsymbol{B}$, $\boldsymbol{A}_1$, and $\boldsymbol{A}_2$,
\begin{align}
    \frac{\mathrm{d}\Nus_{\mathrm{v}}}{\mathrm{d}\boldsymbol{B}} &= \boldsymbol{g}^{\mathrm{T}}\frac{\partial\boldsymbol{\Psi}}{\partial\boldsymbol{B}}, \nonumber\\
    \frac{\mathrm{d}\Nus_{\mathrm{v}}}{\mathrm{d}\boldsymbol{A}_1} &= \Big(\boldsymbol{g}^{\mathrm{T}}\frac{\partial\boldsymbol{\Psi}}{\partial\boldsymbol{y}_{\mathrm{bot}}} - \boldsymbol{\eta}^{\mathrm{T}}\frac{\partial\boldsymbol{r}}{\partial\boldsymbol{y}_{\mathrm{bot}}}\Big)\frac{\partial\boldsymbol{y}_{\mathrm{bot}}}{\partial\boldsymbol{A}_1}, \nonumber\\
    \frac{\mathrm{d}\Nus_{\mathrm{v}}}{\mathrm{d}\boldsymbol{A}_2} &= \Big(\boldsymbol{g}^{\mathrm{T}}\frac{\partial\boldsymbol{\Psi}}{\partial\boldsymbol{H}} - \boldsymbol{\eta}^{\mathrm{T}}\frac{\partial\boldsymbol{r}}{\partial\boldsymbol{H}}\Big)\frac{\partial\boldsymbol{H}}{\partial\boldsymbol{A}_2},
    \label{eq:adjoint-gradient}
\end{align}
where $\boldsymbol{g}^{\mathrm{T}} = \partial\Nus_{\mathrm{v}}/\partial\boldsymbol{\Psi} - \boldsymbol{\eta}^{\mathrm{T}}\,\partial\boldsymbol{r}/\partial\boldsymbol{\Psi}$ and the last factors are those of \eqref{eq:dwalldA}. The derivative terms on the right-hand sides of \eqref{eq:adjoint-gradient} are computed at $\Pen \leq 10^{5}$ using the chain rule and at $\Pen = 10^{5.5}$ and $10^{6}$ using automatic differentiation \citep{jax2018github}.  

For Construction 2, the wall variables $\sigma_j$ and $\tau_j$ of \eqref{eq:box-variables} replace $\boldsymbol{A}_1$ and $\boldsymbol{A}_2$ in the design vector, which then has $N_{z} = 2K + M_{2}N_{2}$ entries. The factors in parentheses in \eqref{eq:adjoint-gradient} are the derivatives of $\Nus_{\mathrm{v}}$ with respect to the wall values, $\mathrm{d}\Nus_{\mathrm{v}}/\mathrm{d}\boldsymbol{y}_{\mathrm{bot}}$ and $\mathrm{d}\Nus_{\mathrm{v}}/\mathrm{d}\boldsymbol{H}$, which do not depend on how the walls are constructed. Only the last factors change. By \eqref{eq:spline-walls} and \eqref{eq:box-variables},
\begin{equation}
\begin{aligned}
    \frac{\partial H(p_i)}{\partial \sigma_j} &= \frac{H_{\mathrm{box}} - H_{\mathrm{min}}}{2}\,\cos\sigma_j\,\phi_j(p_i), \\
    \frac{\partial y_{\mathrm{bot}}(p_i)}{\partial \sigma_j} &= -\frac{1 + \sin\tau_j}{2}\,\frac{\partial H(p_i)}{\partial \sigma_j}, \qquad
    \frac{\partial y_{\mathrm{bot}}(p_i)}{\partial \tau_j} = \frac{H_{\mathrm{box}} - h_j}{2}\,\cos\tau_j\,\phi_j(p_i),
\end{aligned}
\label{eq:dwalldsigma}
\end{equation}
which replace \eqref{eq:dwalldA}. By \eqref{eq:box-variables}, the height $H$ depends only on the $\sigma_j$, while the lower wall $y_{\mathrm{bot}}$ depends on both the $\sigma_j$ and the $\tau_j$, so 
\begin{equation}
    \frac{\mathrm{d}\Nus_{\mathrm{v}}}{\mathrm{d}\boldsymbol{\sigma}} = \frac{\mathrm{d}\Nus_{\mathrm{v}}}{\mathrm{d}\boldsymbol{y}_{\mathrm{bot}}}\frac{\partial\boldsymbol{y}_{\mathrm{bot}}}{\partial\boldsymbol{\sigma}} + \frac{\mathrm{d}\Nus_{\mathrm{v}}}{\mathrm{d}\boldsymbol{H}}\frac{\partial\boldsymbol{H}}{\partial\boldsymbol{\sigma}},
    \qquad
    \frac{\mathrm{d}\Nus_{\mathrm{v}}}{\mathrm{d}\boldsymbol{\tau}} = \frac{\mathrm{d}\Nus_{\mathrm{v}}}{\mathrm{d}\boldsymbol{y}_{\mathrm{bot}}}\frac{\partial\boldsymbol{y}_{\mathrm{bot}}}{\partial\boldsymbol{\tau}}.
    \label{eq:dNudsigma}
\end{equation}
The derivative with respect to the flow coefficients is that of \eqref{eq:adjoint-gradient}. The power and the derivatives are computed as for Construction 1 at $\Pen = 10^{5.5}$ and $10^{6}$.

\subsection{BFGS optimization algorithm}
\label{SectionBFGS}

We maximize $\Nus_{\mathrm{v}}$ with the Broyden--Fletcher--Goldfarb--Shanno (BFGS) algorithm, a quasi-Newton method that approximates the inverse Hessian from the gradients of successive iterations \citep{nocedal2006numerical}. We minimize $J(\boldsymbol{z}) = -\Nus_{\mathrm{v}}$, starting from the identity as the approximate inverse Hessian $\mathsfbi{S}_{0}$. At iteration $k$ the search direction is $\boldsymbol{d}_k = -\mathsfbi{S}_{k}\,\bnabla J(\boldsymbol{z}_k)$, and $\boldsymbol{z}_{k+1} = \boldsymbol{z}_k + \alpha_k\boldsymbol{d}_k$, with the step size $\alpha_k$ chosen by a line search that satisfies the Wolfe conditions,
\begin{align}
    J(\boldsymbol{z}_k + \alpha_k\boldsymbol{d}_k) &\le J(\boldsymbol{z}_k) + c_1\,\alpha_k\,\bnabla J(\boldsymbol{z}_k)^{\mathrm{T}}\boldsymbol{d}_k, \nonumber\\
    \bnabla J(\boldsymbol{z}_k + \alpha_k\boldsymbol{d}_k)^{\mathrm{T}}\boldsymbol{d}_k &\ge c_2\,\bnabla J(\boldsymbol{z}_k)^{\mathrm{T}}\boldsymbol{d}_k,
    \label{eq:wolfe}
\end{align}
with $c_1 = 10^{-4}$ and $c_2 = 0.9$. The first condition asks for a sufficient decrease of $J$, and the second for a step that is not too short. The approximate inverse Hessian is then updated by the BFGS formula
\begin{equation}
    \mathsfbi{S}_{k+1} = \big(\mathsfbi{I} - \rho_k\,\boldsymbol{s}_k\boldsymbol{\omega}_k^{\mathrm{T}}\big)\,\mathsfbi{S}_{k}\,\big(\mathsfbi{I} - \rho_k\,\boldsymbol{\omega}_k\boldsymbol{s}_k^{\mathrm{T}}\big) + \rho_k\,\boldsymbol{s}_k\boldsymbol{s}_k^{\mathrm{T}},
    \qquad \rho_k = \frac{1}{\boldsymbol{\omega}_k^{\mathrm{T}}\boldsymbol{s}_k},
    \label{eq:bfgs-update}
\end{equation}
where $\boldsymbol{s}_k = \boldsymbol{z}_{k+1} - \boldsymbol{z}_k$ is the step, $\boldsymbol{\omega}_k = \bnabla J(\boldsymbol{z}_{k+1}) - \bnabla J(\boldsymbol{z}_k)$ is the change of the gradient over it, and $\mathsfbi{I}$ is the identity. Then $\mathsfbi{S}_{k+1}\boldsymbol{\omega}_k = \boldsymbol{s}_k$, so the new approximation reproduces the change of the gradient over the last step. The second condition of \eqref{eq:wolfe} ensures $\boldsymbol{\omega}_k^{\mathrm{T}}\boldsymbol{s}_k > 0$, which keeps $\mathsfbi{S}_{k+1}$ positive definite and $\boldsymbol{d}_{k+1}$ a descent direction.

We use two implementations. For Construction 1 at $\Pen \le 10^{5}$ the step size $\alpha_k$ is at most 8, and a step that satisfies only the first condition is accepted when the second cannot be met. If $\boldsymbol{d}_k$ is not a descent direction in practice, $\mathsfbi{S}_{k}$ is reset to the identity. If no trial step satisfies the first condition, $\mathsfbi{S}_{k}$ is also reset and the line search is repeated along $-\bnabla J(\boldsymbol{z}_k)$, with $c_2 = 0.1$. The optimization stops when this also fails, when the norm of the gradient decreases below $10^{-10}$, or at the time limit of the run, 24 hours at $\Pen \le 10^{3.5}$ and 48 hours at $\Pen = 10^{4}$--$10^{5}$. For Construction 1 at $\Pen = 10^{5.5}$ and $10^{6}$, and for Construction 2 at every $\Pen$, a separate implementation in Python, with $c_1 = 10^{-4}$ and $c_2 = 0.9$, stops when the largest component of the gradient decreases below $10^{-4}$, when the line search finds no step that satisfies \eqref{eq:wolfe}, or at an iteration limit, which is 6000 for Construction 1 and 3000 or 6000 for Construction 2 (\S~\ref{SectionStartsC2}). This implementation optimizes rescaled flow coefficients, $\boldsymbol{\beta} = \mathsfbi{L}^{\mathrm{T}}\boldsymbol{B}/(\sqrt{12}\,\psi_{\text{top,min}})$, instead of $\boldsymbol{B}$. Both describe the same flow. The matrix $\mathsfbi{L}$ is the Cholesky factor of the matrix that gives the viscous power of $\psi_2$ in a straight channel of unit height, so $|\boldsymbol{\beta}|^{2}$ is simply this power divided by that of the base flow, $12\,\psi_{\text{top,min}}^{2}$. All the flow coefficients then have a similar scale, so they can be improved more easily with the single step size $\alpha_k$. \citet{Alben2023} similarly scales each flow mode to have the same power. The gradients we report for these runs use $\boldsymbol{\beta}$ in place of $\boldsymbol{B}$.

The exact temperature lies between 0, its value at the inlet, and 1, its value at the walls, so a computed $T$ well outside this range means that the mesh is too coarse for the design. At $\Pen = 10^{5.5}$ and $10^{6}$, for Construction 1 and for the structured starts of Construction 2, we therefore reject any step to a design whose $T$ leaves $[-0.01, 1.01]$, and the line search tries a shorter one. Without this check, the optimizer can reach designs whose computed $\Nus_{\mathrm{v}}$ is very large but wrong. The space-filling starts of Construction 2 use the penalty of \S~\ref{SectionStartsC2} instead, at every $\Pen$.

Most of the computing time is spent solving \eqref{eq:residual} for the temperature, once for each design that the line search tries. On a single CPU, each optimum of Construction 1 took up to 24 or 48 hours at $\Pen \le 10^{5}$, and about 1--5 hours in total at $\Pen = 10^{5.5}$ and $10^{6}$. Each optimum of Construction 2 took up to about an hour at $\Pen \le 10^{5}$, and 0.6--4.6 hours at $\Pen = 10^{5.5}$ and $10^{6}$. Construction 1 took longer at $\Pen \le 10^{5}$ mainly because its implementation there tries more steps in each line search and uses finer meshes.

\subsection{Starting designs and selection of the optima}
\label{SectionStarts}

The problem is not convex, so for both constructions we optimize each case from several starting designs and keep the best optimum.

\subsubsection{Construction 1}
\label{SectionStartsC1}
\begin{figure}[!ht]
    \centering
    \includegraphics[width=0.8\linewidth]{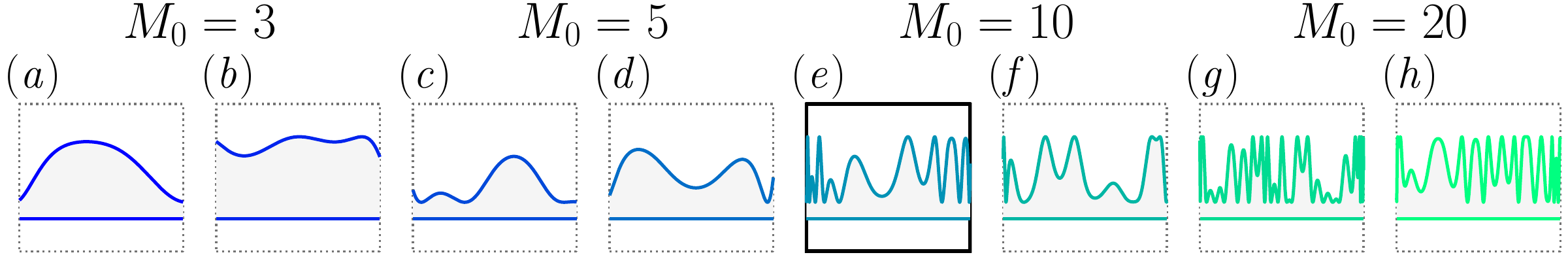}
    \caption{Starting channels of Construction 1 at $A_{\mathrm{max}} = 0.2$ and $\Pen = 10^{4}$, shown to scale in the box $-A_{\mathrm{max}} \le y \le 3A_{\mathrm{max}} + H_{\mathrm{min}}$ of height 0.900 (dotted), as in figure~\ref{fig:starts-c2}. The panels show the two random starting designs of each $M_0$, with a flat lower wall and a random channel height. The solid frame marks (\textit{e}), the initial state of the optimum reported for this case in table~\ref{tab:best-nuv}.}
    \label{fig:starts-c1}
\end{figure}

For Construction 1 the starts are random, with a flat lower wall, $\boldsymbol{A}_1 = \boldsymbol{0}$, and a random channel height, the entries of $\boldsymbol{A}_2$ being drawn from a standard normal distribution (figure~\ref{fig:starts-c1}). Each $A_{\mathrm{max}}$ and $\Pen$ is optimized with $M_0 \in \{3, 5, 10, 20\}$ and $M_{2} = N_{2} \in \{10, 20, 30, 40\}$ (using only $M_{2} = N_{2} = 40$ at $\Pen = 10^{5.5}$ and $10^{6}$), from several starts for each $M_0$ and $M_{2} = N_{2}$. 
At $\Pen \le 10^{5}$, each random height is started with flow coefficients $B_{jk}$ that are zero except for those of the lowest modes, $j, k \le 4$, which are drawn from a uniform distribution on $[0, 1)$. At $\Pen \le 10^{3.5}$, each random height is also started with every $B_{jk}$ drawn from a standard normal distribution, and we keep the better of the two optima. At these $\Pen$ both starts have $\psi_{\text{top,min}} = 0.025\,\Pen/\sqrt{12}$. At $\Pen = 10^{4}$--$10^{5}$ there are four, from two random starting designs, each with two strengths of the base flow, $\psi_{\text{top,min}} = 0.025\,\Pen/\sqrt{12}$ and $\Pen/\sqrt{12}$.
At $\Pen = 10^{5.5}$ and $10^{6}$ there are two random starts, with different random seeds, whose initial flow is Poiseuille flow plus a random perturbation in the nine lowest flow modes ($j,k \leq 3$), with coefficients drawn from a standard normal distribution. The perturbation is scaled so that, in a straight channel of unit height, its dissipation is $9\%$ of that of the Poiseuille flow, which leaves most of the power in the throughflow. Using only these modes keeps it smooth, which helps to avoid poor local optima near very oscillatory flows. The optima depend on the start. The 48 cases at these $\Pen$, from two values of $\Pen$, six of $A_{\mathrm{max}}$, and four of $M_0$, are each optimized from these two random starts. In 11 of the cases, nine at $\Pen = 10^{5.5}$ and two at $10^{6}$, both optimizations reached the convergence tolerance, but their optima still differ in $\Nus_{\mathrm{v}}$ on the optimization mesh by up to $6.5\%$, and by more than $1\%$ in nine of these 11 cases. At these $\Pen$, for $M_0 > 3$, there is also a continuation in $M_0$, as for the flow modes in \citet{PrabalaAlben2026}. Each case with $M_0 = 5$, 10, and 20 is also started from the best optimum kept at $M_0 = 3$, 5, and 10, respectively, with the added coefficients set to zero. 

At each $A_{\mathrm{max}}$, $\Pen$, and $M_0$ we report the well-resolved optimum with the largest $\Nus_{\mathrm{v}}$ (appendix~\ref{AppendixSine}). 
The runs are described in appendix~\ref{AppendixRuns}.

\subsubsection{Construction 2}
\label{SectionStartsC2}
\label{SectionSameBoxMethod}
For Construction 2, $\Nus_{\mathrm{v}}$ is maximized over the wall variables $\sigma_j$, $\tau_j$, and the flow coefficients $B_{jk}$ together, with $M_{2} = N_{2} = 40$ and no continuation in $\Pen$ or in the number of flow modes. We use two kinds of starting designs (figure~\ref{fig:starts-c2}), described in more detail in appendix~\ref{AppendixRunsC2}.

We call the first kind structured starts. At each $A_{\mathrm{max}}$ and $\Pen$, six optimizations are started, from starts (i), (ii), and (iii), and from three random starts (iv). Start (i) is the optimum of Construction 1 that gives $H_{\mathrm{box}}$, translated into the strip, with its walls refitted to \eqref{eq:spline-walls} by least squares and its flow coefficients carried over. Start (ii) is an optimum from preliminary optimizations (using L-BFGS-B), but with fewer B-splines for each wall function, $K = 12$ or 24 instead of the 48 used in the final optimizations. The preliminary optimizations were done in strips of fixed heights of 1, 2, 3.2, and 4 for $A_{\mathrm{max}} = 0.2$, 0.4, 0.8, and 1.6, respectively.
The preliminary optima were then rescaled vertically to $H_{\mathrm{box}}$ and refitted with 48 B-spline basis functions. Start (iii) is a channel of constant height 0.5, 0.35, or 0.25 whose centerline sweeps the whole strip as a cosine with one, two, or four half-periods, for $\Pen < 10^{3}$, $10^{3} \le \Pen < 10^{4}$, and $\Pen \ge 10^{4}$, respectively. 
The random starts (iv) use walls constructed from B-splines as in \S~\ref{SectionConstruction2}, with coefficients drawn at random.
For each $j$, the fraction $(1+\sin\sigma_j)/2$, which determines the channel height $h_j$ in \eqref{eq:box-variables}, is drawn uniformly from $[0.3,1]$, while $(1+\sin\tau_j)/2$, which determines the position $\ell_j$ of the lower wall, is drawn uniformly from $[0,1]$. All draws are independent. Thus, the channel height is at least $H_{\mathrm{min}}+0.3(H_{\mathrm{box}}-H_{\mathrm{min}})$, and each wall can vary vertically by at most $0.7(H_{\mathrm{box}}-H_{\mathrm{min}})$. Along the channel, the walls vary on the scale of the knot spacing, $1/43$, because the coefficients of neighboring B-splines are independent. Starts (iii) and (iv) use Poiseuille flow plus a weak random flow, whose power in a straight channel of unit height is $9\%$ of the Poiseuille flow power. The iteration limit is 3000 (6000 at $\Pen = 10^{5.5}$ and $10^{6}$). At $\Pen = 10^{5.5}$ and $10^{6}$ the starts (i) and (ii) are those of $\Pen = 10^{5}$. 
\begin{figure}[!ht]
    \centering
    \includegraphics[width=0.79\linewidth]{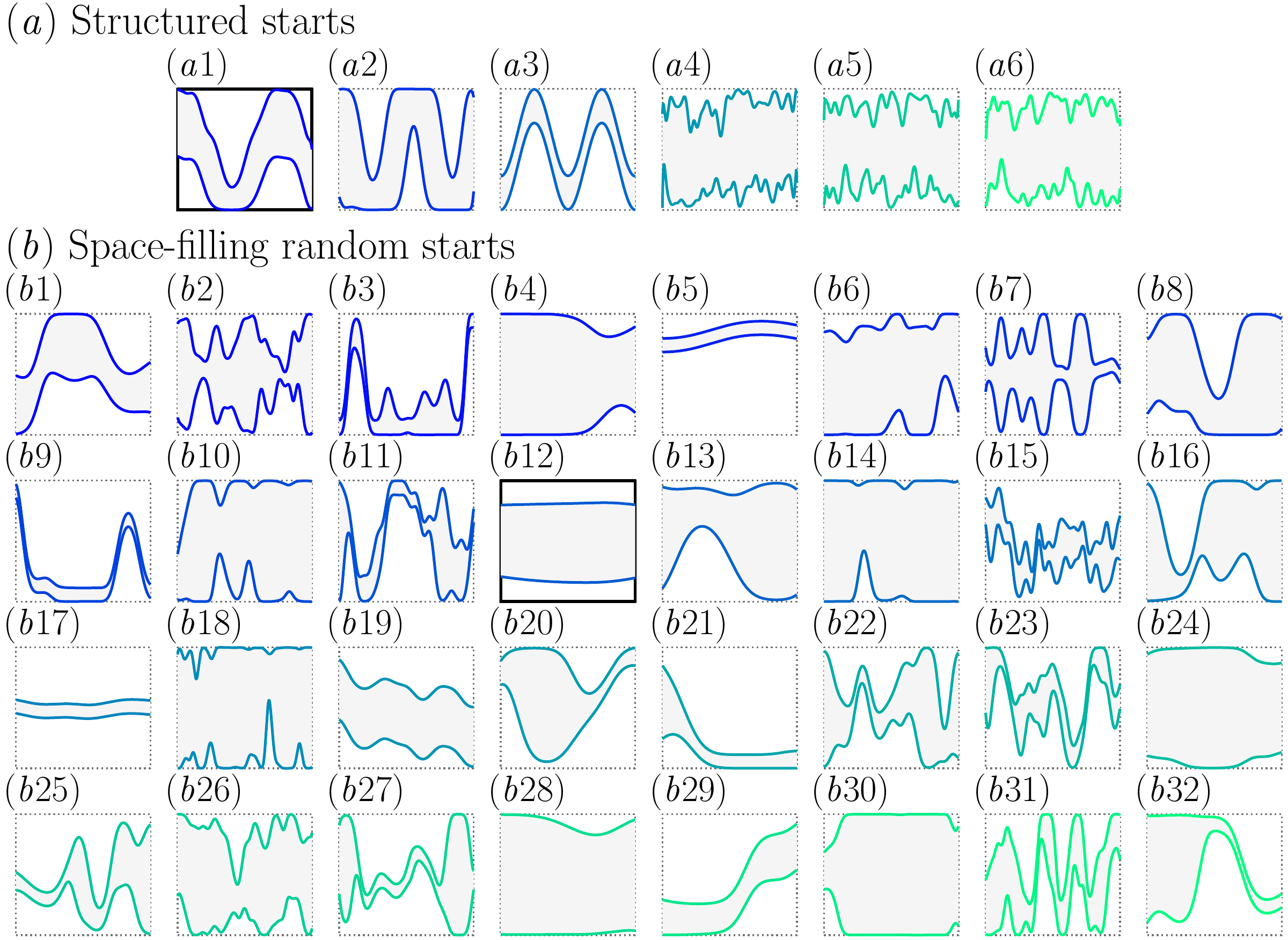}
    \caption{Starting channels of Construction 2 at $A_{\mathrm{max}} = 0.2$ and $\Pen = 10^{4}$, to scale in the strip of height $H_{\mathrm{box}} = 0.900$ (dotted). (\textit{a}) The structured starts, (\textit{a}1) start (i), (\textit{a}2) start (ii), (\textit{a}3) start (iii), with four half-periods, and (\textit{a}4)--(\textit{a}6) start (iv). (\textit{b}) The 32 space-filling random starts. Both walls of a start have one color. Solid frames mark (\textit{a}1) and (\textit{b}12), the starts that gave the best optimum of each kind for this case. In other cases, other starts give them.}
    \label{fig:starts-c2}
\end{figure}

We call the second kind space-filling random starts. These starts do not depend on any earlier optimum. Each case is optimized from 32 starts, each with random walls in the box and a random flow added to the base flow. Six parameters set each start. Four set the walls, namely the length over which the walls vary, the mean channel height, how much the height varies along the channel, and how far the channel moves up and down in the box. The other two set the flow, namely the strength of the random flow and the number of flow modes over which it is spread (appendix~\ref{AppendixRunsC2} gives their ranges and explains how they set the walls and the flow). 
The first parameter sets how wavy the walls are and ranges from $1/43$ to $1/2$. The walls cannot vary on scales smaller than $1/43$, the knot spacing. We choose the 32 combinations with a scrambled Sobol sequence \citep{Sobol1967,Owen1998}, 
which distributes them evenly across their respective ranges, and use the same 32 in every case. The starts are screened in stages. All 32 run for 200 iterations, the 8 with the largest objective continue to 1000 iterations, and the best 2 are optimized to convergence, with an iteration limit of 6000.

The exact temperature lies between 0 and 1, but the computed temperature can leave this range slightly where the mesh does not resolve the solution, for example in a thin thermal layer or at a sharp turn of the walls. In the optimizations from these starts we therefore penalize temperatures outside $[-0.005, 1.005]$, and maximize $\Nus_{\mathrm{v}} - c_{\mathrm{p}}\,\Pen^{1/2}\sum_{i}\big[(T_{i} - 1.005)_{+}^{2} + (-0.005 - T_{i})_{+}^{2}\big]$, where the subscript $+$ means a negative value is replaced by 0, the sum is over the mesh points, and $c_{\mathrm{p}} = 100$. The factor $\Pen^{1/2}$ keeps the penalty in proportion to $\Nus_{\mathrm{v}}$, which increases nearly as $\Pen^{1/2}$, and $\Nus_{\mathrm{v}}$ is reported without the penalty. A design whose temperature leaves $[-0.03, 1.03]$ on the optimization mesh is rejected as a failed step of the line search.

For each kind of start and at each $A_{\mathrm{max}}$ and $\Pen$, we keep the well-resolved 
optimum with the largest $\Nus_{\mathrm{v}}$. An optimum for Construction 2 is well resolved if its $\Nus_{\mathrm{v}}$ changes by at most $0.2\%$ when we solve for its temperature again on a finer mesh, and this temperature stays between $-0.01$ and $1.01$ (appendix~\ref{AppendixSineMeshes}). Each case therefore has two optima, one from the structured starts and one from the space-filling random starts. Table~\ref{tab:best-nuv} compares the one with the larger $\Nus_{\mathrm{v}}$ with the optimum of Construction 1 at every $\Pen$.

At $\Pen \le 10^{5}$, the optima of the two constructions were computed with different discretizations. For Construction 1, we used second-order finite differences for $T$, $\psi$, and the wall shapes, with the trapezoidal rule for the power. For Construction 2, we used fourth-order finite differences for $T$, exact derivatives of the walls and of $\psi$ in terms of the modal basis functions, Gauss--Legendre quadrature for the power, and a mesh that is less clustered near the boundaries.

\section{Results}
\label{SectionResults}
\label{SectionSineWalls}
The optimal channels fall into three regimes as $\Pen$ increases. At the smallest $\Pen$, they are straight or sloping. At larger $\Pen$, the walls become wavy, winding up and down in a sinusoidal fashion. At the largest $\Pen$, eddies form inside the winding channels. Behind the first change of regime is a trade-off. The heat carried out of the channel is the product of the fluid flux and the temperature at which the fluid leaves. A slower flow allows heat more time to diffuse into the fluid but carries less of it out, while a faster flow carries more fluid out but heats only thin fluid boundary layers along the walls. We will describe the three regimes (\S~\ref{SectionOptimaShapes}), show how the optima balance the diffusion of heat across the channel with its advection along it, and how their width, wavelength, wall length, and heat transfer change with $\Pen$ (\S~\ref{SectionWhy}). We will look at the flows (\S~\ref{SectionFlowInside}), and the effects of the wall construction and the numbers of modes (\S~\ref{SectionConstructionEffect}). Figures~\ref{fig:nottoscale-a} and~\ref{fig:c2-stream-a} show the optima of each construction at $\Pen = 10^{2}$, $10^{3}$, \ldots, $10^{6}$. Movies 1 and 2 show fluid particles moving along their streamlines in the optima of Construction 1 at $A_{\mathrm{max}} = 0.2$ and 0.8, overlaid on the temperature in movie 1 and on the stream function in movie 2. Movies 3 and 4 show the same, respectively, for Construction 2.
The data for the numbers of eddies and the scaling laws are reported at half decades of $\Pen$. Appendices~\ref{AppendixRuns}--\ref{AppendixContinuation} describe the runs, the convergence of the optimizations, the comparisons on finer meshes, and further optimizing the optima of Construction 1 at $\Pen \le 10^{5}$, with the fourth-order discretization.

\subsection{The optimal channels: straight, wavy, and wavy with eddies}
\label{SectionOptimaShapes}
\subsubsection{Construction 1}
\label{SectionShapesC1}
\begin{figure}[!ht]
    \centering
    \includegraphics[width=\linewidth]{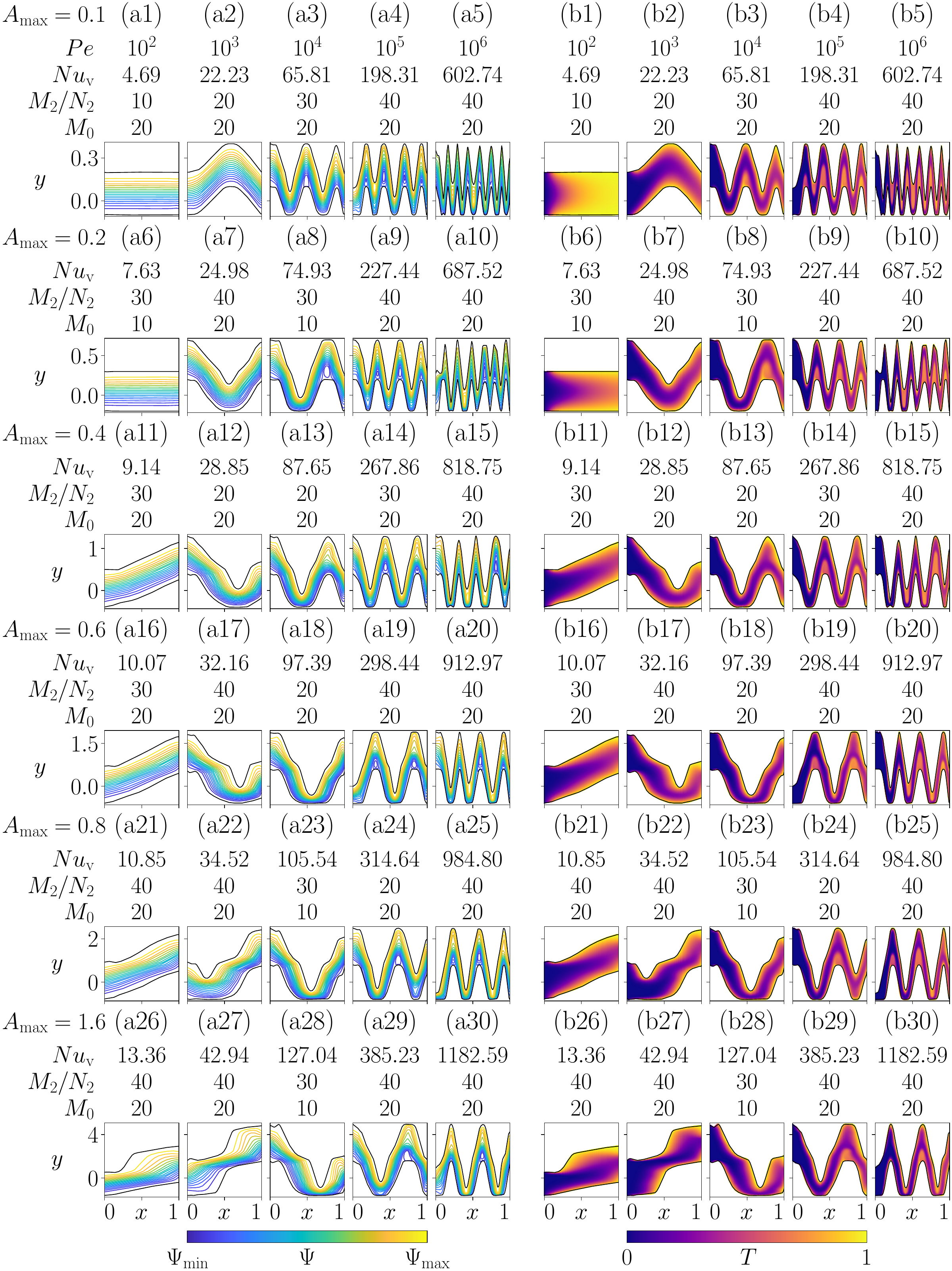}
    \caption{Streamlines (\textit{a}1--\textit{a}30) and temperature $T$ (\textit{b}1--\textit{b}30) of the best optimum of Construction 1 (table~\ref{tab:best-nuv}) at each $A_{\mathrm{max}}$ (rows) and $\Pen$ (columns). The streamlines are at evenly spaced values of $\Psi$ and colored by $\Psi$, and the black curves are the walls. The panels are not drawn to scale (appendix~\ref{AppendixToScale} shows twelve optima to scale). Each is square, and the panels of a row share the range of $y$ available to the walls at that $A_{\mathrm{max}}$, $-A_{\mathrm{max}} \le y \le 3A_{\mathrm{max}} + H_{\mathrm{min}}$. Above each panel are its label and the values listed at the left of the row: $\Pen$ (top row), $\Nus_{\mathrm{v}}$, $M_2=N_2$, and $M_0$. The flow is described by $M_2N_2$ modes, and each wall function by $M_0+1$ modes.}
    \label{fig:nottoscale-a}\label{fig:nottoscale-b}\label{fig:nottoscale-temp-a}\label{fig:nottoscale-temp-b}
\end{figure}

Figure~\ref{fig:nottoscale-a} shows the streamlines and the temperature of the best optimum of Construction 1 at each $A_{\mathrm{max}}$ and $\Pen$.
The streamlines are curves of constant $\Psi$, drawn at evenly spaced values. The difference of $\Psi$ between two streamlines is the volume of fluid that passes between them per unit time, so the fluid moves fast where the curves are close together and slowly where they are far apart. $\Psi$ is 0 on the lower wall and equals the flux through the channel,
\begin{equation}
    Q = \int_{y_{\mathrm{bot}}(x)}^{y_{\mathrm{top}}(x)} u(x, y)\,\mathrm{d}y = \Psi (x, y_{\mathrm{top}}(x)) - \Psi (x, y_{\mathrm{bot}}(x)),
    \label{eq:Q}
\end{equation}
on the upper wall. A streamline from the inlet to the outlet therefore has $0 \le \Psi \le Q$, and closed streamlines on which $\Psi < 0$ or $\Psi > Q$ enclose fluid that never leaves the channel.

In the first regime,
the channel is straight or sloping. This regime covers $\Pen \le 10^{2.5}$ for $A_{\mathrm{max}} \le 0.8$ and $\Pen \le 10^{3.5}$ for $A_{\mathrm{max}} = 1.6$. At $\Pen = 10^{2}$ and $A_{\mathrm{max}} = 0.1$ and 0.2, where the walls have the least room, the optimum is a straight channel at the largest height allowed, $H_{\mathrm{min}} + 2A_{\mathrm{max}}$. Its flow is slow enough for heat to diffuse across the whole channel. The flux-weighted mean temperature of the fluid at the outlet is
\begin{equation}
    \overline{T}_{\mathrm{out}} = \frac{\Nus_{\mathrm{v}}}{Q} = \frac{1}{Q}\int_{y_{\mathrm{bot}}(1)}^{y_{\mathrm{top}}(1)} T\,\partial_y\Psi\,\mathrm{d}y.
    \label{eq:Tout}
\end{equation}

In these two channels, $\overline{T}_{\mathrm{out}} = 0.98$ and 0.75 (figure~\ref{fig:nottoscale-a}(\textit{b}1,\,\textit{b}6)), so the heat carried out is limited by the flux, and the walls are as far apart as their bounds allow. At larger $A_{\mathrm{max}}$ the optimum is a wide channel that slopes upward from the inlet, and the fluid leaves at $\overline{T}_{\mathrm{out}} = 0.53$--$0.62$.

The second regime is characterized by wavy walls with unidirectional flow along the channel and no eddies. We find such optima from $\Pen = 10^{3}$ to $10^{3.5}$ for $A_{\mathrm{max}} = 0.1$ and 0.2, from $10^{3}$ to $10^{4}$ for $A_{\mathrm{max}} = 0.4$, 0.6, and 0.8, and from $10^{4}$ to $10^{4.5}$ for $A_{\mathrm{max}} = 1.6$.
A wider channel would allow cold fluid to pass through its center, limiting heat transfer. Instead, the channel narrows and develops a winding shape that keeps the fluid closer to the walls while increasing the wall length available for heating. As a result, the fluid exits at $\overline{T}_{\mathrm{out}} = 0.55$--$0.64$. At $\Pen = 10^3$, the channel has a single bend for $A_{\mathrm{max}} \leq 0.8$. As $\Pen$ increases into the third regime, the number of bends increases, reaching 2--7 at $\Pen = 10^5$ and 4--13 at $\Pen = 10^6$. Larger values of $A_{\mathrm{max}}$ generally result in fewer bends at a given $\Pen$, since the walls can extend farther in the vertical direction. For $A_{\mathrm{max}} = 1.6$, for example, the first bend appears at $\Pen = 10^4$, increasing to two at $\Pen = 10^5$ and four at $\Pen = 10^6$. We give the precise definition of a bend in \S~\ref{SectionWidth}.

In the third regime, eddies form inside the winding channel. This regime covers $\Pen \ge 10^{4}$ for $A_{\mathrm{max}} = 0.1$ and 0.2, $\Pen \ge 10^{4.5}$ for $A_{\mathrm{max}} = 0.4$, 0.6, and 0.8, and $\Pen \ge 10^{5}$ for $A_{\mathrm{max}} = 1.6$.  
The lower wall cannot extend above $A_{\mathrm{max}}$, and in the optima its peaks approach this limit. The eddies form near some of these peaks and some troughs of the upper wall, and the throughflow passes between them. The eddies fill 2--16\% of the area of the channel and, like the bends, are generally fewer at larger $A_{\mathrm{max}}$.

\subsubsection{Construction 2}
\label{SectionShapesC2}
\label{SectionSameBox}
\begin{figure}[!ht]
    \centering
    \includegraphics[width=0.995\linewidth]{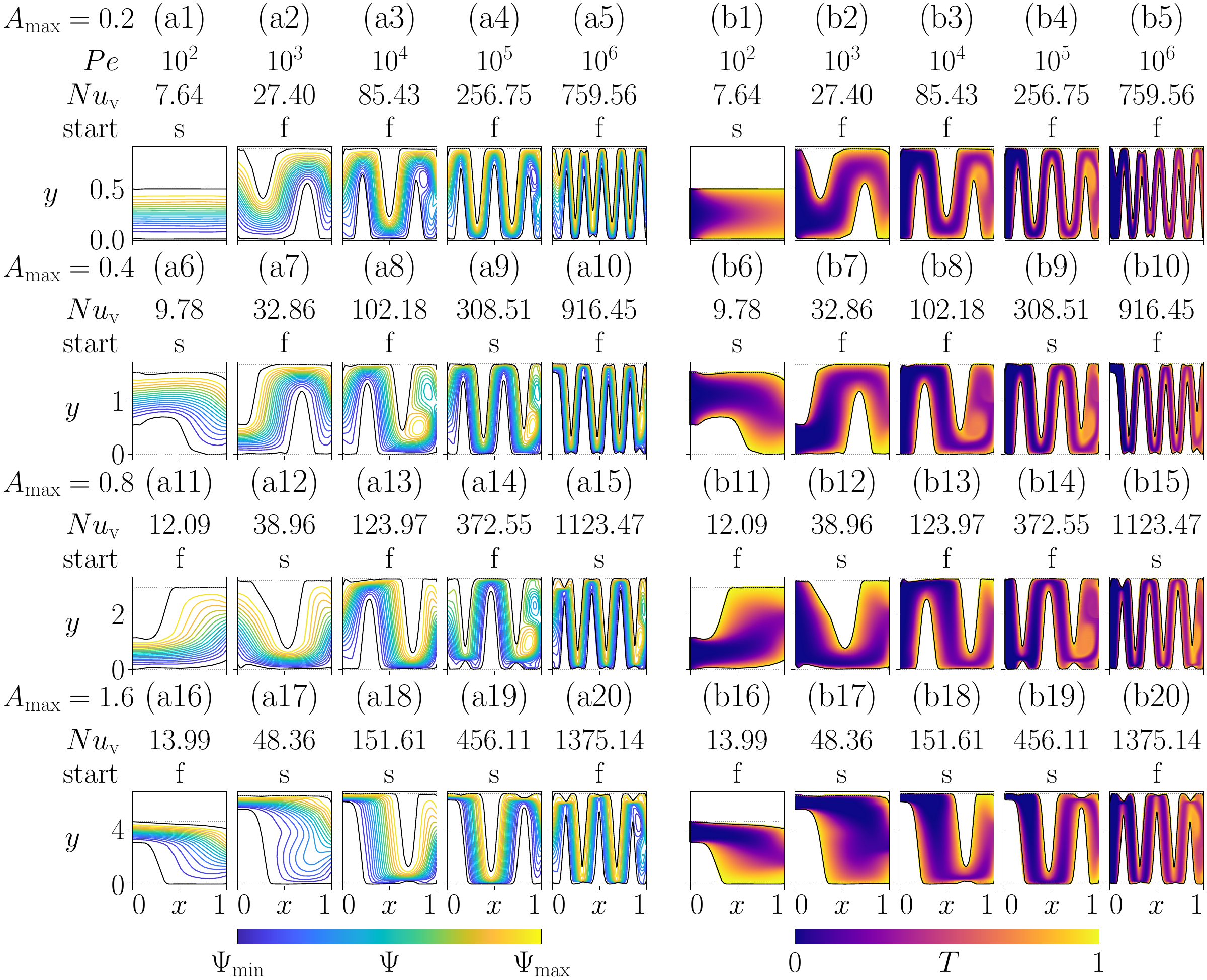}
    \caption{Streamlines (\textit{a}1--\textit{a}20) and temperature $T$ (\textit{b}1--\textit{b}20) of the optima of Construction 2, drawn as in figure~\ref{fig:nottoscale-a}, each in its box $0 \le y \le H_{\mathrm{box}}$ (dotted). The optimum shown is the one with the larger $\Nus_{\mathrm{v}}$ from the structured (s) and the space-filling (f) random starts (table~\ref{tab:best-nuv}), and the start is given above each panel, under $\Nus_{\mathrm{v}}$. Each wall function has $K = 48$ B-spline coefficients.}
    \label{fig:c2-stream-a}\label{fig:c2-stream-b}\label{fig:c2-temp-a}\label{fig:c2-temp-b}
\end{figure}

The optima of Construction 1 nearly fill the box that their range allows except at the lowest $\Pen$. At $A_{\mathrm{max}} = 0.2$, 0.4, 0.8, and 1.6 and $\Pen \le 10^{5}$, the height of their bounding box is 94--100\% of $4A_{\mathrm{max}} + H_{\mathrm{min}}$ at $\Pen \ge 10^{2.5}$ and 56--91\% at $\Pen = 10^{2}$. Figure~\ref{fig:c2-stream-a} shows the optima of Construction 2 in these boxes, in each case the better of the optima from the two kinds of starts. They pass through the same three regimes as the optima from Construction 1. At $\Pen = 10^{2}$, the walls are monotonic or nearly so. In the smallest box the optimum is the straight channel of Construction 1, and in the others it is a wide channel with one sloped wall. The wall shapes are less restricted than in Construction 1, and they become wavy sooner in the two smallest boxes. The first bend appears at $\Pen = 10^{2.5}$ for $A_{\mathrm{max}} = 0.2$ and 0.4, half a decade before that of Construction 1, at $10^{3}$ for $A_{\mathrm{max}} = 0.8$, and at $10^{4}$ for $A_{\mathrm{max}} = 1.6$, and there are 2--5 bends at $\Pen = 10^{5}$ and 5--10 at $10^{6}$. The first eddies in these winding channels appear at $\Pen = 10^{3.5}$, $10^{4}$, $10^{5}$, and $10^{5.5}$ for $A_{\mathrm{max}} = 0.2$, 0.4, 0.8, and 1.6. As in Construction 1, both changes come later in a larger box.
\begin{figure}[!ht]
    \centering
    \includegraphics[width=\linewidth]{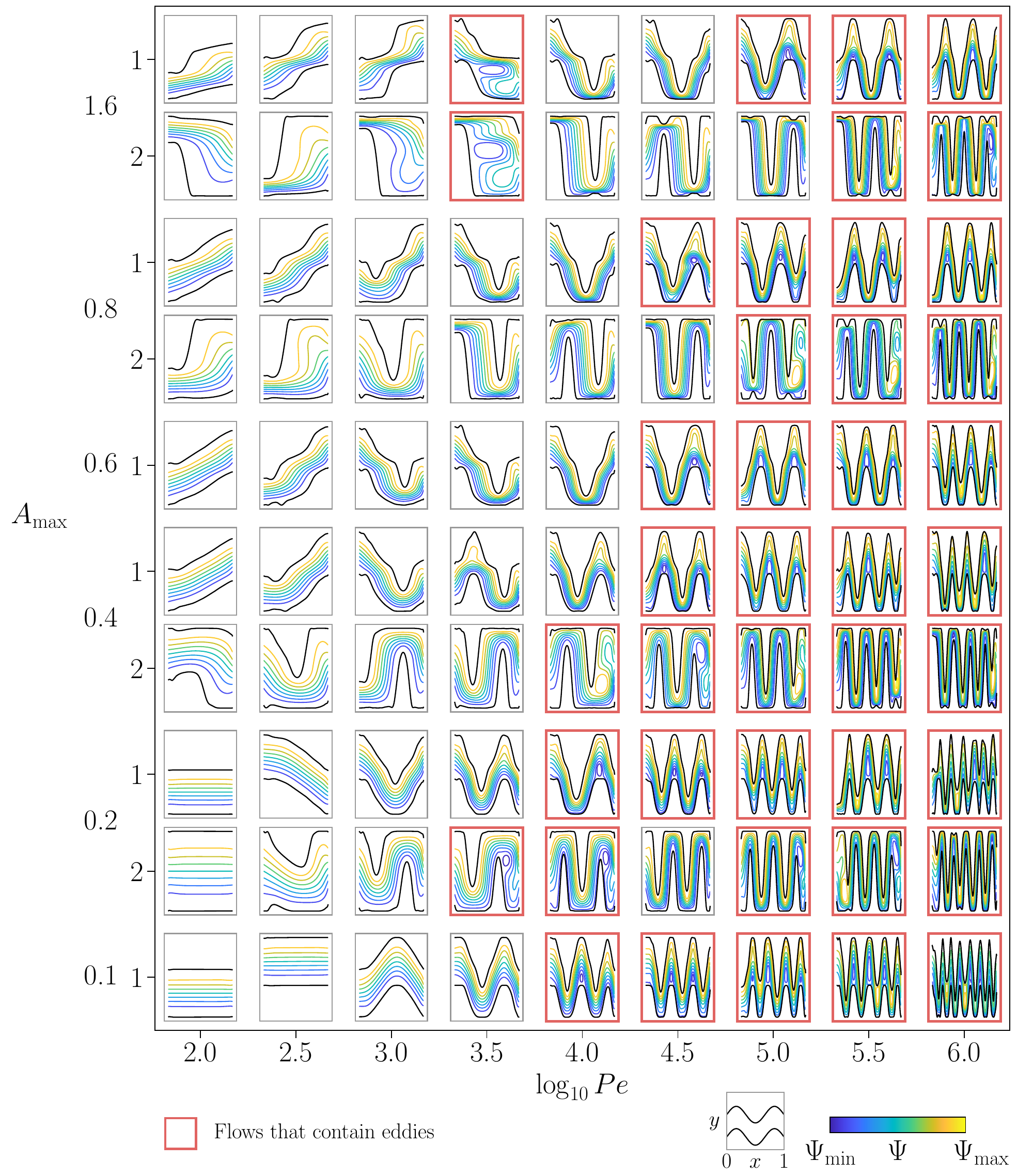}
    \caption{Streamlines of the optima of both constructions
    at each $A_{\mathrm{max}}$ and $\Pen = 10^{2}$, $10^{2.5}$, \ldots, $10^{6}$. Rows labeled 1 show Construction 1 and rows labeled 2 show Construction 2. The panels are not drawn to scale. Each panel shows $0 \le x \le 1$ and the range of $y$ available to the walls, which is $-A_{\mathrm{max}} \le y \le 3A_{\mathrm{max}} + H_{\mathrm{min}}$ for Construction 1 and $0 \le y \le H_{\mathrm{box}}$ for Construction 2. Red boxes mark the flows with eddies.
    }
    \label{fig:regime-tiles}
\end{figure}

\begin{figure}[!ht]
    \centering
    \includegraphics[width=\linewidth]{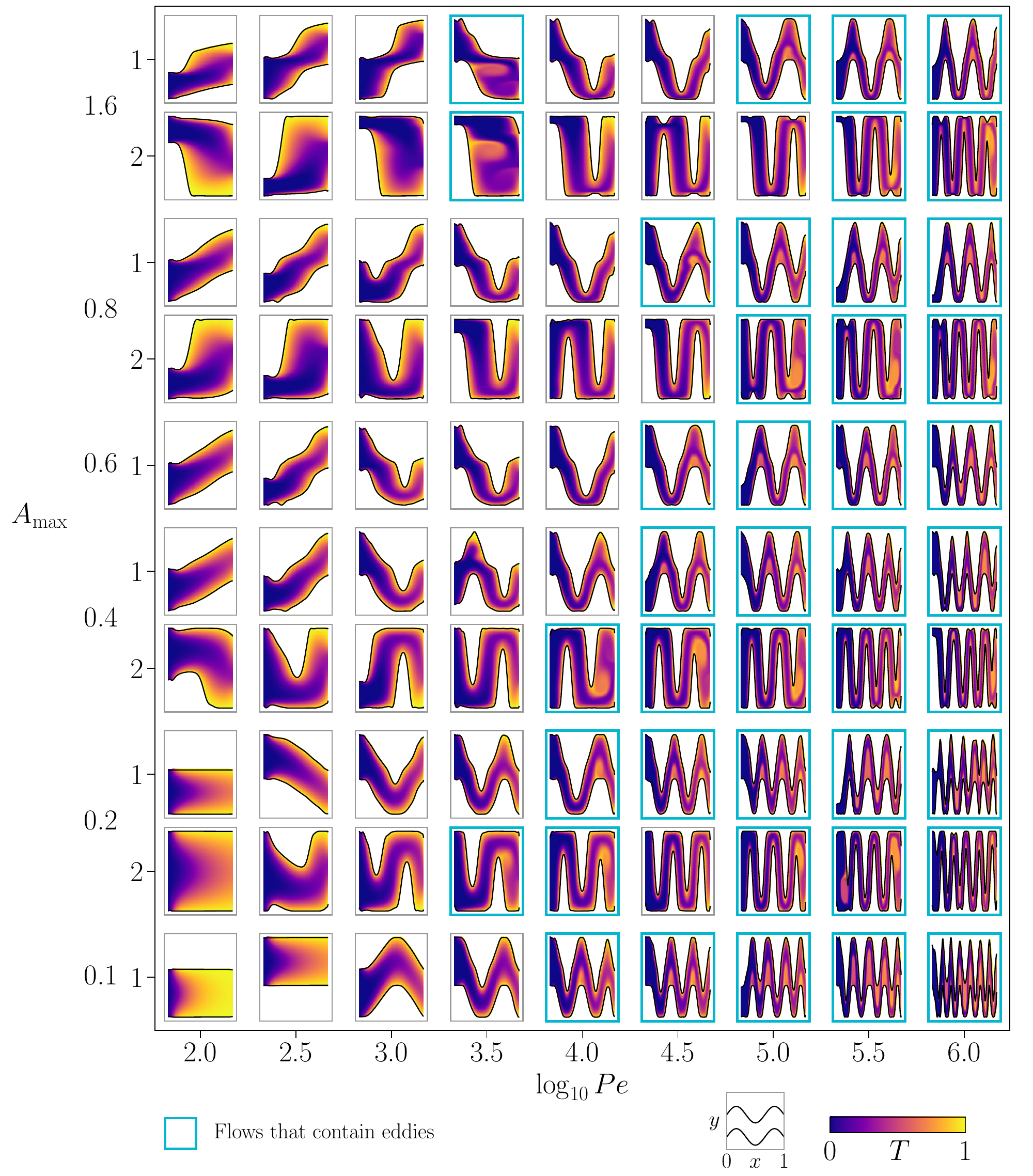}
    \caption{Temperature $T$ of the optima of figure~\ref{fig:regime-tiles}, in the same layout, from $T = 0$ (inflow) to $T = 1$ (walls).
    Light blue boxes mark the flows with eddies.
    }
    \label{fig:regime-tiles-temp}
\end{figure}

Figures~\ref{fig:regime-tiles} and~\ref{fig:regime-tiles-temp} show the optima of both constructions, for comparison. The two constructions differ in how the winding channel fills its box. Because the lower wall of Construction 1 cannot extend above $A_{\mathrm{max}}$, its optima reach the top of their box only through wide pockets, which at $\Pen = 10^{5}$ hold recirculating fluid. The optima of Construction 2 reach it with a narrow channel that sweeps the whole box. At $\Pen = 10^{5}$ their centerline covers 76--89\% of the box height, against 57--66\% for Construction 1. In both, the cold inflow stays in the core of the channel through the bends, and the fluid is heated in layers along both walls that thin as $\Pen$ increases.

\FloatBarrier
\subsection{Why narrow, winding channels are optimal}
\label{SectionWhy}
\label{SectionAmaxM0}
Table~\ref{tab:best-nuv} gives the largest $\Nus_{\mathrm{v}}$ found at each $A_{\mathrm{max}}$ and $\Pen$ for Construction 1 and, at four values of $A_{\mathrm{max}}$, for Construction 2. We explain these values in three steps, first the balance between diffusion and advection in the optima, then the width and the length of the channels, and finally the increase of $\Nus_{\mathrm{v}}$ with $\Pen$.

\begin{table}[!ht]
\centering
\small
\setlength{\tabcolsep}{3pt}
\begin{tabular}{ccccccccccc}
\hline
$A_{\mathrm{max}}$ & & $\Pen=10^{2}$ & $10^{2.5}$ & $10^{3}$ & $10^{3.5}$ & $10^{4}$ & $10^{4.5}$ & $10^{5}$ & $10^{5.5}$ & $10^{6}$ \\
\hline
0.1 & Construction 1 & 4.69 & 11.97 & 22.23 & 38.38 & 65.81 & 113.56 & 198.31 & 347.57 & 602.74 \\
\hline
0.2 & Construction 1 & 7.63 & 14.16 & 24.98 & 43.33 & 74.93 & 131.06 & 227.44 & 398.37 & 687.52 \\
 & Construction 2 & 7.64 & 15.36 & 27.40 & 48.42 & 85.43 & 148.41 & 256.75 & 440.32 & 759.56 \\
 & gain (\%) & 0.1 & 8.5 & 9.7 & 11.7 & 14.0 & 13.2 & 12.9 & 10.5 & 10.5 \\
 & $H_{\mathrm{box}}$ & 0.500 & 0.892 & 0.898 & 0.897 & 0.900 & 0.900 & 0.900 & 0.900 & 0.900 \\
\hline
0.4 & Construction 1 & 9.14 & 16.36 & 28.85 & 50.65 & 87.65 & 154.34 & 267.86 & 470.37 & 818.75 \\
 & Construction 2 & 9.78 & 18.14 & 32.86 & 58.52 & 102.18 & 178.05 & 308.51 & 533.61 & 916.45 \\
 & gain (\%) & 7.0 & 10.9 & 13.9 & 15.5 & 16.6 & 15.4 & 15.2 & 13.4 & 11.9 \\
 & $H_{\mathrm{box}}$ & 1.541 & 1.661 & 1.692 & 1.693 & 1.693 & 1.700 & 1.700 & 1.700 & 1.700 \\
\hline
0.6 & Construction 1 & 10.07 & 18.23 & 32.16 & 56.35 & 97.39 & 168.90 & 298.44 & 523.44 & 912.97 \\
\hline
0.8 & Construction 1 & 10.85 & 19.63 & 34.52 & 60.35 & 105.54 & 183.45 & 314.64 & 559.49 & 984.80 \\
 & Construction 2 & 12.09 & 22.31 & 38.96 & 70.63 & 123.97 & 214.89 & 372.55 & 645.27 & 1123.47 \\
 & gain (\%) & 11.4 & 13.7 & 12.9 & 17.0 & 17.5 & 17.1 & 18.4 & 15.3 & 14.1 \\
 & $H_{\mathrm{box}}$ & 2.970 & 3.225 & 3.216 & 3.225 & 3.283 & 3.287 & 3.289 & 3.289 & 3.289 \\
\hline
1.6 & Construction 1 & 13.36 & 24.44 & 42.94 & 73.60 & 127.04 & 221.34 & 385.23 & 677.69 & 1182.59 \\
 & Construction 2 & 13.99 & 27.90 & 48.36 & 83.23 & 151.61 & 262.64 & 456.11 & 788.80 & 1375.14 \\
 & gain (\%) & 4.7 & 14.2 & 12.6 & 13.1 & 19.3 & 18.7 & 18.4 & 16.4 & 16.3 \\
 & $H_{\mathrm{box}}$ & 4.528 & 6.167 & 6.421 & 6.554 & 6.544 & 6.460 & 6.548 & 6.548 & 6.548 \\
\hline
\end{tabular}

\caption{Largest $\Nus_{\mathrm{v}}$ found at each $A_{\mathrm{max}}$ and $\Pen$. For Construction 1 it is the largest over $M_0 \in \{3, 5, 10, 20\}$ and $M_{2} = N_{2} \in \{10, 20, 30, 40\}$ among the optima that the mesh comparison of appendix~\ref{AppendixSineMeshes} finds resolved. At $\Pen = 10^{5.5}$ and $10^{6}$ it is the optimum with $M_{2} = N_{2} = 40$ and $M_0 = 20$, on the finer mesh on which it is re-evaluated. For Construction 2, at $A_{\mathrm{max}} = 0.2$, 0.4, 0.8, and 1.6, it is the larger of the optima from the structured and the space-filling random starts, in the box of height $H_{\mathrm{box}}$, with its gain over Construction 1 in percent.}
\label{tab:best-nuv}
\end{table}

\subsubsection{The balance between diffusion and advection}
\label{SectionTradeoff}
\label{SectionNuvOptima}
The heat carried out of the channel is the flux times the mean temperature of the fluid at the outlet \eqref{eq:Tout}, $\Nus_{\mathrm{v}} = Q\,\overline{T}_{\mathrm{out}}$. In a slow flow, the exiting fluid is near the wall temperature, but little of it exits. The transport is then dominated by diffusion, and $\Nus_{\mathrm{v}}$ is limited by the flux. In a fast flow, only thin layers along the walls are heated. The transport is then dominated by advection, and the power spent moving the cold core is wasted. \citet{Alben_2024} found the same trade-off in the optimal walls and flows of planar convection, whose horizontal period settles at the boundary between a diffusion-dominated and a convection-dominated regime.

Only the straight channels with the least available space are dominated by diffusion. At $A_{\mathrm{max}} = 0.1$ and $\Pen = 10^{2}$ and $10^{2.5}$, and at $A_{\mathrm{max}} = 0.2$ and $\Pen = 10^{2}$, the channel reaches the maximum height permitted by its bounds, with the fluid exiting at $\overline{T}_{\mathrm{out}} = 0.98$, 0.80, and 0.75, respectively. All other optima lie between the two bounds. For $\Pen \geq 10^{3}$, $\overline{T}_{\mathrm{out}}$ ranges from 0.47 to 0.64 for Construction 1 and from 0.44 to 0.62 for Construction 2, while the flux increases by a factor of 20--30 over the same three decades of $\Pen$. Thus, the optimal geometries balance diffusion of heat across the channel with its advection along the channel. As the flow becomes faster, the channel narrows sufficiently to allow heat to continue reaching its center. A fixed channel and flow pattern could not do this, since at the power $\Pen^{2}$ the flux would be proportional to $\Pen$, and the outlet temperature would decrease as $\Pen$ increases. Conduction through the inlet is significant only at small $\Pen$. The heat conducted back out through the inlet, $\Nus_{\mathrm{in}}$, accounts for at most $16\%$ of $\Nus_{\mathrm{v}}$ and is less than $1\%$ for $\Pen \geq 10^{4}$.

\subsubsection{Width, wavelength, and wall length}
\label{SectionWidth}
\label{SectionWidthC1}
\label{SectionWidthC2}
\label{SectionWallLength}
\label{SectionWallLengthC1}
\label{SectionWallLengthC2}
\suppressfloats[t]
Two lengths describe the winding channel, its width and the spacing of its bends. The centerline of the channel is the curve halfway between its walls, $y_{\mathrm{c}} = y_{\mathrm{bot}} + H/2$, with arc length $L_{\mathrm{c}}$, and the mean width is the area of the channel divided by this length, $w = |\Omega|/L_{\mathrm{c}}$, which is the width of a straight strip with the same area and the same length. Where the channel runs steeply up or down, the distance between the walls across the flow is smaller than the vertical height $H$. The mean width $w$ can therefore be smaller than $H_{\mathrm{min}}$, the smallest value allowed for $H$, as happens in some of the optima at the largest $\Pen$. We do not measure the width along lines perpendicular to the centerline, because at sharp bends many of these lines run into the pockets beside the channel and no longer measure its width.

\begin{figure}[!ht]
    \centering
    \includegraphics[width=0.867\linewidth]{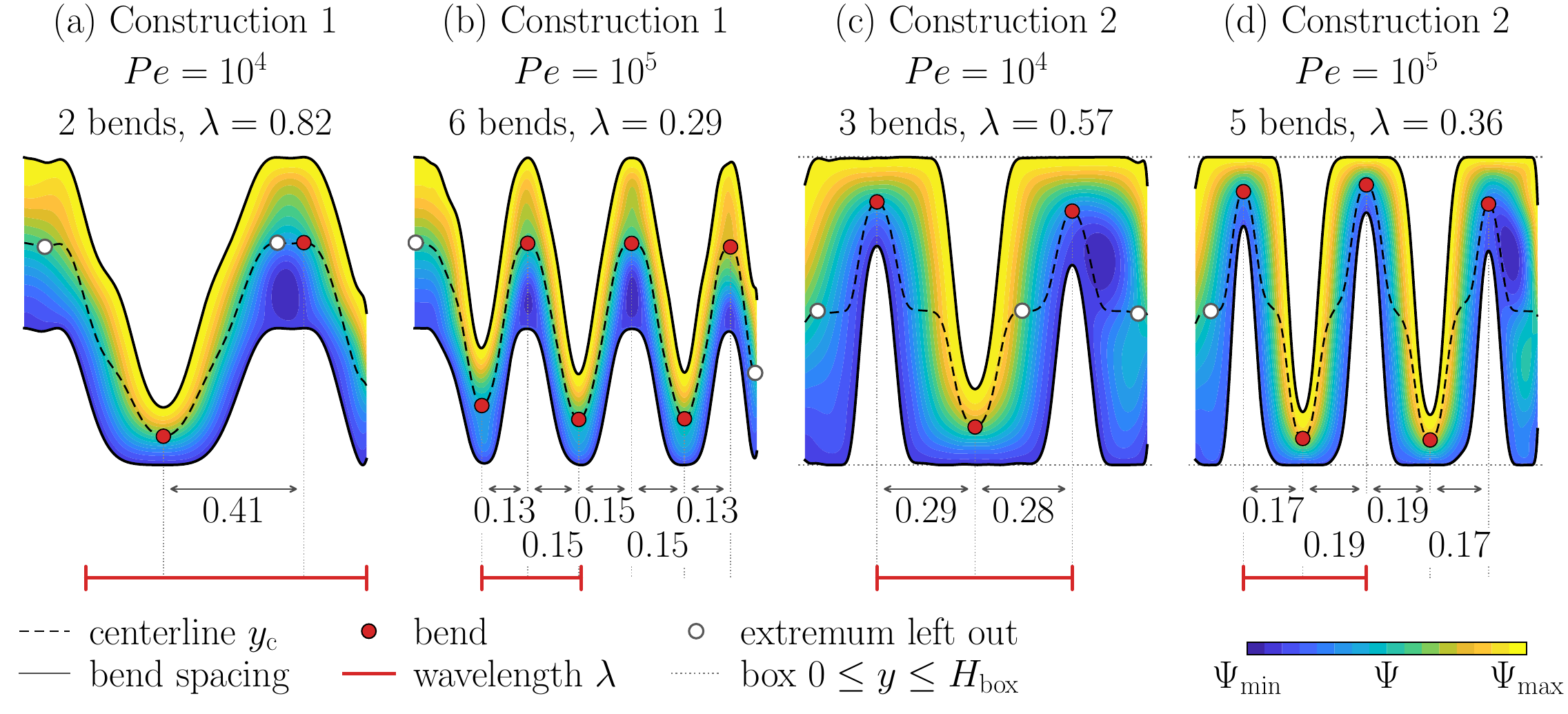}
    \caption{Bends and wavelength of the centerline for four optima at $A_{\mathrm{max}} = 0.2$, drawn to a common scale. (\textit{a},\,\textit{b}) Construction 1 and (\textit{c},\,\textit{d}) Construction 2 in its box (dotted), at $\Pen = 10^{4}$ and $10^{5}$ (figures~\ref{fig:nottoscale-a}(\textit{a}8,\,\textit{a}9) and~\ref{fig:c2-stream-a}(\textit{a}3,\,\textit{a}4)). The shading shows $\Psi$, the dashed curve is the centerline $y_{\mathrm{c}}$, and the filled dots mark the bends. The open circles mark smaller crests and troughs of $y_{\mathrm{c}}$ that are not counted as bends. These occur in pairs, with a small crest next to a small trough where $y_{\mathrm{c}}$ nearly levels off. Since the two are separated by at most $0.04$ in $x$, a single open circle marks each pair. The arrows give the spacings of successive bends, and the red bar has length $\lambda$ \eqref{eq:wavelength}.}
    \label{fig:wavelength-examples}
\end{figure}

\begin{figure}[!ht]
    \centering
    \includegraphics[width=0.8\linewidth]{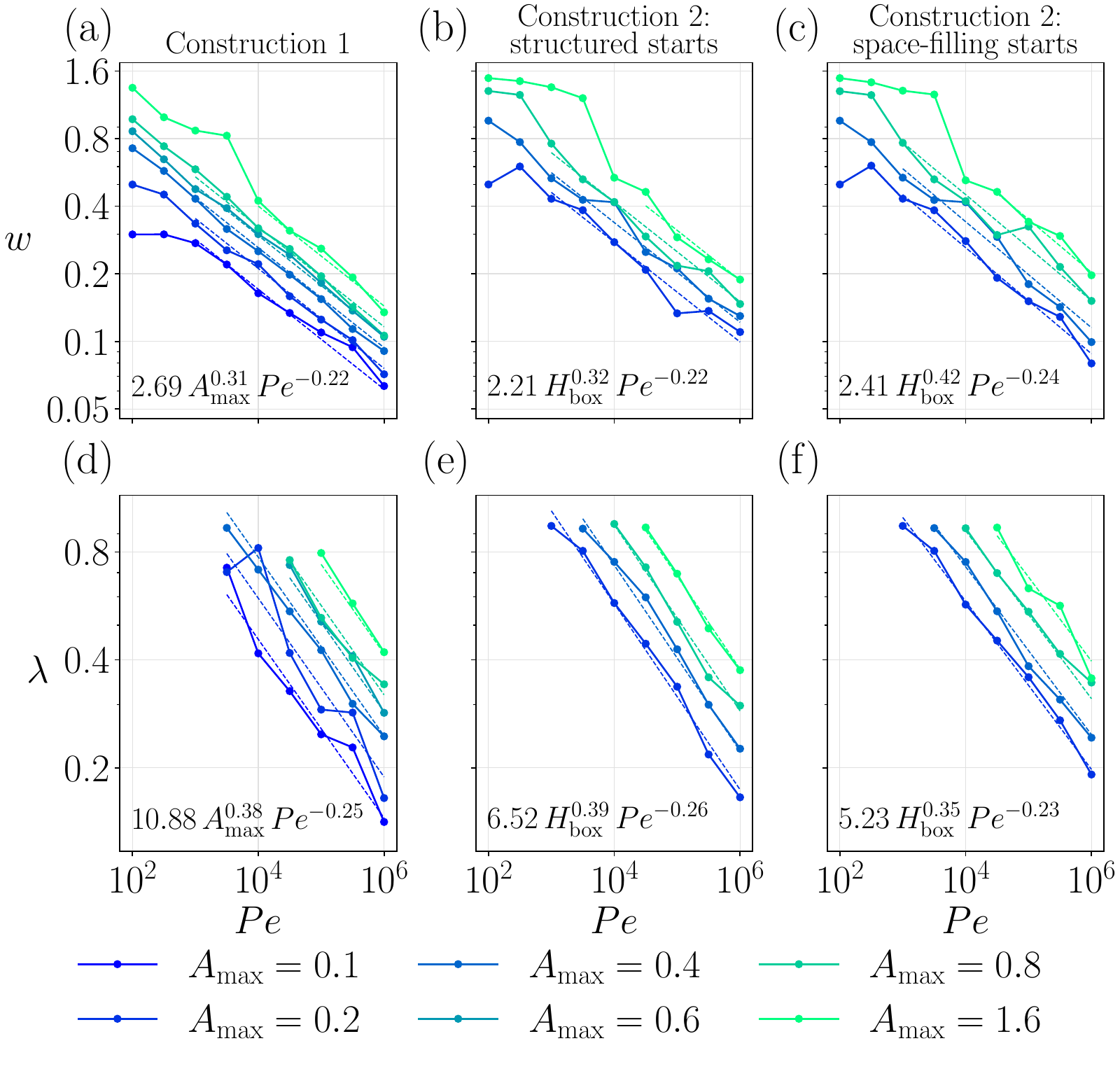}
    \caption{Mean width $w$ (\textit{a}--\textit{c}) and wavelength $\lambda$ of the centerline (\textit{d}--\textit{f}) of the optima, with one curve per $A_{\mathrm{max}}$. The columns show Construction 1, the best over $M_0$ at each $A_{\mathrm{max}}$ and $\Pen$ (\textit{a},\,\textit{d}), and Construction 2 from the structured starts (\textit{b},\,\textit{e}) and from the space-filling random starts (\textit{c},\,\textit{f}). The dashed lines are least-squares fits, $C A_{\mathrm{max}}^{a}\Pen^{b}$ for Construction 1 and $C H_{\mathrm{box}}^{a}\Pen^{b}$ for Construction 2, each evaluated along its curve. The fits of $w$ use the optima at $\Pen \ge 10^{3}$, except the wide channels at $A_{\mathrm{max}} = 1.6$ and $\Pen = 10^{3}$ and $10^{3.5}$ in Construction 1 and $\Pen = 10^{3}$--$10^{4}$ in Construction 2. The fits of $\lambda$ use all the optima with two or more bends. All axes are logarithmic.}
    \label{fig:width}
\end{figure}

\begin{figure}[!ht]
    \centering
    \includegraphics[width=0.8\linewidth]{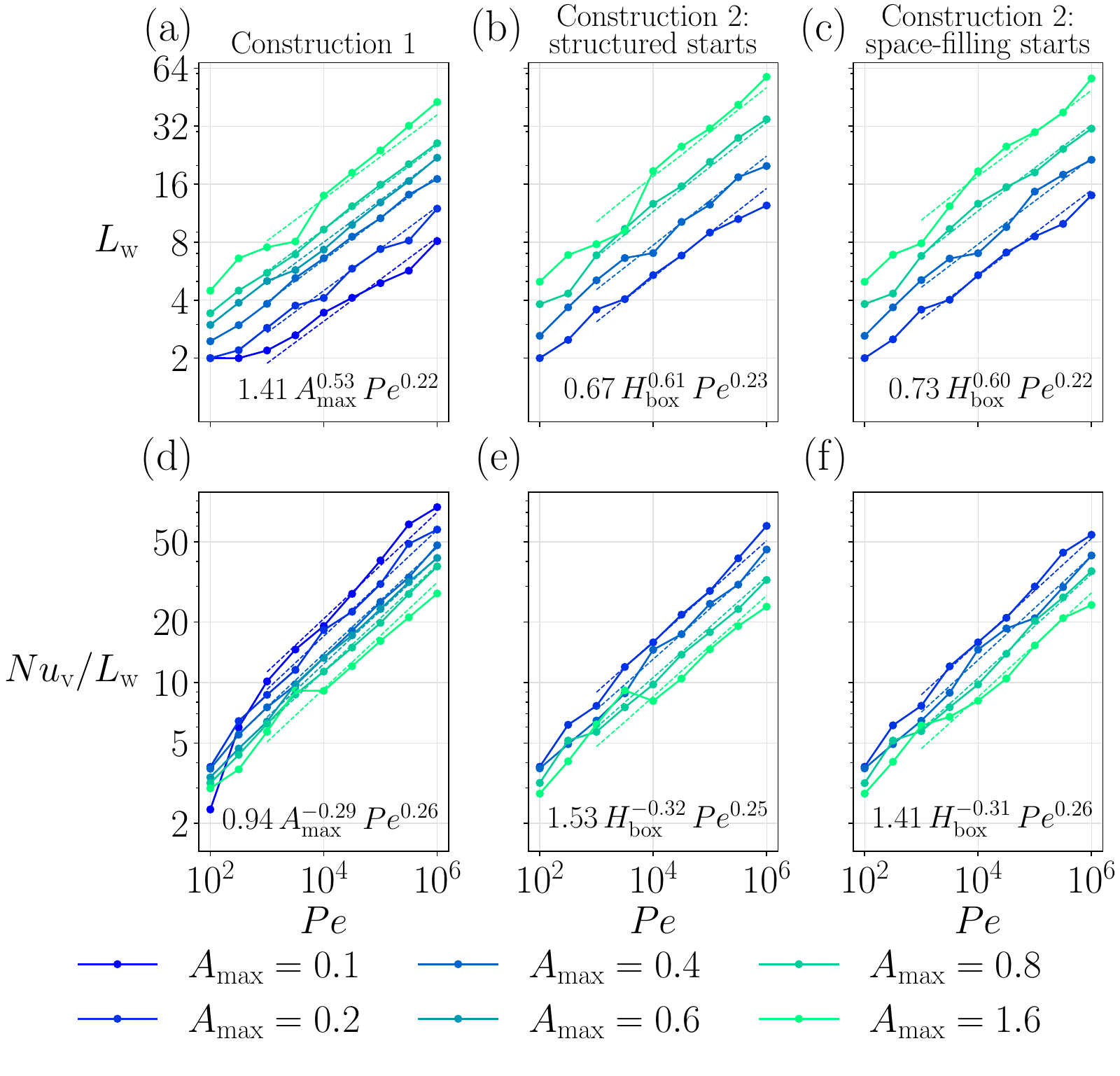}
    \caption{Total wall length $L_{\mathrm{w}}$ (\textit{a}--\textit{c}) and $\Nus_{\mathrm{v}}/L_{\mathrm{w}}$ (\textit{d}--\textit{f}) of the optima of figure~\ref{fig:width}, in the same layout. The dashed lines are least-squares fits over $\Pen \ge 10^{3}$, of the same forms. All axes are logarithmic.}
    \label{fig:wall-length}
\end{figure}
The wavelength $\lambda$ is estimated as twice the mean spacing in $x$ between successive bends of the channel centerline. We find it from the bends of the centerline (figure~\ref{fig:wavelength-examples}). A bend is defined as a crest or a trough of $y_{\mathrm{c}}$ whose size exceeds $10\%$ of a reference height, which is the vertical extent of the channel, $\max y_{\mathrm{top}} - \min y_{\mathrm{bot}}$, for Construction 1, and $H_{\mathrm{box}}$ for Construction 2. The centerline drops on both sides of a crest, and the size of the crest is defined as the smaller of the two drops. Each drop is measured down to the lowest point that the centerline reaches before the next crest or the channel end. The size of a trough is found in the same way. Crests and troughs alternate in every optimum, so the wavelength is twice the mean spacing in $x$ of successive bends,
\begin{equation}
    \lambda = \frac{2}{n_{\mathrm{b}} - 1}\sum_{i=1}^{n_{\mathrm{b}}-1}\left(x_{i+1} - x_{i}\right) = \frac{2\left(x_{n_{\mathrm{b}}} - x_{1}\right)}{n_{\mathrm{b}} - 1},
    \label{eq:wavelength}
\end{equation}
for an optimum with $n_{\mathrm{b}} \ge 2$ bends at $x_{1} < x_{2} < \cdots < x_{n_{\mathrm{b}}}$. Since only a few bends fit in a channel of unit length, $\lambda$ changes in coarse steps, and for Construction 1 its fits are less precise than those of $w$.

Figure~\ref{fig:width} shows $w$ and $\lambda$ for the optima of both constructions, and figure~\ref{fig:wall-length} the total length of their two walls, $L_{\mathrm{w}}$, with power laws fitted to them (for Construction 2, in terms of $H_{\mathrm{box}}$, which sets the vertical space available). From $\Pen \geq 10^{3}$, the channels narrow as $\Pen^{-0.22}$ to $\Pen^{-0.24}$ (with median misfits of 4--8\%), to widths of 0.06--0.13 for Construction 1 and 0.08--0.20 for Construction 2 at $\Pen = 10^{6}$. The wavelength decreases at nearly the same rate, as $\Pen^{-0.23}$ to $\Pen^{-0.26}$, so the ratio $\lambda/w$ changes little, staying between 2.2 and 3.7 (median 2.8) for Construction 1 and between 1.7 and 2.5 (median 2.1) for Construction 2. As the channel narrows, its bends move closer together, so more of them fit between the inlet and the outlet. The vertical distance between successive bends hardly changes with $\Pen$, so the channel also becomes steeper. The walls lengthen at the rate at which the channel narrows, as $\Pen^{0.22}$ to $\Pen^{0.23}$, from $L_{\mathrm{w}} = 2.0$ for the straight optima at $\Pen = 10^{2}$ to 43 for Construction 1 and 57 for Construction 2 at $A_{\mathrm{max}} = 1.6$ and $\Pen = 10^{6}$. The area of the channel, $|\Omega| = wL_{\mathrm{c}}$, therefore hardly changes with $\Pen$ (as $\Pen^{-0.01}$ in the channels with bends of Construction 1, and as $\Pen^{-0.02}$ to $\Pen^{-0.03}$ in those of Construction 2). The channel fills nearly the same share of the space available to it at every $\Pen$, and trades width for length.

The optima at different $A_{\mathrm{max}}$ therefore resemble each other once $\Pen$ is shifted. Multiplying $A_{\mathrm{max}}$ by 4 and $\Pen$ by 10 nearly restores the width and the wavelength. By the fits of Construction 1 they change by the factors $4^{0.31}\,10^{-0.22} \approx 0.93$ and $4^{0.38}\,10^{-0.25} \approx 0.95$. In the 15 such pairs of optima of Construction 1, for $A_{\mathrm{max}} = 0.1$, 0.2, and 0.4 and $\Pen = 10^{3}$, $10^{3.5}$, \ldots, $10^{5}$, the two optima have the same number of bends in 9 pairs and differ by one bend in the other 6, and the optimum in the taller region is 0.83--1.03 times as wide as the other (median 0.92). In the 10 such pairs of Construction 2, the numbers of bends agree in 8 and differ by one in the other 2 (figure~\ref{fig:regime-tiles}).

\FloatBarrier
\subsubsection{Scaling of \texorpdfstring{$\Nus_{\mathrm{v}}$}{Nu\_v} with \texorpdfstring{$\Pen$}{Pe}}
\label{SectionScaling}
\label{SectionScalingC1}
\label{SectionScalingC2}
\begin{figure}[!ht]
    \centering
    \includegraphics[width=0.8\linewidth]{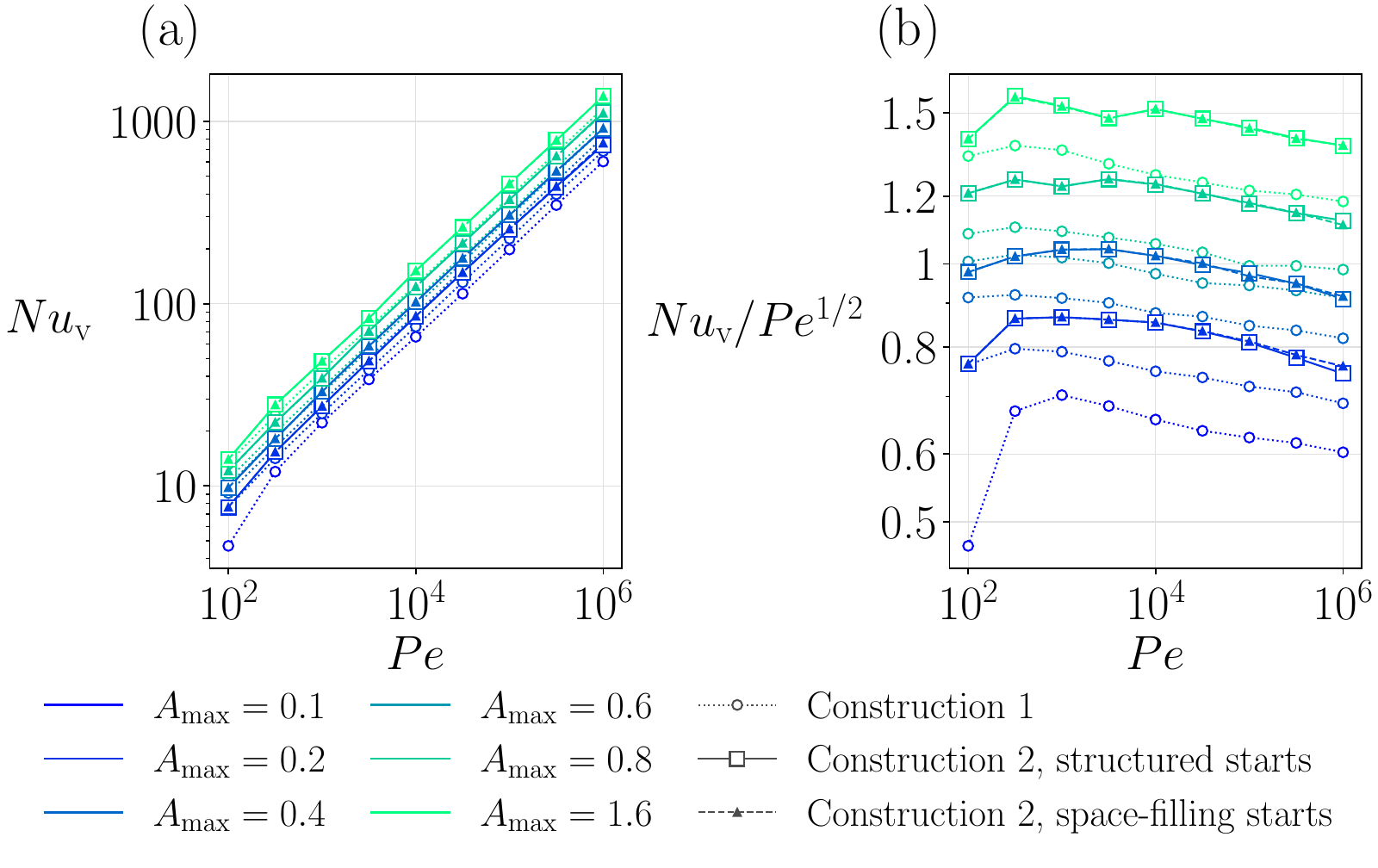}
    \caption{$\Nus_{\mathrm{v}}$ of the optima, with one color per $A_{\mathrm{max}}$, for Construction 1, the best over $M_0$ at each $A_{\mathrm{max}}$ and $\Pen$ (circles, dotted lines), and for Construction 2 from the structured starts (squares, solid lines) and from the space-filling random starts (filled triangles, dashed lines). Panel (\textit{a}) shows $\Nus_{\mathrm{v}}$, and panel (\textit{b}) shows $\Nus_{\mathrm{v}}/\Pen^{1/2}$. All axes are logarithmic.}
    \label{fig:scaling}
\end{figure}

Over $\Pen = 10^{2}$--$10^{6}$, least-squares fits of $\Nus_{\mathrm{v}}$, linear in $\log A_{\mathrm{max}}$ or $\log H_{\mathrm{box}}$ and in $\log\Pen$, give
\begin{equation}
    \begin{aligned}
        \Nus_{\mathrm{v}} &\approx 1.23\,A_{\mathrm{max}}^{0.25}\,\Pen^{0.489} &&\text{(Construction 1)},\\
        \Nus_{\mathrm{v}} &\approx 0.98\,H_{\mathrm{box}}^{0.29}\,\Pen^{0.486} &&\text{(Construction 2)}.
    \end{aligned}
    \label{eq:scaling-fits}
\end{equation}
The fit of Construction 1 uses all 54 optima, the best over $M_0$ at each of the six $A_{\mathrm{max}}$ and nine $\Pen$. The fit of Construction 2 uses all 36 cases, with the better of the optima from the structured and the space-filling starts in each case. Fits to the optima from each kind of start give the same three values to the digits shown. The corresponding $\Nus_{\mathrm{v}}$ values differ by at most $2\%$ (figure~\ref{fig:scaling}).

In Construction 2, $H_{\mathrm{box}}$ is the height of the box in which each optimum was computed. At fixed $A_{\mathrm{max}}$ it changes with $\Pen$, from 0.50--0.90 at $A_{\mathrm{max}} = 0.2$ to 4.53--6.55 at $A_{\mathrm{max}} = 1.6$. The optima of Construction 1 are within about $10\%$ of their fit, except the straight channel at $A_{\mathrm{max}} = 0.1$ and $\Pen = 10^{2}$, which is limited by its flux and lies $28\%$ below it. Those of Construction 2 lie within $5.7\%$ of their fit, with a median deviation of $1.5\%$. At fixed $A_{\mathrm{max}}$, the exponent between successive decades of $\Pen$ is 0.47--0.50 from $\Pen = 10^{3}$ to $10^{6}$ for Construction 1. For Construction 2 it decreases slowly, from 0.49--0.50 between $\Pen = 10^{3}$ and $10^{4}$ to 0.47--0.48 between $10^{5}$ and $10^{6}$. These exponents are larger than the $\Nus \sim \Pen^{2/5}$ of the nearly unidirectional optimal flows in a straight channel of unit height \citep{Alben2017} and close to the $\Pen^{0.48}$ of the wavy optimal flows of \citet{PrabalaAlben2026}, although those results are for the total wall heat flux $\Nus$. They are also lower than the $\Pen^{2/3}$ that bounds the heat transport by any incompressible flow of a given power between two walls \citep{TobascoDoering2017}, which the optimal walls and flows of \citet{Alben_2024} attain in planar wall-to-wall heat transport.

At every $\Pen \ge 10^{2.5}$, $\Nus_{\mathrm{v}}$ roughly doubles from $A_{\mathrm{max}} = 0.1$ to 1.6 (by a factor of 1.9--2.0). The heat carried out per unit wall length, $\Nus_{\mathrm{v}}/L_{\mathrm{w}}$ (figure~\ref{fig:wall-length}(\textit{d}--\textit{f})), decreases as the space increases, but the longer walls more than make up for it. At every $\Pen \ge 10^{3}$ the largest $\Nus_{\mathrm{v}}/L_{\mathrm{w}}$ occurs at the smallest space constraint, whereas the largest $\Nus_{\mathrm{v}}$ occurs at the largest. In both constructions, the increase of $\Nus_{\mathrm{v}}$ nearly as $\Pen^{1/2}$ is shared nearly equally between longer walls, about $\Pen^{0.22}$, and more heat carried out per unit wall length, about $\Pen^{0.26}$. Because the outlet temperature changes little over $\Pen \geq 10^{3}$, the flux increases at nearly the rate of $\Nus_{\mathrm{v}}$, with fitted exponents of 0.47--0.48. For the design of a cooling channel this suggests that, as the pumping power $\Pen^{2}$ increases, the coolant flux should increase nearly as $\Pen^{1/2}$, the fourth root of the pumping power, with the coolant heated by about half to two-thirds of the temperature difference between the inlet and the walls.

At the largest $\Pen$ the values of both constructions may increase further with more wall and flow coefficients, as the channels narrow and the number of bends increases. Those of Construction 1 are not converged in $M_0$ (\S~\ref{AppendixSineModes}), and the slow decrease of the exponent of Construction 2 above $\Pen = 10^{4}$ may come in part from its fixed numbers of coefficients, $K = 48$ and $M_{2} = N_{2} = 40$.

\subsection{The flow inside the channels}
\label{SectionFlowInside}
The evolution of the optima also happens inside the channel. We look first at the velocity across the channel, where the first backflow appears, and then at the eddies.

\subsubsection{Horizontal velocity across the channel}
\label{SectionProfiles}
\label{SectionProfilesC1}
\label{SectionProfilesC2}

\begin{figure}[!ht]
    \centering
    \includegraphics[width=0.89\linewidth]{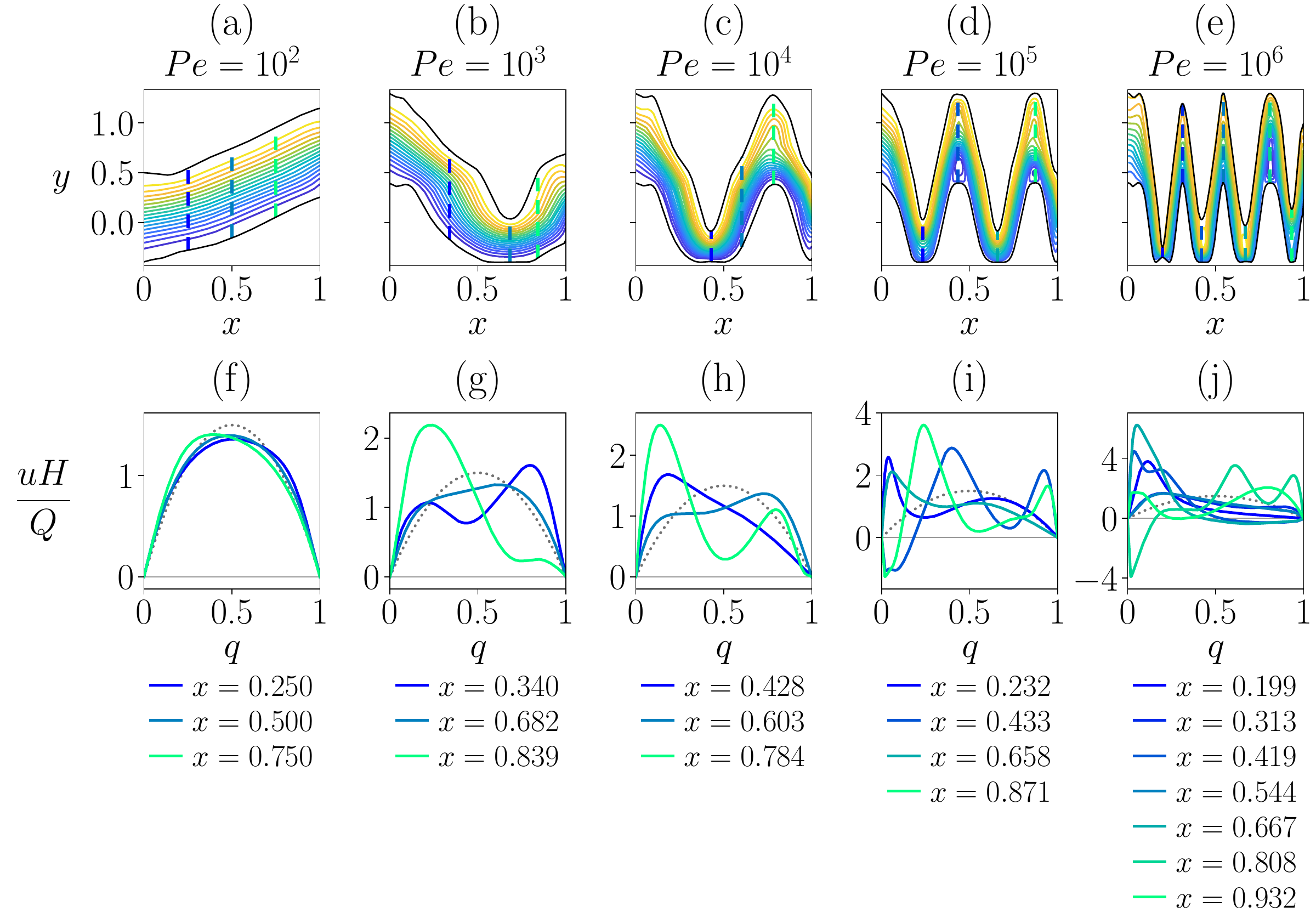}
    \caption{Horizontal velocity across the channel in the optima of Construction 1 at $A_{\mathrm{max}} = 0.4$ (figure~\ref{fig:nottoscale-a}(\textit{a}11--\textit{a}15)). (\textit{a}--\textit{e}) Streamlines, not drawn to scale, with the sampling lines (dashed). (\textit{f}--\textit{j}) The velocity $uH/Q$ along these lines against the fractional height $q$ (solid curves, each in the color of its line), with the Poiseuille profile $6q(1 - q)$ at the inlet and outlet (dotted).}
    \label{fig:profiles-c1}
\end{figure}
\suppressfloats[t]
\begin{figure}[!ht]
    \centering
    \includegraphics[width=\linewidth]{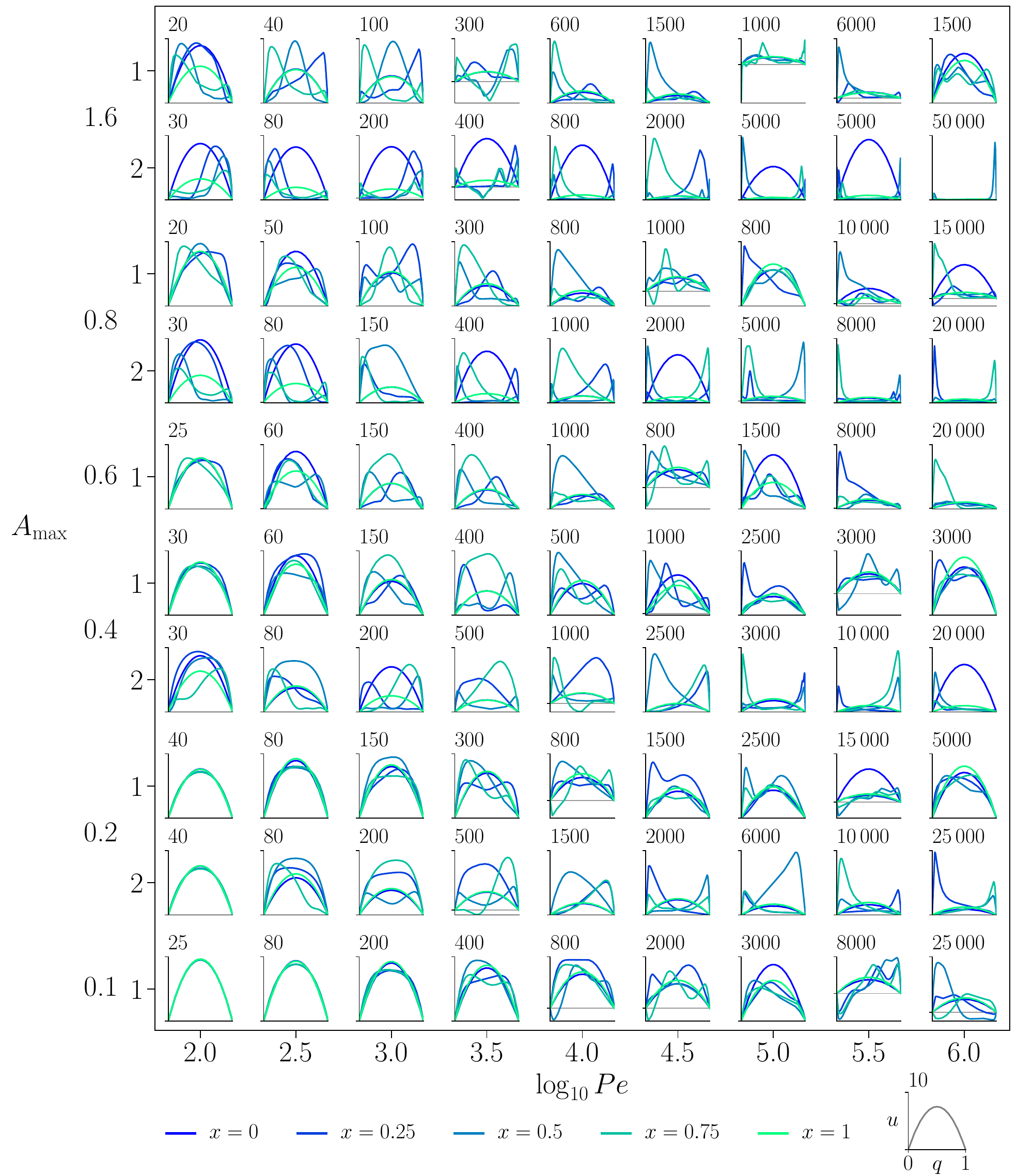}
    \caption{The horizontal velocity $u$ against the fractional height $q$ at $x = 0$, 0.25, 0.5, 0.75, and 1 (colors in the key) for every optimum, in the layout of figure~\ref{fig:regime-tiles}. Rows labeled 1 show Construction 1, rows labeled 2 Construction 2 (the better optimum of the two kinds of starts), and the columns are $\Pen = 10^{2}$, $10^{2.5}$, \ldots, $10^{6}$. Here $u$ is not divided by $Q/H$. Each panel has its own scale of $u$, from 0 to the value written above it, as in the sample panel at the lower right. Where $u$ is negative by more than $2\%$ of its largest value in a panel, the scale extends below 0 and a thin gray line marks $u = 0$.}
    \label{fig:profiles-all}
\end{figure}

To see how the throughflow is spread across the channel, and where the fluid moves backward, we sample the horizontal velocity along vertical lines $x = \mathrm{constant}$, where
\begin{equation}
    u = \frac{\partial \Psi}{\partial y} = \frac{1}{H(x)}\,\frac{\partial \Psi}{\partial q}.
    \label{eq:u-profile}
\end{equation}
We plot $uH/Q$ against $q$, the height above the lower wall as a fraction of the local height of the channel. The mean of $uH/Q$ over $0 \le q \le 1$ is 1 at every $x$, and $uH/Q$ is negative where the fluid moves backward, toward the inlet. In the Poiseuille flow at the inlet and the outlet, $uH/Q = 6q(1 - q)$, which is at most 1.5.

Figure~\ref{fig:profiles-c1} shows these profiles in the optima of Construction 1 at $A_{\mathrm{max}} = 0.4$, along lines placed at the bends of each optimum and at the centers of its eddies that lie more than 0.03 from a bend (\S~\ref{SectionEddies}), with lines added halfway between them, or halfway to the inlet and the outlet, where these are fewer than three, and at $x = 0.25$, 0.5, and 0.75 in an optimum with neither. At $\Pen = 10^{2}$ the channel has no bend, and its profiles are close to the Poiseuille profile. At $\Pen = 10^{3}$ and $10^{4}$, the channel bends but has no eddy. The profiles are skewed, with the fastest fluid near one wall, at up to 2.19 and 2.50 times the mean velocity, but the fluid moves downstream along all of these lines. The same nearly holds in every optimum of Construction 1 without an eddy, in which $uH/Q \ge -0.034$ along all the lines.

In the winding channels the first eddies appear at $\Pen = 10^{4}$--$10^{5}$, depending on $A_{\mathrm{max}}$. At $A_{\mathrm{max}} = 0.2$, 0.4, and 0.8 they lie on the lower wall, at a crest of the channel or just upstream of one, and turn with the throughflow. Along a line through such an eddy, the fluid moves backward in a layer near the lower wall, 12--22\% of the height of the channel, at up to 1.1--1.9 times the mean velocity, and the throughflow passes above it in a narrower band, and faster. The largest $uH/Q$ increases from 1.95--2.50 in the last optima without eddies to 2.23--4.67 in the first optima with them. As $\Pen$ increases, the eddies generally become larger and more numerous (figure~\ref{fig:profiles-c1}(\textit{d},\,\textit{e},\,\textit{i},\,\textit{j})). At $A_{\mathrm{max}} = 0.4$ and $\Pen = 10^{6}$ the largest eddy reverses the flow at up to 3.9 times the mean velocity, and the throughflow passes the two eddies on the upper wall at up to 4.5 and 6.3 times the mean velocity.

The optima of Construction 2 make the same transition, but most of their eddies form in the wide section between the last bend and the outlet. At $A_{\mathrm{max}} = 0.4$, an eddy fills this section at $\Pen = 10^{4}$, $10^{5}$, and $10^{6}$. The fluid moves backward over 36--37\% of the height of the channel, at up to 0.8--3.2 times the mean velocity, while the throughflow passes along the opposite wall, at up to 4.6--9.6 times the mean velocity. At the bends the fluid moves fastest close to a wall, at 2.7--4.2 times the mean velocity at $\Pen = 10^{5}$ and 4.7--9.3 times at $10^{6}$.

Figure~\ref{fig:profiles-all} shows $u$ at five fixed values of $x$ in every optimum of both constructions. The same changes appear throughout. As $\Pen$ increases, the profiles inside the channel become skewed toward one wall and develop several peaks, and $u$ becomes negative where a profile passes through or near an eddy.

\FloatBarrier
\subsubsection{Eddies}
\label{SectionEddies}
\label{SectionEddiesC1}
\label{SectionEddiesC2}

Fluid on a streamline with $\Psi < 0$ or $\Psi > Q$ circulates on closed streamlines. We call an eddy a connected region $\mathcal{E}$ of such fluid in which $\Psi$ leaves the range from 0 to $Q$ by more than $1\%$ of $Q$,
\begin{equation}
    \min_{\mathcal{E}} \Psi < -0.01\,Q \quad (\Psi < 0 \text{ in } \mathcal{E}) \qquad \text{or} \qquad \max_{\mathcal{E}} \Psi > 1.01\,Q \quad (\Psi > Q \text{ in } \mathcal{E}).
    \label{eq:eddy}
\end{equation}
Its center is the point where $\Psi$ is smallest or largest in $\mathcal{E}$.

\begin{figure}[!ht]
    \centering
    \includegraphics[width=0.8\linewidth]{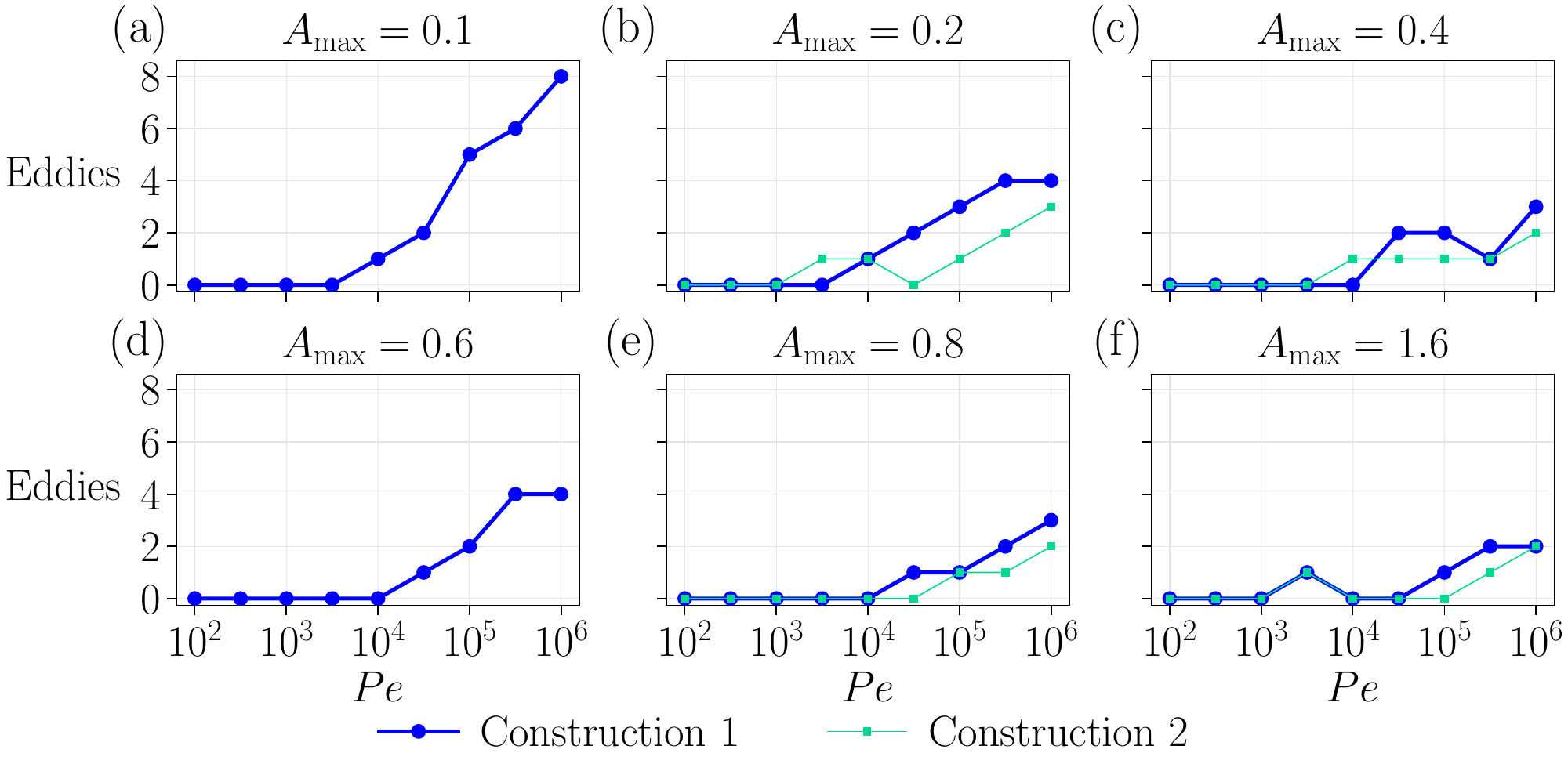}
    \caption{Number of eddies \eqref{eq:eddy} in the optima at each $A_{\mathrm{max}}$ (\textit{a}--\textit{f}) and $\Pen = 10^{2}$, $10^{2.5}$, \ldots, $10^{6}$, for Construction 1 (circles) and, at $A_{\mathrm{max}} = 0.2$, 0.4, 0.8, and 1.6, for Construction 2 (squares, the optimum with the larger $\Nus_{\mathrm{v}}$ from the two kinds of starts, as in figure~\ref{fig:c2-stream-a}). 
    }
    \label{fig:eddy-counts}
\end{figure}

Eddies form in some of the winding channel optima (figure~\ref{fig:eddy-counts}), generally appearing at $\Pen \ge 10^{3.5}$. One exception occurs at $A_{\mathrm{max}} = 1.6$ and $\Pen = 10^{3.5}$, where the wide channels have one eddy despite having no bends. The number of eddies generally increases with $\Pen$, reaching 2--8 in Construction 1 and 2--3 in Construction 2 at $\Pen = 10^{6}$. Despite this increase, eddies occupy at most $16\%$ of the channel. A few optima also contain small regions of closed streamlines within the throughflow ($0 < \Psi < Q$), mostly near the outlet in Construction 2. We do not count these regions as eddies.

\begin{figure}[!ht]
    \centering
    \includegraphics[width=0.75\linewidth]{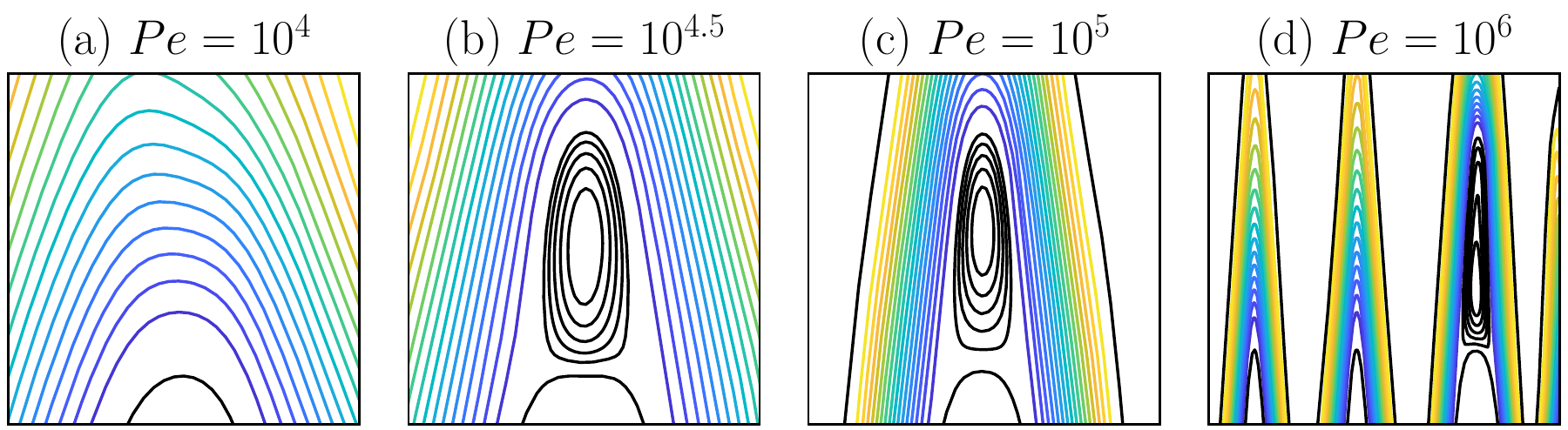}
    \caption{The eddies of Construction 1 at $A_{\mathrm{max}} = 0.4$ as $\Pen$ increases, in close-ups of a peak of the lower wall at a crest of the channel. (\textit{a}) $\Pen = 10^{4}$, the last optimum without an eddy, and (\textit{b})--(\textit{d}) the largest eddy at $\Pen = 10^{4.5}$, $10^{5}$, and $10^{6}$. The streamlines of the throughflow are colored by $\Psi$ as in figure~\ref{fig:nottoscale-a}, and those of the eddy and the walls are black. Each panel is a square drawn to scale, of side 0.29, 0.29, 0.41, and 0.79.}
    \label{fig:eddy-transition}
\end{figure}

In Construction 1, eddies effectively extend the walls into the channel. The lower wall is constrained by $A_{\mathrm{max}}$, and most of the eddies along it form near peaks whose heights are within $10\%$ of $A_{\mathrm{max}}$. Without an eddy, the throughflow passes over the tip of a wall peak (figure~\ref{fig:eddy-transition}(\textit{a})). Once an eddy forms, the throughflow instead passes over the eddy, as though the wall peak extended farther into the channel (figure~\ref{fig:eddy-transition}(\textit{b}--\textit{d})). Eddies also become taller relative to the local channel height as $\Pen$ increases. For example, at $A_{\mathrm{max}} = 0.4$, the largest eddy occupies $23\%$ of the local channel height at $\Pen = 10^{4.5}$ and $55\%$ at $\Pen = 10^{6}$. The eddies along the upper wall exhibit the same behavior, forming beneath troughs in the wall.

Nearly all eddies lie on a wall, and they carry heat from the wall to the throughflow. The fluid in an eddy never leaves it but goes around in a closed loop. It takes up heat as it moves upstream along the wall and passes this heat to the throughflow as it moves back downstream.
In Construction 2, where the walls can extend to the top of the box, eddies are less common between bends. Only 4 form in Construction 2, compared with 32 in Construction 1 at the same values of $A_{\mathrm{max}}$. Instead, most of the eddies in Construction 2 (16 of 22) occur in the wide section between the last bend and the outlet (figure~\ref{fig:c2-stream-a}(\textit{a}8,\,\textit{a}9,\,\textit{a}14)). These results show that eddies occupy only a small fraction of the channel, act as extensions of the walls, and transfer the heat they absorb from the walls to the throughflow.
\FloatBarrier
\subsection{The effect of the wall construction}
\label{SectionConstructionEffect}
In both constructions, $\Nus_{\mathrm{v}}$ increases with $\Pen$ at nearly the same rate, but at the same $A_{\mathrm{max}}$ and $\Pen$ the optimum of Construction 2 has a $\Nus_{\mathrm{v}}$ up to $19\%$ larger. We first compare the two constructions in the same box. We then compare optima of Construction 1 found with different numbers of wall and flow modes, to see how much these parameters affect $\Nus_{\mathrm{v}}$.

\subsubsection{Construction 2 against Construction 1 in the same box}
\label{SectionKnobResults}
\label{SectionBoxGain}
\label{SectionSameBoxResults}
Since start (i) of the structured starts is based on an optimum of Construction 1, we also optimized every case from the space-filling random starts, which do not depend on any earlier optimum.
Table~\ref{tab:best-nuv} reports the better of the two optima for every case. The two types of starts reach nearly the same values of $\Nus_{\mathrm{v}}$. For $\Pen \le 10^{4}$, the difference is at most $0.24\%$. For $\Pen \ge 10^{4.5}$ the space-filling starts give values that are between $1.18\%$ lower and $2.01\%$ higher than those from the structured starts.

For every case in the same box, Construction 2 achieves a larger $\Nus_{\mathrm{v}}$ than Construction 1. Construction 2 increases $\Nus_{\mathrm{v}}$ by up to $19\%$. The improvement is largest for $\Pen = 10^{4}$--$10^{5}$, reaching 15--19\% for $A_{\mathrm{max}} \geq 0.4$, before decreasing to 10--16\% at $\Pen = 10^{6}$. These gains are largely unchanged when the Construction 1 optima are re-evaluated using the discretization of Construction 2 (appendix~\ref{AppendixSineMeshes}).

Two features of Construction 2 account for this improvement. First, its walls are longer, by a median factor of 1.22 over the 36 cases. For $\Pen \geq 10^{3.5}$, they transfer 2--13\% more heat than the walls of Construction 1, even though the heat flux per unit wall length is lower. Second, the sloped walls where they meet the outlet allow additional heat to enter through the outlet by conduction ($\Nus_{\mathrm{out}} < 0$ in \eqref{eq:heat-balance}), which is then carried out by the flow. Whenever the two optima differ, Construction 2 takes in more heat through the outlet. This contribution accounts for a median of $16\%$ of its $\Nus_{\mathrm{v}}$ at $\Pen \leq 10^{5}$, compared with $8\%$ for Construction 1. It explains most of the improvement at $\Pen \leq 10^{3}$, about half at $\Pen = 10^{3.5}$--$10^{5}$, and about a quarter at $\Pen = 10^{5.5}$ and $10^{6}$. Thus, the improved heat transfer in Construction 2 comes from both its longer walls and the additional heat conducted through the outlet.

\subsubsection{Numbers of wall and flow modes}
\label{AppendixSineModes}

\begin{figure}[!ht] 
    \centering
    \includegraphics[width=0.8\linewidth]{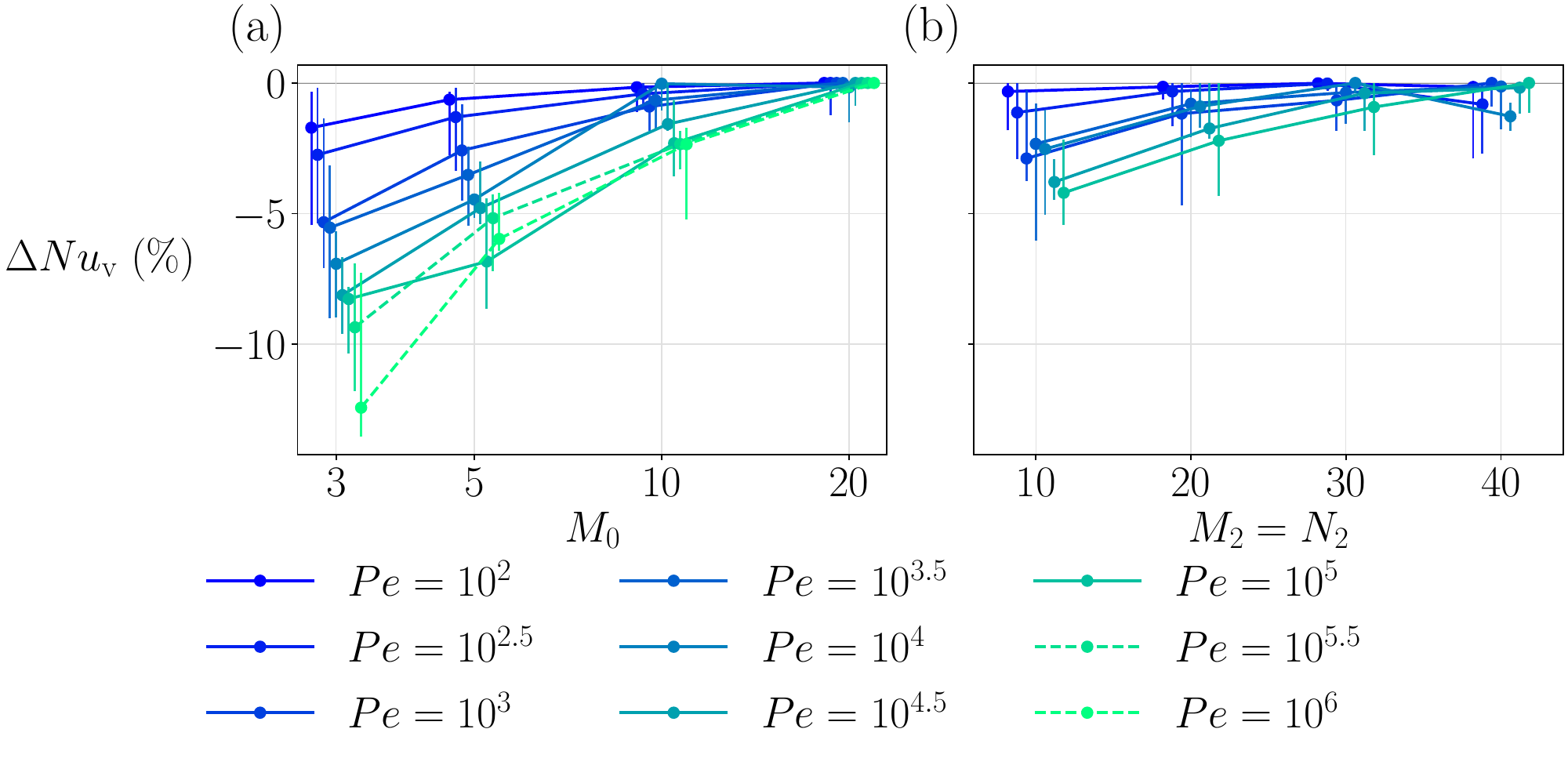}
    \caption{Change of $\Nus_{\mathrm{v}}$ of the optima of Construction 1 with (\textit{a}) $M_0$, which sets the number of wall modes ($M_0 + 1$), and (\textit{b}) $M_{2} = N_{2}$, the number of flow modes at $\Pen \le 10^{5}$. The change is $\Delta\Nus_{\mathrm{v}} = 100\,(\Nus_{\mathrm{v}}/\Nus_{\mathrm{v}}^{\max} - 1)$ percent, where $\Nus_{\mathrm{v}}^{\max}$ is the largest $\Nus_{\mathrm{v}}$ over the numbers of modes at the same $A_{\mathrm{max}}$ and $\Pen$. Each point is the median over $A_{\mathrm{max}}$, and each bar shows the range over $A_{\mathrm{max}}$. Runs with $\Nus_{\mathrm{v}}$ less than half or more than three times the median at the same $A_{\mathrm{max}}$ and $\Pen$ are left out. The curves are shifted slightly apart so that the bars do not overlap. In (\textit{a}) each $\Nus_{\mathrm{v}}$ is the largest over $M_{2} = N_{2}$ and the starts, and in (\textit{b}) the largest over $M_0$ and the starts. The dashed curves ($\Pen = 10^{5.5}$ and $10^{6}$) also include runs with $M_0 = 5$, 10, and 20 started from the optimum with the next smaller $M_0$.}
    \label{fig:mode-convergence}
\end{figure}

In Construction 1, the lower wall and channel height are each described by $M_0 + 1$ wall modes, and the flow by $M_2 N_2$ flow modes. Figure~\ref{fig:mode-convergence} compares $\Nus_{\mathrm{v}}$ at each number of modes with the largest value over all of them. The number of wall modes has a greater effect on $\Nus_{\mathrm{v}}$ than the number of flow modes over the ranges shown.

 Fewer wall modes give a smaller $\Nus_{\mathrm{v}}$, especially at larger $\Pen$, where the best channels are narrow with long walls. With $M_0 = 3$, $\Nus_{\mathrm{v}}$ is smaller than $\Nus_{\mathrm{v}}^{\max}$ by a median of $1.7\%$ at $\Pen = 10^{2}$ and $12.4\%$ at $\Pen = 10^{6}$. At $\Pen = 10^{6}$, the channels with $M_0 = 3$ are wider than the best ones and have shorter walls. Increasing the number of flow modes also increases $\Nus_{\mathrm{v}}$, but to a lesser extent than increasing the number of wall modes. With $M_2 = N_2 = 10$, $\Nus_{\mathrm{v}}$ is smaller than $\Nus_{\mathrm{v}}^{\max}$ by a median of at most $4.2\%$ at $\Pen \leq 10^{5}$.

Some of these differences reflect the optimization procedure rather than the number of modes alone. At $\Pen \leq 10^{5}$, each run starts from a random design, and the optimization may converge to different local optima depending on the starting point. Consequently, a run with more modes does not necessarily achieve a larger $\Nus_{\mathrm{v}}$, even though it allows a larger set of possible designs. For example, every wall represented with $M_0 = 10$ can also be represented with $M_0 = 20$, yet $M_0 = 10$ gives the larger $\Nus_{\mathrm{v}}$ in 7 of the 42 cases at $\Pen \leq 10^{5}$, by up to $1.5\%$.
We exclude any optima that are under-resolved (appendix~\ref{AppendixSineMeshes}).

Overall, the optima of Construction 1 are converged to about $1\%$ with respect to the number of flow modes at $\Pen \leq 10^{5}$ and to about $2\%$ with respect to the number of wall modes at $\Pen \leq 10^{4.5}$. At larger $\Pen$, increasing the number of wall modes from $M_0 = 10$ to $M_0 = 20$ may still improve $\Nus_{\mathrm{v}}$, but the differences are generally small enough to characterize the behavior of the optima without further increasing the number of modes.

\FloatBarrier 
\section{Conclusions}
\label{SectionConclusions}

We have optimized the wall shapes and the steady flow together to maximize $\Nus_{\mathrm{v}}$, the heat carried out of a two-dimensional channel with two hot walls, at a fixed viscous power $\Pen^{2}$, for $\Pen = 10^{2}$--$10^{6}$. We used two constructions of the walls, Chebyshev-based sinusoidal walls bounded by an amplitude $A_{\mathrm{max}}$ (Construction 1), and B-spline walls free within the bounding box of an optimum of Construction 1 (Construction 2).

At small $\Pen$, the optima of both constructions are wide channels, either straight or sloping. As $\Pen$ increases, the channels become narrower and develop increasingly winding shapes with more bends. Their mean width decreases as $\Pen^{-0.22}$ to $\Pen^{-0.24}$, while the wavelength of the centerline decreases at nearly the same rate. In contrast, the vertical distance between successive bends changes little. As a result, the channels become steeper, and their walls lengthen nearly as $\Pen^{0.22}$. At $\Pen = 10^{6}$, the channels of Construction 1 are 0.06--0.13 wide, with up to 13 bends, while those of Construction 2 are 0.08--0.20 wide, with up to 10 bends.

The flow within the channels also changes as $\Pen$ increases. Before eddies form, at $\Pen = 10^{4}$--$10^{5}$ depending on $A_{\mathrm{max}}$, the fluid in the optima of Construction 1 moves downstream nearly everywhere, with the fastest flow concentrated near one wall at the bends. Eddies then begin to form in the winding channels, mostly along the lower wall near peaks that approach the maximum allowed height, $A_{\mathrm{max}}$. The throughflow passes over these eddies as though the wall peaks extended farther into the channel. 
As $\Pen$ increases the eddies generally become taller, while together filling at most $16\%$ of the channel. They carry heat from the wall to the throughflow.  
In Construction 2, where the walls can extend to the top of the box, most eddies instead form in the wide sections near the ends of the channel.

In both constructions, $\Nus_{\mathrm{v}}$ increases as approximately $\Pen^{1/2}$, scaling as $A_{\mathrm{max}}^{0.25}\Pen^{0.49}$ for Construction 1 and $H_{\mathrm{box}}^{0.29}\Pen^{0.49}$ for Construction 2. This is faster than the $\Pen^{2/5}$ scaling of the unidirectional optima in a straight channel \citep{Alben2017}. The volume flux increases at the same rate, since from $\Pen = 10^{3}$ on the fluid leaves at a mean temperature of 0.44--0.64 of the wall temperature. The increase of $\Nus_{\mathrm{v}}$ with $\Pen$ comes nearly equally from longer walls and from more heat carried out per unit wall length. Larger boxes give a larger $\Nus_{\mathrm{v}}$ through longer walls alone, since the heat carried out per unit wall length is largest in the smallest box.

In the same boxes, Construction 2 achieves a $\Nus_{\mathrm{v}}$ up to $19\%$ higher than Construction 1, with a median increase of $14\%$. The largest gains occur at $\Pen = 10^{4}$--$10^{5}$. Its optima consist of narrow channels that span the full height of the box, whereas those of Construction 1 reach the top only through wide pockets. This improvement has two sources. First, the walls of Construction 2 are longer and, for $\Pen \geq 10^{3.5}$, give off more heat overall than those of Construction 1, despite transferring less heat per unit length. Second, the sloped walls at the outlet allow additional heat to enter the channel by conduction through the outlet, which is then carried out by the flow. Construction 2 has greater heat transfer through the outlet than Construction 1, accounting for most of the gain at $\Pen \leq 10^{3}$ and about half of it at $\Pen = 10^{3.5}$--$10^{5}$. Finally, structured and space-filling random starts yield values of $\Nus_{\mathrm{v}}$ that agree to within about $2\%$. This indicates that the improvement is due to the greater design freedom of Construction 2 within the box, rather than to the choice of starting design.

For the optima at $\Pen \leq 10^{5}$ in the same boxes, apart from the straight channel, heat conducted into the channel through the outlet, $-\Nus_{\mathrm{out}}$, accounts for 3--32\% of $\Nus_{\mathrm{v}}$ in Construction 1 and 7--40\% in Construction 2. Repeating the optimization with an objective function or outflow condition that excludes this contribution would show how the optima change when heat transfer through the outlet is removed.

A natural next step is to investigate unsteady flows, which in straight channels transfer more heat than optimal steady unidirectional flows at the same pumping power \citep{AlbenPrabalaGodek2024}. Other directions include extending the optimization to three-dimensional flows, which may yield further increases in heat transfer at the same power, and exploring $\Pen > 10^{6}$ to determine whether channel widths continue to decrease and $\Nus_{\mathrm{v}}$ continues to increase approximately as $\Pen^{1/2}$.

\FloatBarrier
\backsection[Acknowledgments]{The authors used Claude Opus 5.5 as a coding and writing assistant. The authors designed the study, checked the code, results, and derivations, and take full responsibility for the content of the paper.}

\backsection[Funding]{This work was supported by the NSF-DMS Applied Mathematics program, award number DMS-2204900, and the University of Michigan Rackham Merit Fellowship.}

\backsection[Declaration of interests]{The authors report no conflict of interest.}

\backsection[Data availability statement]{The data that support the findings of this study are available from the corresponding authors upon reasonable request.}

\FloatBarrier
\appendix

\section{Details of the optimizations}
\label{AppendixRuns}

This appendix describes the starting designs and the runs from which the optima of the two constructions are selected (\S~\ref{SectionStarts}).

\subsection{Construction 1}
\label{AppendixRunsC1}
Table~\ref{tab:runs-c1} gives the parameters of the runs. At $\Pen \le 10^{3.5}$ there are 32 optimizations for each $A_{\mathrm{max}}$ and $\Pen$, two for each pair of $M_0$ and $M_{2} = N_{2}$, with random $B_{jk}$ in the lowest $4\times4$ flow modes or in all of them. At $\Pen = 10^{4}$--$10^{5}$ there are 64, four for each pair, from two random seeds and two strengths of the base flow. At $\Pen = 10^{5.5}$ and $10^{6}$ there are 11, two from random starts for each $M_0$ and, for each $M_0 > 3$, one that continues from the best optimum at the next smaller $M_0$. These runs use JAX \citep{jax2018github}, a Python library for automatic differentiation. If their best optimum at some $M_0$ is not well resolved, we optimize it further on a finer mesh. For each $A_{\mathrm{max}}$, $\Pen$, and $M_0$ we keep the well-resolved optimum with the largest $\Nus_{\mathrm{v}}$.

\begin{table}[!ht]
\centering
\small
\setlength{\tabcolsep}{4pt}
\begin{tabular}{lccc}
\hline
 & $\Pen = 10^{2}$--$10^{3.5}$ & $\Pen = 10^{4}$--$10^{5}$ & $\Pen = 10^{5.5}$, $10^{6}$ \\
\hline
maximum amplitude $A_{\mathrm{max}}$ & 0.1, 0.2, 0.4, & 0.1, 0.2, 0.4, & 0.1, 0.2, 0.4, \\
 & 0.6, 0.8, 1.6 & 0.6, 0.8, 1.6 & 0.6, 0.8, 1.6 \\
\cmidrule[0.2pt]{1-4}
wall modes $M_0$ & 3, 5, 10, 20 & 3, 5, 10, 20 & 3, 5, 10, 20 \\
\cmidrule[0.2pt]{1-4}
flow modes $M_{2} = N_{2}$ & 10, 20, 30, 40 & 10, 20, 30, 40 & 40 \\
\cmidrule[0.2pt]{1-4}
$\psi_{\text{top,min}}$ & $0.025\,\Pen/\sqrt{12}$ & $0.025\,\Pen/\sqrt{12}$, $\Pen/\sqrt{12}$ & $\Pen/\sqrt{12}$ \\
\cmidrule[0.2pt]{1-4}
modes with random initial $B_{jk}$ & lowest $4\times4$, all & lowest $4\times4$ & lowest $3\times3$ \\
\cmidrule[0.2pt]{1-4}
random seeds & 1 & 2 & 2 \\
\cmidrule[0.2pt]{1-4}
continuation in $M_0$ & without & without & without for $M_0 = 3$, \\
 & & & with and without \\
 & & & for $M_0 = 5$, 10, 20 \\
\cmidrule[0.2pt]{1-4}
finite differences & second order & second order & fourth order \\
\cmidrule[0.2pt]{1-4}
gradient & adjoint & adjoint & adjoint with JAX \\
\cmidrule[0.2pt]{1-4}
BFGS optimizer & own MATLAB code & own MATLAB code & SciPy (Python) \\
\hline
\end{tabular}
\caption{Parameters of the optimizations of Construction 1 at each $\Pen$. The constant $\psi_{\text{top,min}}$ sets the strength of the base flow, and $B_{jk}$ are the coefficients of the flow modes.}
\label{tab:runs-c1}
\end{table}
\FloatBarrier

\subsection{Construction 2}
\label{AppendixRunsC2}
\begin{table}[!ht]
\centering
\small
\setlength{\tabcolsep}{4pt}
\begin{tabular}{lcc}
\hline
 & structured starts & space-filling random starts \\
\hline
$\Pen$ & $10^{2}$, $10^{2.5}$, \ldots, $10^{6}$ & $10^{2}$, $10^{2.5}$, \ldots, $10^{6}$ \\
\cmidrule[0.2pt]{1-3}
$A_{\mathrm{max}}$ of the box & 0.2, 0.4, 0.8, 1.6 & 0.2, 0.4, 0.8, 1.6 \\
\cmidrule[0.2pt]{1-3}
B-splines $K$ & 48 & 48 \\
\cmidrule[0.2pt]{1-3}
flow modes $M_{2} = N_{2}$ & 40 & 40 \\
\cmidrule[0.2pt]{1-3}
starting design & (i) optimum of Construction 1, & random channel \\
 & (ii) preliminary optimum, & \\
 & (iii) cosine-shaped channel, & \\
 & (iv) random channel & \\
\cmidrule[0.2pt]{1-3}
$\psi_{\text{top,min}}$ & $\Pen/\sqrt{12}$ & $\Pen/\sqrt{12}$ \\
\cmidrule[0.2pt]{1-3}
modes with random initial $B_{jk}$ & lowest $3\times3$ in (iii) and (iv) & all \\
\cmidrule[0.2pt]{1-3}
random seeds & 1 for (iii), 3 for (iv) & 32 \\
\cmidrule[0.2pt]{1-3}
iteration limit & 3000 at $\Pen \le 10^{5}$, & 200 for all 32, \\
 & 6000 at $\Pen = 10^{5.5}$ and $10^{6}$ & 1000 for the best 8, \\
 & & 6000 for the best 2 \\
\cmidrule[0.2pt]{1-3}
finite differences & fourth order & fourth order \\
\cmidrule[0.2pt]{1-3}
gradient & adjoint with JAX & adjoint with JAX \\
\cmidrule[0.2pt]{1-3}
BFGS optimizer & SciPy (Python) & SciPy (Python) \\
\hline
\end{tabular}
\caption{Parameters of the optimizations of Construction 2 from the structured starts and from the space-filling random starts, with the symbols of table~\ref{tab:runs-c1}.}
\label{tab:runs-c2}
\end{table}
\begin{figure}[!ht]
    \centering
    \includegraphics[width=\linewidth]{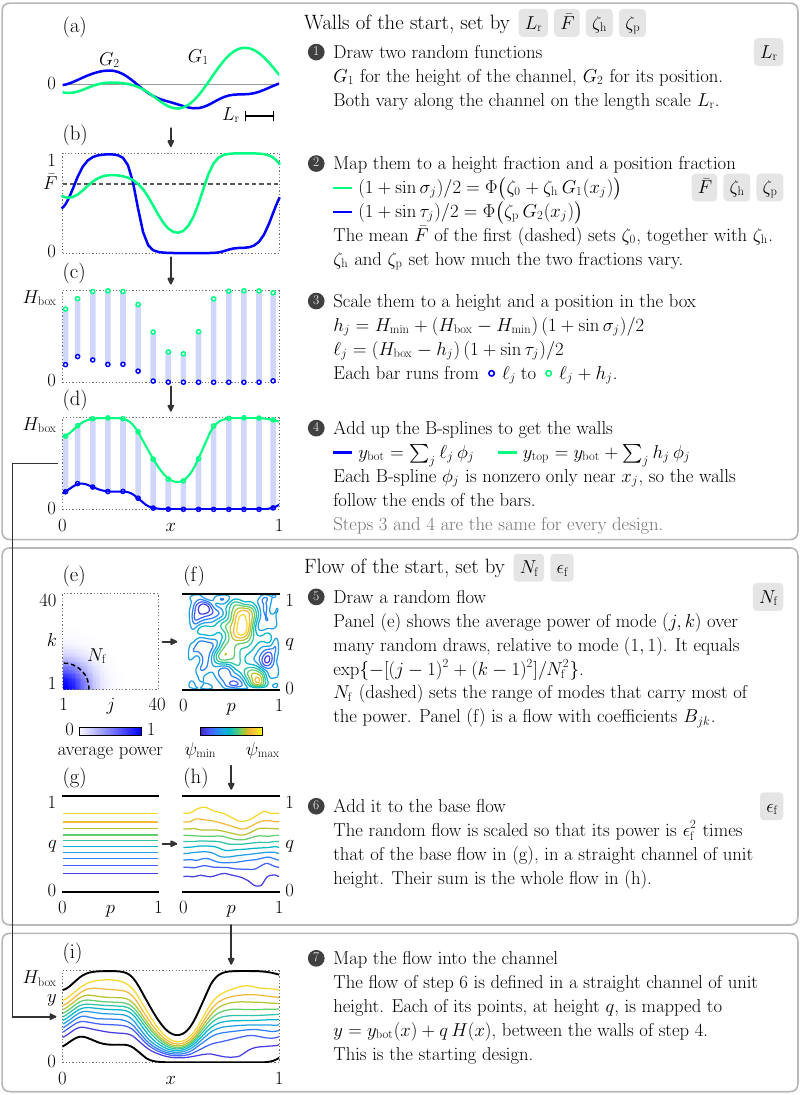}
    \caption{The seven steps used to construct a space-filling random start, illustrated for start (\textit{b}8) of figure~\ref{fig:starts-c2}, which has $L_{\mathrm{r}} = 0.13$, $\bar{F} = 0.69$, $\zeta_{\mathrm{h}} = 0.85$, $\zeta_{\mathrm{p}} = 2.2$, $N_{\mathrm{f}} = 10.6$, and $\epsilon_{\mathrm{f}} = 3.1$. Steps 1--4 give the walls. In (\textit{c}) and (\textit{d}) the box is dotted and the bars are drawn for every third $j$. Steps 5 and 6 give the flow in a straight channel of unit height. Panel (\textit{e}) shows the average power of each mode over many random draws, relative to that of mode $(1, 1)$. Step 7 maps this flow into the channel. The streamlines in (\textit{f}--\textit{i}) are colored by the stream function, from $\psi_{\mathrm{min}}$ to $\psi_{\mathrm{max}}$ in each panel. The channels in (\textit{c}), (\textit{d}), and (\textit{i}) are not drawn to scale.}
    \label{fig:start-steps}
\end{figure}
Table~\ref{tab:runs-c2} gives the parameters of the optimizations from the structured starts (i)--(iv) and from the space-filling random starts (\S~\ref{SectionStartsC2}). For each $A_{\mathrm{max}}$ and $\Pen$, all the starts use the bounding box of an available optimum of Construction 1. In 13 of the 36 cases, the box differs from the best Construction 1 optimum reported in table~\ref{tab:best-nuv} because the Construction 2 runs were started before that optimum was known.
At $\Pen = 10^{4.5}$ and $10^{5}$, better optima of Construction 1 were found later in five cases. At $\Pen = 10^{5.5}$ and $10^{6}$, Construction 1 had not yet been optimized. For these eight cases, we therefore used the same box for each $A_{\mathrm{max}}$ as at $\Pen = 10^{5}$. The boxes of the Construction 1 optima vary little over this range of $\Pen$, so the heights of the boxes we used differ from those of the best optima by at most $0.7\%$. 

Rescaling the optima of Construction 2 in these cases to the box of the best optimum changes their $\Nus_{\mathrm{v}}$ by at most $0.2\%$. Start (i) is the optimum that gave the box, with its walls fitted by B-splines and its flow coefficients kept. Start (ii) is an optimum from preliminary tests with fewer B-splines in boxes of other heights, rescaled to this box, also with its flow coefficients kept. Start (iii) is a channel of constant height whose centerline is a cosine function that runs from the bottom to the top of the box, with more bends at larger $\Pen$, and the three starts (iv) have random walls. The initial flow of starts (iii) and (iv) is the base flow plus a weak random flow. We scale the random flow so that, in a straight channel of unit height, its power would be $9\%$ of the power of the base flow. Since the random flow is scaled with the base flow, the value of $\psi_{\text{top,min}}$ only multiplies the whole stream function $\psi$, and it cancels in the normalized flow \eqref{eq:psi-normalized}. For each $A_{\mathrm{max}}$ and $\Pen$ there are six optimizations from the structured starts and 32 from the space-filling random starts, of which the best two run to the end. From each kind of start we keep the well-resolved optimum with the largest $\Nus_{\mathrm{v}}$.

The space-filling random starts test whether the optima depend on the starting designs. Their walls span a range of channel shapes, from wide to narrow and with few to many bends, and their flows range from highly oscillatory to nearly Poiseuille. Six parameters set each start. They are the length scale $L_{\mathrm{r}}$ of the walls (1/43 to 1/2), the mean height fraction $\bar{F}$ (0.05 to 0.95), the variation of the height $\zeta_{\mathrm{h}}$ (0 to 3) and of the position $\zeta_{\mathrm{p}}$ (0 to 3), the strength of the random flow $\epsilon_{\mathrm{f}}$ (0.01 to 10), and the number of its modes $N_{\mathrm{f}}$ (1 to 40). Figure~\ref{fig:start-steps} shows how they are used to construct a start. Four of them set the walls, in steps 1--4. Steps 1 and 2 give the two fractions of \eqref{eq:box-variables},
\begin{equation}
    \frac{1 + \sin\sigma_j}{2} = \Phi\big(\zeta_{0} + \zeta_{\mathrm{h}}\,G_{1}(x_j)\big), \qquad
    \frac{1 + \sin\tau_j}{2} = \Phi\big(\zeta_{\mathrm{p}}\,G_{2}(x_j)\big).
\end{equation}
Here $G_{1}$ and $G_{2}$ are independent Gaussian random functions with zero mean, unit variance, and correlation $\exp[-(x - x')^{2}/(2L_{\mathrm{r}}^{2})]$ between $x$ and $x'$, and $x_j$ is the mean of the five inner knots of $\phi_j$. The cumulative standard normal distribution $\Phi$ turns any number into a fraction between 0 and 1, so every start fits in the box. We set $\zeta_{0} = (1 + \zeta_{\mathrm{h}}^{2})^{1/2}\,\Phi^{-1}(\bar{F})$. 
Since $G_{1}(x_j)$ has a standard normal distribution, the expected value of the first fraction at every $x_j$ is then $\Phi\big(\zeta_{0}/(1 + \zeta_{\mathrm{h}}^{2})^{1/2}\big) = \bar{F}$, and that of the second is $1/2$.
Before the optimization, any fraction below $10^{-3}$ or above $1 - 10^{-3}$ is replaced by the nearer of these thresholds. This avoids zero gradients with respect to $\sigma_j$ or $\tau_j$, since the sine has zero slope at fractions of 0 and 1. Steps 3 and 4 are the same as for every design. The fractions give the coefficients $h_j$ and $\ell_j$ by \eqref{eq:box-variables}, and the B-splines give the walls by \eqref{eq:spline-walls}.
The last two parameters, $\epsilon_{\mathrm{f}}$ and $N_{\mathrm{f}}$, set the random flow, which is added to the base flow (steps 5 and 6). We draw its coefficients $B_{jk}$ from normal distributions with zero mean, with variances such that, in a straight channel of unit height, the average power of mode $(j, k)$ alone over many random draws is proportional to $\exp\{-[(j-1)^{2} + (k-1)^{2}]/N_{\mathrm{f}}^{2}\}$. With $N_{\mathrm{f}} = 1$ the random flow uses only the lowest few modes, and with $N_{\mathrm{f}} = 40$ all of them. We then scale the random flow so that, in the same straight channel, its power is $\epsilon_{\mathrm{f}}^{2}$ times that of the base flow. Thus $\epsilon_{\mathrm{f}}$ measures the size of the random flow relative to the base flow. Step 7 maps the whole flow into the channel by \eqref{eq:mapping}.

A scrambled Sobol sequence distributes the 32 starts evenly over the ranges of the six parameters, on a logarithmic scale for $L_{\mathrm{r}}$, $\epsilon_{\mathrm{f}}$, and $N_{\mathrm{f}}$. We generate the sequence once with a fixed seed, so the same 32 parameter settings are used in every case. In contrast, $G_{1}$, $G_{2}$, and the random flow are randomly generated for each case. If a start produces a temperature outside $[-0.005, 1.005]$, we discard it and generate a new start using the same parameter settings but different random numbers.

\FloatBarrier
\section{Convergence and resolution of the optima of Construction 1}
\label{AppendixSine}

This appendix shows the convergence of the optima of Construction 1 and gives a mesh convergence study. We analyze the optima in two classes, first those with $\Pen \le 10^{5}$ and then those at $\Pen = 10^{5.5}$ and $10^{6}$, where the discretization differs (\S~\ref{SectionII}).
\subsection{Convergence of the optimizations}
\label{AppendixSineConvergence}
\begin{figure}[!ht]
    \centering
    \includegraphics[width=0.9\linewidth]{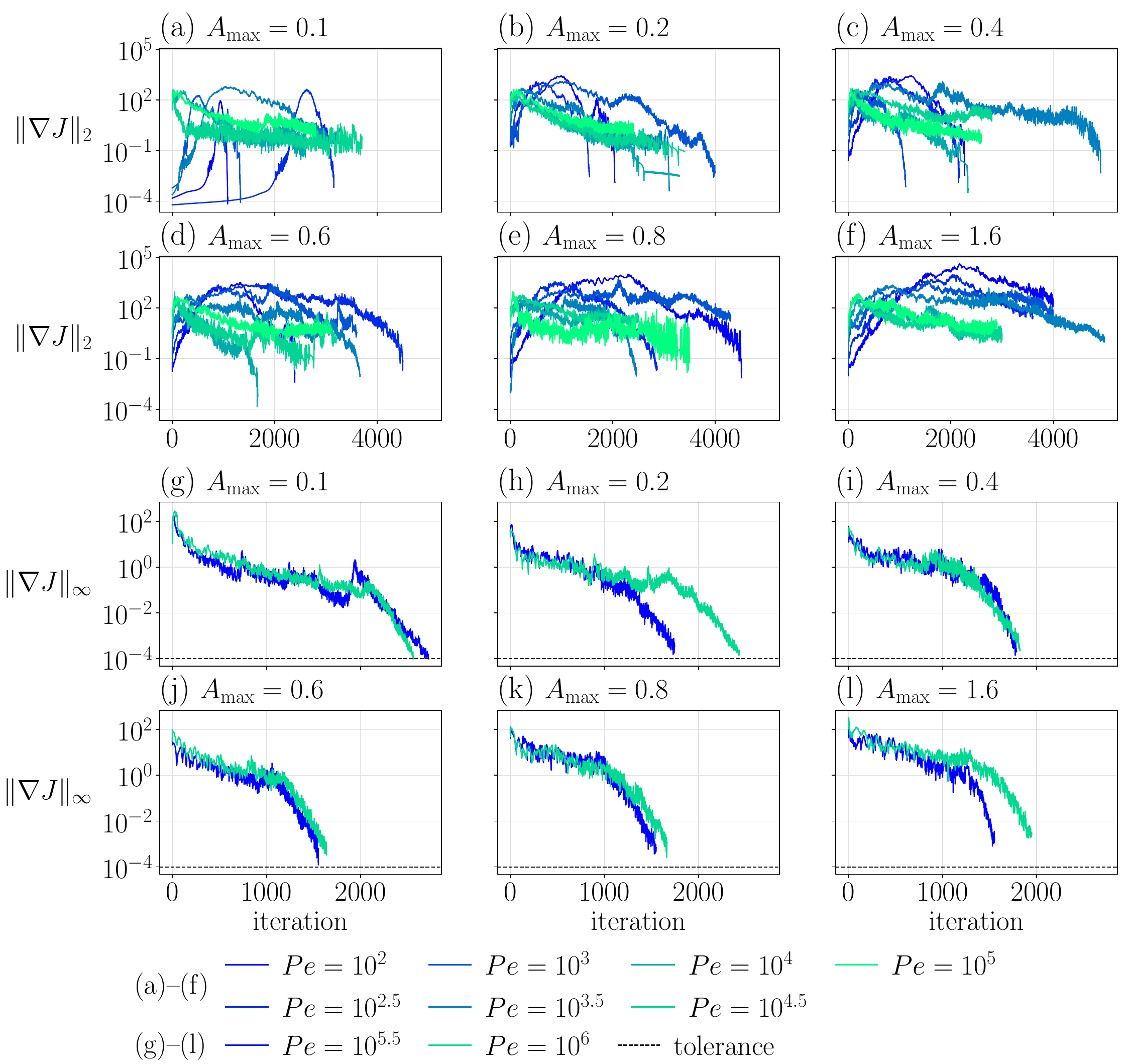}
    \caption{Gradient of the objective at each iteration of the optimizations that gave the optima of Construction 1 in table~\ref{tab:best-nuv}. (\textit{a})--(\textit{f}) Euclidean norm, $\|\bnabla J\|_{2}$, at $\Pen \le 10^{5}$. (\textit{g})--(\textit{l}) Largest component in magnitude, $\|\bnabla J\|_\infty$, at $\Pen = 10^{5.5}$ and $10^{6}$. The dashed line is the gradient tolerance, $10^{-4}$. The vertical axes are logarithmic.}
    \label{fig:normgrad-history}\label{fig:sine-highpe-normgrad}
\end{figure}

The gradient $\bnabla J$ of the objective $J = -\Nus_{\mathrm{v}}$ with respect to the wall and flow coefficients is zero at a local optimum. Figure~\ref{fig:normgrad-history} shows its magnitude during the optimizations that gave the optima of Construction 1 in table~\ref{tab:best-nuv}, and table~\ref{tab:best-normgrad} gives the final values. The gradient first increases, for longer at small $\Pen$, then decreases slowly with large fluctuations, and finally drops quickly near the optimum, typically by three orders of magnitude over the last 500 iterations. At $\Pen = 10^{5.5}$ and $10^{6}$ all 12 optimizations reach this final drop. The largest component of the gradient, $\|\bnabla J\|_\infty$, ends below $3\times10^{-3}$, and $\Nus_{\mathrm{v}}$ changes by less than $3\times10^{-8}$ of its value over the last 100 iterations. The optima with $M_0 = 3$, 5, and 10 at these $\Pen$ also end with $\|\bnabla J\|_\infty$ below $10^{-3}$, except two at $\Pen = 10^{6}$, with 0.20 at $(A_{\mathrm{max}}, M_0) = (0.4, 5)$ and 4.2 at $(0.2, 3)$.

At $\Pen \le 10^{5}$, with the second-order finite differences and the MATLAB implementation, the optimizations take 1086 to 5000 iterations, and 16 of the 42 end with a much larger gradient, with a Euclidean norm $\|\bnabla J\|_{2}$ between 1.5 and 226. These 16, which include all seven at $A_{\mathrm{max}} = 1.6$, reached their time limit of 24 or 48 hours before the final drop. The 18 that stopped before the time limit, in the line search, all end below 0.03. One reason for the slow convergence is that the MATLAB implementation optimizes the flow coefficients $\boldsymbol{B}$ themselves and not the rescaled coefficients $\boldsymbol{\beta}$ (\S~\ref{SectionBFGS}). For the same coefficient, a high flow mode has much more viscous power than a low one, so the gradient with respect to its coefficient is large even close to an optimum. With the rescaled coefficients, the norm of 226 would be 3.2, and in tests from the same starting designs BFGS reaches the same $\Nus_{\mathrm{v}}$ in less than half as many iterations. The large gradients have little effect on our results. When all 42 optima are continued with the fourth-order finite differences and the Python implementation, $\Nus_{\mathrm{v}}$ increases by at most $2.2\%$ (median $0.34\%$), and by only $0.19\%$ for the optimum with the norm of 226 (appendix~\ref{AppendixContinuation}).

\begin{table}[!ht]
\centering
\small
\setlength{\tabcolsep}{3pt}
\begin{tabular}{cccccccc}
\hline
 & & \multicolumn{6}{c}{$A_{\mathrm{max}}$} \\
\cmidrule(lr){3-8}
$\Pen$ & & 0.1 & 0.2 & 0.4 & 0.6 & 0.8 & 1.6 \\
\hline
$10^{2}$ & $\|\bnabla J\|_{2}$ & $1.3\times10^{-4}$ & $1.3\times10^{-3}$ & $3.5\times10^{-3}$ & $1.5\times10^{-2}$ & $2.6\times10^{-2}$ & $2.3\times10^{2}$ \\
$10^{2.5}$ & $\|\bnabla J\|_{2}$ & $9.6\times10^{-4}$ & $2.8\times10^{-3}$ & $2.5\times10^{-3}$ & $6.9\times10^{-2}$ & $2.2\times10^{-2}$ & $3.2\times10^{1}$ \\
$10^{3}$ & $\|\bnabla J\|_{2}$ & $1.3\times10^{-4}$ & $5.7\times10^{-3}$ & $7.0\times10^{-4}$ & $3.7$ & $3.6\times10^{1}$ & $3.6\times10^{1}$ \\
$10^{3.5}$ & $\|\bnabla J\|_{2}$ & $8.9\times10^{-1}$ & $5.6\times10^{-4}$ & $4.8\times10^{-3}$ & $1.1\times10^{-2}$ & $1.1\times10^{-2}$ & $1.6$ \\
$10^{4}$ & $\|\bnabla J\|_{2}$ & $3.1\times10^{-1}$ & $3.4\times10^{-3}$ & $4.5\times10^{-4}$ & $5.5\times10^{-4}$ & $3.7$ & $2.7$ \\
$10^{4.5}$ & $\|\bnabla J\|_{2}$ & $6.2\times10^{-1}$ & $8.8\times10^{-2}$ & $6.2$ & $1.5$ & $3.6\times10^{1}$ & $2.5$ \\
$10^{5}$ & $\|\bnabla J\|_{2}$ & $2.0$ & $1.8$ & $5.6\times10^{-1}$ & $6.5$ & $6.1\times10^{-2}$ & $1.4\times10^{1}$ \\
\hline
$10^{5.5}$ & iterations & 2723\,g & 1746\,$\ell$ & 1787\,$\ell$ & 1553\,$\ell$ & 1551\,$\ell$ & 1553\,$\ell$ \\
 & $\|\bnabla J\|_\infty$ & $9.94\times10^{-5}$ & $3.5\times10^{-4}$ & $2.1\times10^{-4}$ & $6.3\times10^{-4}$ & $6.8\times10^{-4}$ & $1.1\times10^{-3}$ \\
 & mesh change (\%) & $+0.036$ & $+0.026$ & $+0.019$ & $+0.023$ & $+0.017$ & $+0.016$ \\
$10^{6}$ & iterations & 2560\,g & 2432\,$\ell$ & 1824\,$\ell$ & 1640\,$\ell$ & 1665\,$\ell$ & 1949\,$\ell$ \\
 & $\|\bnabla J\|_\infty$ & $9.97\times10^{-5}$ & $2.4\times10^{-4}$ & $2.2\times10^{-4}$ & $3.3\times10^{-4}$ & $1.2\times10^{-3}$ & $2.7\times10^{-3}$ \\
 & mesh change (\%) & $+0.030$ & $+0.032$ & $+0.030$ & $+0.030$ & $+0.032$ & $+0.009$ \\
\hline
\end{tabular}

\caption{Final gradient of the optimizations that gave the optima of Construction 1 in table~\ref{tab:best-nuv}. At $\Pen \le 10^{5}$ the table gives its Euclidean norm, $\|\bnabla J\|_{2}$. At $\Pen = 10^{5.5}$ and $10^{6}$ it gives the number of iterations, how the optimization stopped, at the gradient tolerance (g) or in the line search ($\ell$), the largest component of the gradient in magnitude, $\|\bnabla J\|_\infty$, and the change of $\Nus_{\mathrm{v}}$ from the optimization mesh to the finer mesh on which it is re-evaluated (appendix~\ref{AppendixSineMeshes}).}
\label{tab:best-normgrad}\label{tab:sine-highpe-convergence}
\end{table}
\FloatBarrier
\subsection{Mesh comparison}
\label{AppendixSineMeshes}
To test whether an optimum is well resolved, we solve for its temperature again on finer meshes, with its walls and flow held fixed. With the second-order finite differences (Construction 1 at $\Pen \le 10^{5}$), we multiply the number of mesh intervals by 2 and by 4, in one direction at a time. We call an optimum well resolved if $\Nus_{\mathrm{v}}$ changes by at most $2\%$ from the optimization mesh to the finest meshes. At $\Pen \le 10^{4}$ the best optimum at each $A_{\mathrm{max}}$, $\Pen$, and $M_0$ is well resolved. At $\Pen = 10^{4.5}$ and $10^{5}$ we tested all 768 final states of the optimizations and left out the 28 that are not well resolved. On the optimization mesh most of these 28 seem better than the optima that we use, but on the finest mesh their $\Nus_{\mathrm{v}}$ is 2--33\% smaller and all of them are worse. The optima in figure~\ref{fig:mode-convergence}(\textit{b}) that are not among the 168 best optima at each $A_{\mathrm{max}}$, $\Pen$, and $M_0$ were tested in the same way and are well resolved. With the fourth-order finite differences (Construction 1 at $\Pen = 10^{5.5}$ and $10^{6}$ and Construction 2 at every $\Pen$), we solve each optimum again on one mesh that is 1.3 to 1.5 times finer in each direction, from $288\times144$ at $\Pen \le 10^{3}$ to $768\times384$ at $\Pen = 10^{6}$, and report $\Nus_{\mathrm{v}}$ on this mesh. The optimum is then well resolved if $\Nus_{\mathrm{v}}$ changes by at most $0.2\%$ and $T$ stays in $[-0.01, 1.01]$.

Three tests show that the optima of Construction 1 that we use are accurate. First, $\Nus_{\mathrm{v}}$ hardly changes on finer meshes. Table~\ref{tab:sine-meshes} gives the least resolved optimum on each optimization mesh. Even for these, $\Nus_{\mathrm{v}}$ changes by at most $1.0\%$ at $\Pen \le 10^{5}$, where the median over all optima is about $0.01\%$, and by at most $0.07\%$ at $\Pen = 10^{5.5}$ and $10^{6}$. Each time the number of intervals is doubled, the change typically decreases by a factor of about 4 with the second-order finite differences, as expected, and by factors of 4 to 16 with the fourth-order finite differences. Second, the heat that enters through the walls equals the heat that leaves through the inlet and the outlet \eqref{eq:heat-balance}, to within $0.35\%$ on the optimization meshes. Third, the two discretizations agree. When we solve the optima of table~\ref{tab:best-nuv} at $\Pen \le 10^{5}$ again with the fourth-order finite differences, on meshes of $512\times256$ at $\Pen \le 10^{4}$ and $768\times384$ at larger $\Pen$, $\Nus_{\mathrm{v}}$ changes by at most $1.1\%$. We use these values to compare the two constructions with the same discretization.

\begin{table}[!ht]
\centering
\small
\setlength{\tabcolsep}{3pt}
\begin{tabular}{@{}ccccccccccc@{}}
\hline
 & & \multicolumn{4}{c}{least resolved optimum} & $n$ refined (\%) & \multicolumn{4}{c}{$m$ refined (\%)} \\
\cmidrule(lr){3-6} \cmidrule(lr){7-7} \cmidrule(lr){8-11}
$m\times n$ & optima & $A_{\mathrm{max}}$ & $\Pen$ & $M_0$ & $\Nus_{\mathrm{v}}$ & $n \to 4n$ & $\tfrac12 m \to m$ & $m \to 2m$ & $2m \to 4m$ & $m \to 4m$ \\
\hline
$256\times256$ & 96 & 0.4 & $10^{3.5}$ & 20 & 50.65 & 0.025 & 1.2 & 0.78 & 0.23 & 1.0 \\
$384\times384$ & 72 & 0.1 & $10^{5}$ & 5 & 189.54 & 0.034 & 1.4 & 0.73 & 0.19 & 0.92 \\
$448\times224$ & 6 & 0.1 & $10^{5.5}$ & 20 & 347.44 & $3.7\times10^{-6}$ & 0.062 & 0.055 & 0.014 & 0.069 \\
$512\times256$ & 6 & 0.2 & $10^{6}$ & 20 & 687.30 & $9.5\times10^{-7}$ & 0.083 & 0.045 & 0.011 & 0.056 \\
\hline
\end{tabular}

\caption{The least resolved optimum of Construction 1 on each optimization mesh, with $m$ intervals along the channel and $n$ across it. It is the optimum whose $\Nus_{\mathrm{v}}$ changes most when $m$ or $n$ is increased to 4 times its value. The second column gives the number of optima compared, the best at each $A_{\mathrm{max}}$, $\Pen$, and $M_0$ at $\Pen \le 10^{5}$ (first two rows) and those of table~\ref{tab:best-nuv} at $\Pen = 10^{5.5}$ and $10^{6}$ (last two rows). The last five columns give the size of the change of $\Nus_{\mathrm{v}}$ in percent, as $n$ is refined at fixed $m$ and as $m$ is refined at fixed $n$.}
\label{tab:sine-meshes}\label{tab:sine-highpe-meshes}
\end{table}
\FloatBarrier

\section{Convergence and resolution of the optima of Construction 2}
\label{AppendixBox}

This appendix checks the convergence and the resolution of the 36 optima of Construction 2 in table~\ref{tab:best-nuv}.

\subsection{Convergence of the optimizations}
\label{AppendixBoxConvergence}
\begin{figure}[!ht]
    \centering
    \includegraphics[width=0.8\linewidth]{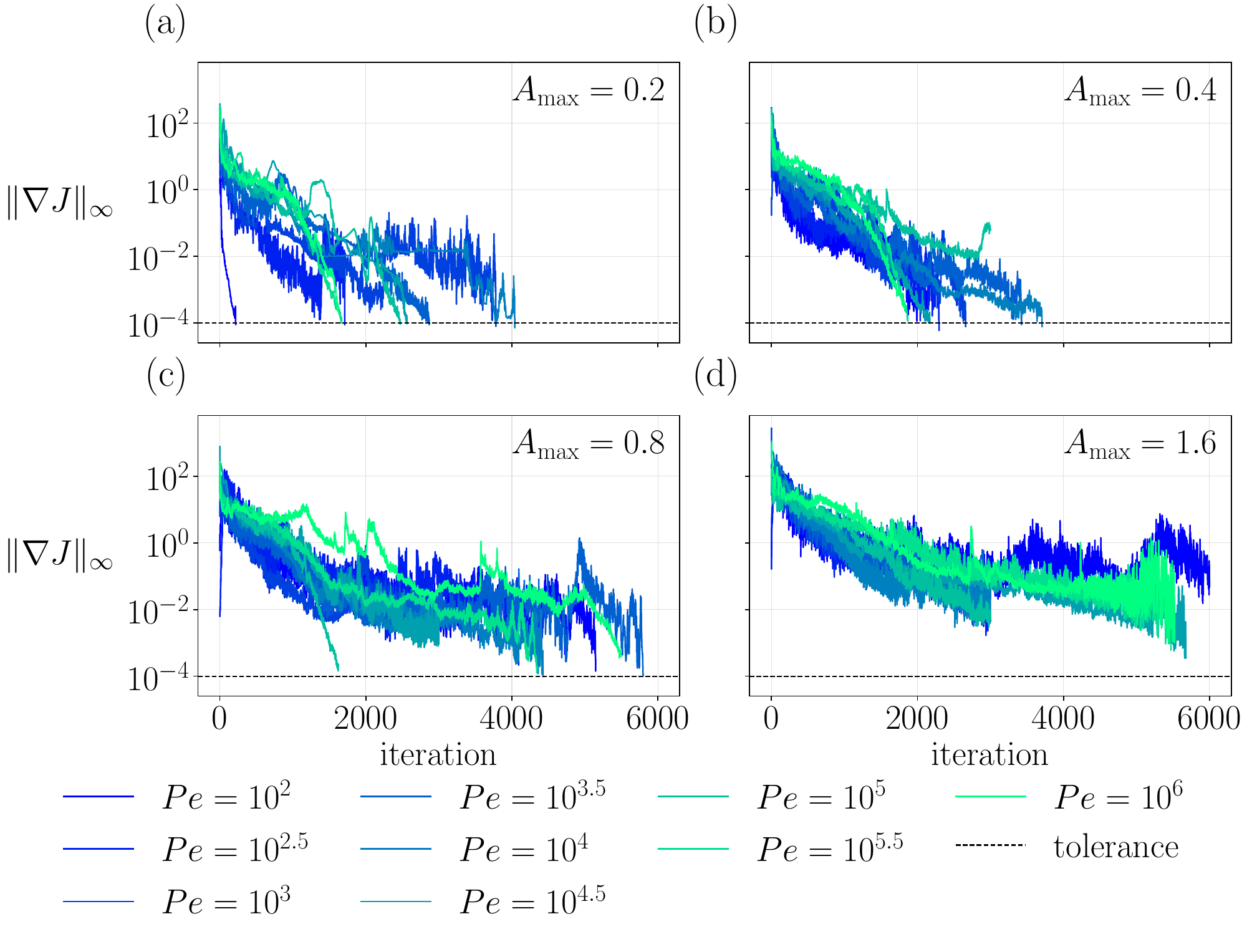}
    \caption{Largest component of the gradient, $\|\bnabla J\|_\infty$, at each iteration of the optimizations that gave the optima of Construction 2 in table~\ref{tab:best-nuv}. The dashed line is the gradient tolerance, $10^{-4}$. The vertical axes are logarithmic.}
    \label{fig:c2-normgrad}
\end{figure}
Figure~\ref{fig:c2-normgrad} shows the largest component of the gradient, $\|\bnabla J\|_\infty$, during the 36 optimizations, and table~\ref{tab:c2-convergence} gives its final value. In 27 of them it decreases to below $3\times10^{-3}$, typically by about six orders of magnitude, and the optimization stops at the gradient tolerance (13) or in the line search (14). The other nine reach the iteration limit, which is 3000 for eight of them, with gradients of $2.5\times10^{-3}$ to 0.077. This limit has almost no effect on the optima. When we continue the nine until they stop on their own, after 770 to 3202 more iterations, $\Nus_{\mathrm{v}}$ increases by at most $0.03\%$. All 36 optima are well resolved (appendix~\ref{AppendixSineMeshes}), and $\Nus_{\mathrm{v}}$ changes by at most $0.06\%$ from the optimization mesh to the finer mesh.

\begin{table}[!ht]
\centering
\small
\setlength{\tabcolsep}{4pt}
\begin{tabular}{cccccc}
\hline
 & & \multicolumn{4}{c}{$A_{\mathrm{max}}$} \\
\cmidrule(lr){3-6}
$\Pen$ & & 0.2 & 0.4 & 0.8 & 1.6 \\
\hline
$10^{2}$ & iterations & 217\,g & 2158\,$\ell$ & 5148\,$\ell$$^{\ast}$ & 6000\,i$^{\ast}$ \\
 & $\|\bnabla J\|_\infty$ & $9.1\times10^{-5}$ & $6.0\times10^{-4}$ & $1.4\times10^{-4}$ & $7.7\times10^{-2}$ \\
 & mesh change (\%) & $+0.000$ & $+0.004$ & $+0.005$ & $+0.004$ \\
$10^{2.5}$ & iterations & 1711\,g & 2295\,g & 4093\,$\ell$$^{\ast}$ & 3000\,i \\
 & $\|\bnabla J\|_\infty$ & $9.0\times10^{-5}$ & $6.1\times10^{-5}$ & $4.2\times10^{-4}$ & $4.5\times10^{-3}$ \\
 & mesh change (\%) & $+0.007$ & $+0.010$ & $+0.017$ & $+0.028$ \\
$10^{3}$ & iterations & 3782\,g$^{\ast}$ & 2659\,g$^{\ast}$ & 3000\,i & 3000\,i \\
 & $\|\bnabla J\|_\infty$ & $8.1\times10^{-5}$ & $7.9\times10^{-5}$ & $2.6\times10^{-3}$ & $3.6\times10^{-2}$ \\
 & mesh change (\%) & $+0.015$ & $+0.012$ & $+0.016$ & $+0.018$ \\
$10^{3.5}$ & iterations & 2868\,g & 3426\,g$^{\ast}$ & 5798\,$\ell$$^{\ast}$ & 3000\,i \\
 & $\|\bnabla J\|_\infty$ & $9.1\times10^{-5}$ & $9.1\times10^{-5}$ & $1.1\times10^{-4}$ & $4.7\times10^{-2}$ \\
 & mesh change (\%) & $+0.029$ & $+0.015$ & $+0.005$ & $+0.007$ \\
$10^{4}$ & iterations & 4039\,g$^{\ast}$ & 3707\,g$^{\ast}$ & 4426\,g$^{\ast}$ & 3000\,i \\
 & $\|\bnabla J\|_\infty$ & $7.3\times10^{-5}$ & $7.9\times10^{-5}$ & $9.8\times10^{-5}$ & $3.1\times10^{-2}$ \\
 & mesh change (\%) & $+0.045$ & $+0.060$ & $+0.017$ & $+0.009$ \\
$10^{4.5}$ & iterations & 2564\,g$^{\ast}$ & 2170\,g$^{\ast}$ & 3000\,i & 5678\,$\ell$$^{\ast}$ \\
 & $\|\bnabla J\|_\infty$ & $9.7\times10^{-5}$ & $9.99\times10^{-5}$ & $2.5\times10^{-3}$ & $3.6\times10^{-4}$ \\
 & mesh change (\%) & $+0.025$ & $+0.040$ & $+0.013$ & $+0.009$ \\
$10^{5}$ & iterations & 2469\,g$^{\ast}$ & 3000\,i & 1622\,$\ell$$^{\ast}$ & 3000\,i \\
 & $\|\bnabla J\|_\infty$ & $9.4\times10^{-5}$ & $6.5\times10^{-2}$ & $2.2\times10^{-4}$ & $7.3\times10^{-3}$ \\
 & mesh change (\%) & $+0.035$ & $+0.026$ & $+0.018$ & $+0.005$ \\
$10^{5.5}$ & iterations & 1669\,$\ell$$^{\ast}$ & 1868\,$\ell$$^{\ast}$ & 4351\,$\ell$$^{\ast}$ & 5472\,$\ell$ \\
 & $\|\bnabla J\|_\infty$ & $1.2\times10^{-4}$ & $1.2\times10^{-4}$ & $1.8\times10^{-4}$ & $6.1\times10^{-4}$ \\
 & mesh change (\%) & $+0.046$ & $+0.014$ & $+0.018$ & $+0.001$ \\
$10^{6}$ & iterations & 1624\,$\ell$$^{\ast}$ & 1829\,$\ell$$^{\ast}$ & 5498\,$\ell$ & 5524\,$\ell$$^{\ast}$ \\
 & $\|\bnabla J\|_\infty$ & $3.0\times10^{-4}$ & $2.7\times10^{-4}$ & $3.9\times10^{-4}$ & $2.3\times10^{-3}$ \\
 & mesh change (\%) & $+0.036$ & $+0.027$ & $+0.013$ & $-0.008$ \\
\hline
\end{tabular}

\caption{Convergence of the optimizations that gave the optima of Construction 2 in table~\ref{tab:best-nuv}. The rows give the number of iterations and how the optimization stopped, at the gradient tolerance (g), in the line search ($\ell$), or at the iteration limit (i), the largest component of the final gradient, $\|\bnabla J\|_\infty$, and the change of $\Nus_{\mathrm{v}}$ from the optimization mesh to the finer mesh. An asterisk marks the 21 optima from the space-filling random starts, and the other 15 are from the structured starts.}
\label{tab:c2-convergence}
\end{table}

\FloatBarrier
\subsection{Mesh comparison}
\label{AppendixBoxMeshes}

\begin{table}[!ht]
\centering
\small
\setlength{\tabcolsep}{3pt}
\begin{tabular}{@{}ccccccccccc@{}}
\hline
 & & \multicolumn{4}{c}{least resolved optimum} & $n$ refined (\%) & \multicolumn{4}{c}{$m$ refined (\%)} \\
\cmidrule(lr){3-6} \cmidrule(lr){7-7} \cmidrule(lr){8-11}
$m\times n$ & optima & $A_{\mathrm{max}}$ & $\Pen$ & start & $\Nus_{\mathrm{v}}$ & $n \to 4n$ & $\tfrac12 m \to m$ & $m \to 2m$ & $2m \to 4m$ & $m \to 4m$ \\
\hline
$192\times96$ & 12 & 1.6 & $10^{2.5}$ & s & 27.90 & 0.0013 & 0.30 & 0.036 & 0.0035 & 0.039 \\
$256\times128$ & 8 & 0.4 & $10^{4}$ & f & 102.12 & $8.8\times10^{-4}$ & 0.40 & 0.075 & 0.0072 & 0.082 \\
$320\times160$ & 4 & 0.4 & $10^{4.5}$ & f & 177.98 & $3.4\times10^{-4}$ & 0.32 & 0.047 & 0.0040 & 0.051 \\
$384\times192$ & 4 & 0.2 & $10^{5}$ & f & 256.66 & $2.0\times10^{-4}$ & 0.35 & 0.052 & 0.0060 & 0.058 \\
$448\times224$ & 4 & 0.2 & $10^{5.5}$ & f & 440.12 & 0.0013 & 0.36 & 0.066 & 0.0099 & 0.075 \\
$512\times256$ & 4 & 0.2 & $10^{6}$ & f & 759.28 & $6.0\times10^{-6}$ & 0.19 & 0.048 & 0.0091 & 0.057 \\
\hline
\end{tabular}

\caption{The least resolved optimum of Construction 2 on each optimization mesh, as in table~\ref{tab:sine-meshes}. From top to bottom, the meshes are those used at $\Pen = 10^{2}$--$10^{3}$, $10^{3.5}$--$10^{4}$, $10^{4.5}$, $10^{5}$, $10^{5.5}$, and $10^{6}$. The start is structured (s) or space-filling (f).}
\label{tab:c2-meshes}
\end{table}

Of the 288 optimizations of Construction 2 that ran to the end, seven from the structured starts and two from the space-filling starts are not well resolved, and we left them out. Table~\ref{tab:c2-meshes} gives the least resolved of the 36 optima on each optimization mesh, when the mesh is refined in one direction at a time as in appendix~\ref{AppendixSineMeshes}. With 4 times as many intervals along the channel, $\Nus_{\mathrm{v}}$ changes by at most $0.082\%$, and with 4 times as many across it, by at most $0.02\%$. Each doubling of the number of intervals typically makes the change about 10 times smaller along the channel and 16 times smaller across it, where 16 is the factor expected of fourth-order finite differences. On the optimization meshes, the heat that enters and the heat that leaves agree to within $0.12\%$.
\FloatBarrier

\section{The optima of Construction 1 at \texorpdfstring{$\Pen \le 10^{5}$}{Pe <= 10\^{}5} continued with the fourth-order discretization}
\label{AppendixContinuation}
\begin{figure}[!ht]
    \centering
    \includegraphics[width=\linewidth]{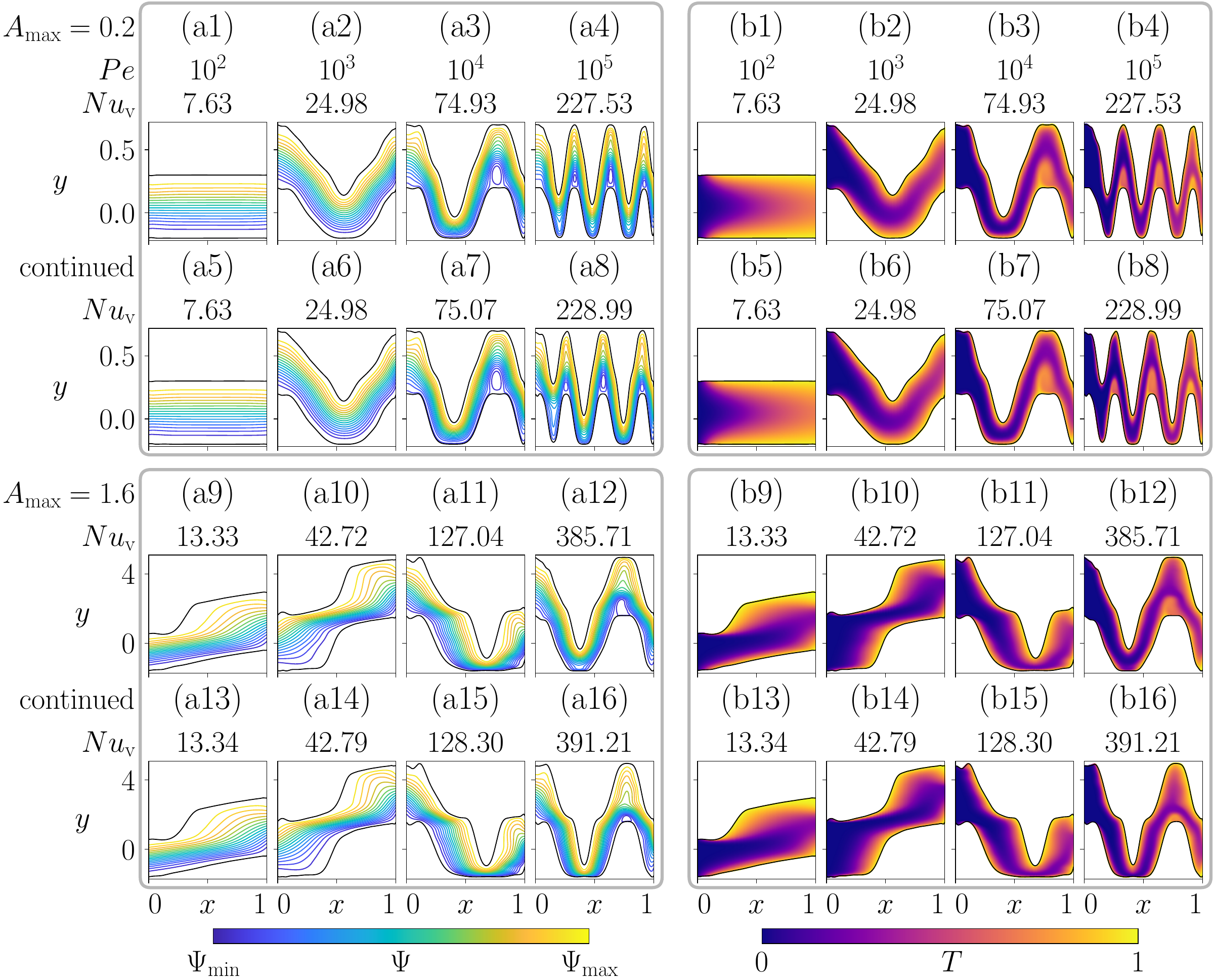}
    \caption{Optima of Construction 1 before and after the continuation at $A_{\mathrm{max}} = 0.2$ and 1.6. Streamlines (\textit{a}1--\textit{a}16) and temperature $T$ (\textit{b}1--\textit{b}16), drawn as in figure~\ref{fig:nottoscale-a}. In each gray box, the upper row shows the original optima and the lower row the continued ones. $\Nus_{\mathrm{v}}$ is computed for both with the fourth-order finite differences on the finer mesh, so in the upper rows it differs by up to $0.51\%$ from the values in figure~\ref{fig:nottoscale-a}. The eddy in (\textit{a}12) is still present in (\textit{a}16), where it is smaller.}
    \label{fig:c1-continued}
\end{figure}

\begin{table}[!ht]
\centering
\small
\setlength{\tabcolsep}{4pt}
\begin{tabular}{ccccccccc}
\hline
 & & \multicolumn{7}{c}{$\Pen$} \\
\cmidrule(lr){3-9}
$A_{\mathrm{max}}$ & & $10^{2}$ & $10^{2.5}$ & $10^{3}$ & $10^{3.5}$ & $10^{4}$ & $10^{4.5}$ & $10^{5}$ \\
\hline
0.1 & $\Nus_{\mathrm{v}}$ & 4.70 & 11.98 & 22.24 & 38.38 & 66.04 & 115.03 & 199.22 \\
 & gain (\%) & 0.25 & 0.04 & 0.06 & 0.02 & 0.34 & 1.32 & 0.49 \\
0.2 & $\Nus_{\mathrm{v}}$ & 7.63 & 14.16 & 24.98 & 43.48 & 75.07 & 132.03 & 228.99 \\
 & gain (\%) & 0.03 & 0.01 & 0.03 & 0.34 & 0.19 & 0.69 & 0.65 \\
0.4 & $\Nus_{\mathrm{v}}$ & 9.14 & 16.38 & 29.08 & 50.37 & 89.33 & 155.13 & 270.26 \\
 & gain (\%) & 0.04 & 0.19 & 0.81 & 0.57 & 1.85 & 0.40 & 0.81 \\
0.6 & $\Nus_{\mathrm{v}}$ & 10.07 & 18.22 & 32.11 & 56.64 & 99.52 & 172.58 & 299.57 \\
 & gain (\%) & 0.05 & 0.07 & 0.17 & 0.57 & 2.16 & 2.11 & 0.31 \\
0.8 & $\Nus_{\mathrm{v}}$ & 10.84 & 19.66 & 34.46 & 60.83 & 106.28 & 185.87 & 320.67 \\
 & gain (\%) & 0.11 & 0.28 & 0.15 & 0.85 & 0.67 & 1.33 & 1.88 \\
1.6 & $\Nus_{\mathrm{v}}$ & 13.34 & 24.40 & 42.79 & 73.54 & 128.30 & 223.09 & 391.21 \\
 & gain (\%) & 0.19 & 0.34 & 0.28 & 0.10 & 0.99 & 0.78 & 1.43 \\
\hline
\end{tabular}

\caption{$\Nus_{\mathrm{v}}$ of the 42 continued optima of Construction 1 on the finer mesh, and its gain in percent over the original optima of table~\ref{tab:best-nuv}. For the gain, both are computed with the fourth-order finite differences on the optimization mesh. Some values at $\Pen \le 10^{3.5}$ are up to $0.54\%$ smaller than those in table~\ref{tab:best-nuv}, because those were computed with the second-order finite differences.}
\label{tab:c1-continued}
\end{table}
At $\Pen \le 10^{5}$ the 42 optima of Construction 1 in table~\ref{tab:best-nuv} were found with second-order finite differences, and many of their optimizations ended with a gradient that is not small (appendix~\ref{AppendixSineConvergence}). To see how much this matters, we optimize them further with the fourth-order finite differences, the optimizer, and the $M_{2} = N_{2} = 40$ flow modes used at larger $\Pen$. The walls keep their $M_0$. The results change very little. When the original and continued optima are evaluated using the fourth-order discretization on the same mesh, $\Nus_{\mathrm{v}}$ increases by at most $2.2\%$, typically by about $0.1\%$ at $\Pen \le 10^{3}$ and $0.8\%$ at $\Pen \ge 10^{4}$ (table~\ref{tab:c1-continued}). The four largest gains are for optima that had only $M_{2} = N_{2} = 20$ flow modes. Every optimum keeps its number of bends and eddies. Figure~\ref{fig:c1-continued} compares the optima before and after the continuation at $A_{\mathrm{max}} = 0.2$ and 1.6. The walls change the most at $A_{\mathrm{max}} = 0.2$ and $\Pen = 10^{5}$ (figure~\ref{fig:c1-continued}(\textit{a}4,\,\textit{a}8)). In the scaling law \eqref{eq:scaling-fits}, the exponent of $\Pen$ changes only from 0.489 to 0.490. We therefore use the original optima in the rest of the paper.

\begin{figure}[!ht]
    \centering
    \includegraphics[width=0.75\linewidth]{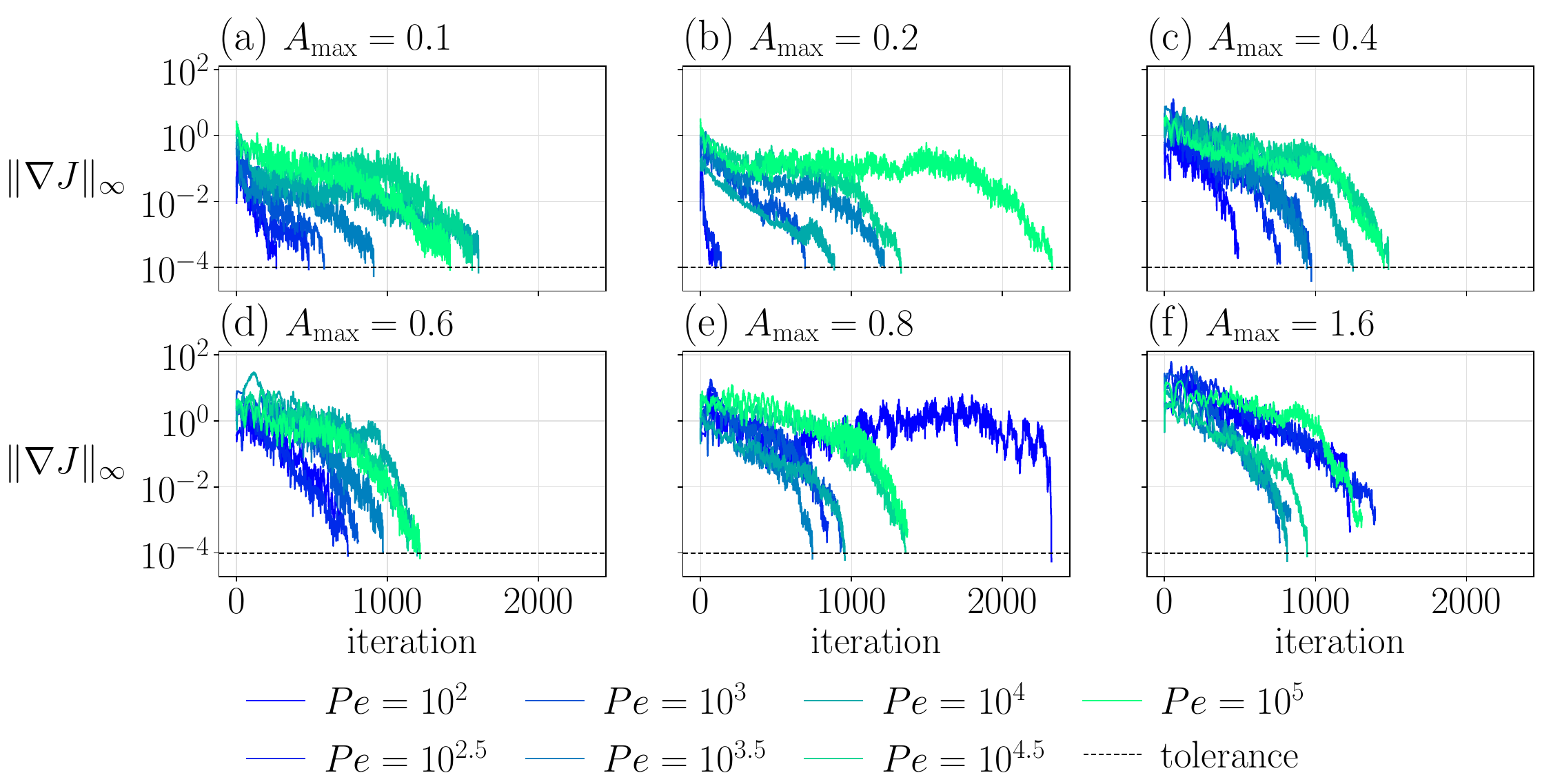}
    \caption{Largest component of the gradient, $\|\bnabla J\|_\infty$, at each iteration of the 42 continued optimizations. The dashed line is the gradient tolerance, $10^{-4}$. The vertical axes are logarithmic.}
    \label{fig:c1-continued-normgrad}
\end{figure}

The continued optima are converged and well resolved. Of the 42 optimizations, 28 stop at the gradient tolerance and 14 in the line search, all with $\|\bnabla J\|_\infty$ below $2\times10^{-3}$ (figure~\ref{fig:c1-continued-normgrad}). From the optimization mesh to the finer mesh, $\Nus_{\mathrm{v}}$ changes by at most $0.17\%$ (appendix~\ref{AppendixSineMeshes}). Table~\ref{tab:c1-continued-meshes} gives the least resolved optimum on each optimization mesh.

\begin{table}[!ht]
\centering
\small
\setlength{\tabcolsep}{3pt}
\begin{tabular}{@{}ccccccccccc@{}}
\hline
 & & \multicolumn{4}{c}{least resolved optimum} & $n$ refined (\%) & \multicolumn{4}{c}{$m$ refined (\%)} \\
\cmidrule(lr){3-6} \cmidrule(lr){7-7} \cmidrule(lr){8-11}
$m\times n$ & optima & $A_{\mathrm{max}}$ & $\Pen$ & $M_0$ & $\Nus_{\mathrm{v}}$ & $n \to 4n$ & $\tfrac12 m \to m$ & $m \to 2m$ & $2m \to 4m$ & $m \to 4m$ \\
\hline
$192\times96$ & 18 & 0.8 & $10^{2}$ & 20 & 10.86 & $1.3\times10^{-4}$ & 2.3 & 0.21 & 0.018 & 0.22 \\
$256\times128$ & 11 & 0.4 & $10^{3.5}$ & 20 & 50.34 & $2.6\times10^{-4}$ & 0.44 & 0.066 & 0.0068 & 0.073 \\
$320\times160$ & 6 & 0.4 & $10^{4.5}$ & 20 & 155.05 & $3.2\times10^{-5}$ & 0.32 & 0.064 & 0.0084 & 0.073 \\
$384\times192$ & 6 & 0.1 & $10^{5}$ & 20 & 199.15 & $5.6\times10^{-7}$ & 0.23 & 0.056 & 0.0096 & 0.066 \\
$512\times256$ & 1 & 1.6 & $10^{3.5}$ & 20 & 73.54 & $2.0\times10^{-4}$ & 0.19 & 0.014 & $8.4\times10^{-4}$ & 0.015 \\
\hline
\end{tabular}

\caption{The least resolved continued optimum of Construction 1 on each optimization mesh, as in table~\ref{tab:sine-meshes}. From top to bottom, the meshes are those used at $\Pen = 10^{2}$--$10^{3}$, $10^{3.5}$--$10^{4}$, $10^{4.5}$, and $10^{5}$. The last mesh is used only for the optimum at $A_{\mathrm{max}} = 1.6$ and $\Pen = 10^{3.5}$.}
\label{tab:c1-continued-meshes}
\end{table}
\FloatBarrier

\section{Examples of the optima drawn to scale}
\label{AppendixToScale}

\begin{figure}[!ht]
    \centering
    \includegraphics[width=0.73\linewidth]{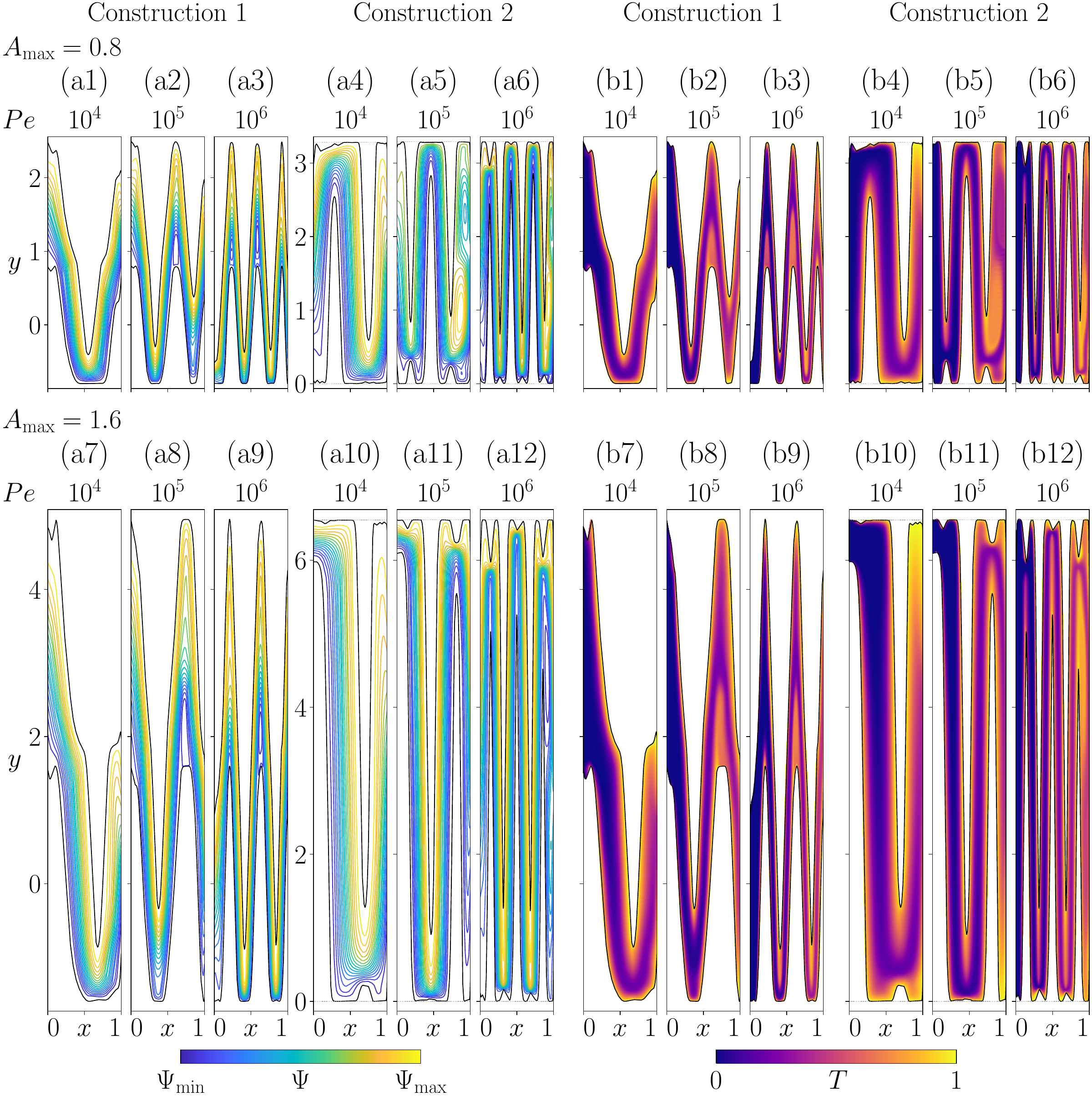}
    \caption{Twelve optima drawn to scale, at $A_{\mathrm{max}} = 0.8$ (upper row) and 1.6 (lower row) and $\Pen = 10^{4}$, $10^{5}$, and $10^{6}$. (\textit{a}1--\textit{a}12) Streamlines and (\textit{b}1--\textit{b}12) temperature $T$, with Construction 1 in the first three columns of each group and Construction 2 in its box (dotted) in the last three. Every panel has the same scale in $x$ and $y$, so each is 1 wide. The optima are those of figures~\ref{fig:nottoscale-a}(\textit{a}23--\textit{a}25,\,\textit{a}28--\textit{a}30) and~\ref{fig:c2-stream-a}(\textit{a}13--\textit{a}15,\,\textit{a}18--\textit{a}20), where they are not to scale.}
    \label{fig:to-scale}
\end{figure}

The figures of the optima in \S~\ref{SectionOptimaShapes} are rescaled each to fill a square panel. At $A_{\mathrm{max}} = 0.8$ and 1.6 the region available to the walls is 3.3 and 6.6 times as high as the channel is long, so the passages of the winding channels are several times longer than they appear there. Figure~\ref{fig:to-scale} shows twelve of these optima to scale.

\FloatBarrier

\printbibliography[
heading=bibintoc,
title={References}
]

@book{acheson1990elementary,
  title={Elementary Fluid Dynamics},
  author={Acheson, David J.},
  year={1990},
  publisher={Oxford University Press},
  address={Oxford}
}

@article{alben2025enhancing,
  title={Enhancing wall-to-wall heat transport with unsteady flow perturbations},
  author={Alben, Silas and Wang, Xiaojia and Vuong, Nicole},
  journal={Journal of Fluid Mechanics},
  volume={1024},
  pages={A51},
  year={2025},
  publisher={Cambridge University Press},
  doi={10.1017/jfm.2025.10931}
}

@article{Alben_2024, title={Optimal wall shapes and flows for steady planar convection}, 
volume={984}, 
DOI={10.1017/jfm.2024.202}, 
journal={Journal of Fluid Mechanics}, 
author={Alben, Silas}, 
year={2024}, 
pages={A43}}

@article{wang2025vortices,
  title={How vortices enhance heat transfer from an oscillating plate},
  author={Wang, Xiaojia and Alben, Silas},
  journal={Journal of Fluid Mechanics},
  volume={1013},
  pages={A47},
  year={2025},
  publisher={Cambridge University Press},
  doi={10.1017/jfm.2025.10201}
}

@article{Bahaidarah02032005,
author = {Haitham M. S. Bahaidarah and N. K. Anand and H. C. Chen},
title = {Numerical Study of Heat and Momentum Transfer in Channels with Wavy Walls},
journal = {Numerical Heat Transfer, Part A: Applications},
volume = {47},
number = {5},
pages = {417--439},
year = {2005},
publisher = {Taylor \& Francis},
doi = {10.1080/10407780590891218},
URL = {https://doi.org/10.1080/10407780590891218}
}

@book{ShahLondon1978,
  author    = {Shah, R. K. and London, A. L.},
  title     = {Laminar Flow Forced Convection in Ducts: A Source Book
               for Compact Heat Exchanger Analytical Data},
  series    = {Advances in Heat Transfer},
  number    = {Supplement 1},
  publisher = {Academic Press},
  address   = {New York},
  year      = {1978}
}

@book{WebbKim2005,
  author    = {Webb, R. L. and Kim, N.-H.},
  title     = {Principles of Enhanced Heat Transfer},
  edition   = {2},
  publisher = {Taylor \& Francis},
  address   = {New York},
  year      = {2005}
}

@article{Bergles2002,
  author  = {Bergles, A. E.},
  title   = {{ExHFT} for Fourth Generation Heat Transfer Technology},
  journal = {Experimental Thermal and Fluid Science},
  volume  = {26},
  number  = {2--4},
  pages   = {335--344},
  year    = {2002},
  doi     = {10.1016/S0894-1777(02)00145-0}
}

@incollection{Manglik2003,
  author    = {Manglik, R. M.},
  title     = {Heat Transfer Enhancement},
  booktitle = {Heat Transfer Handbook},
  editor    = {Bejan, A. and Kraus, A. D.},
  publisher = {John Wiley \& Sons},
  address   = {Hoboken, NJ},
  year      = {2003}
}

@article{ChengAkiyama1970,
  author  = {Cheng, K. C. and Akiyama, M.},
  title   = {Laminar Forced Convection Heat Transfer in Curved Rectangular Channels},
  journal = {International Journal of Heat and Mass Transfer},
  volume  = {13},
  number  = {3},
  pages   = {471--490},
  year    = {1970},
  doi     = {10.1016/0017-9310(70)90144-4}
}

@article{GoldsteinSparrow1977,
  author  = {Goldstein, Jr., Leonardo and Sparrow, E. M.},
  title   = {Heat/Mass Transfer Characteristics for Flow in a Corrugated Wall Channel},
  journal = {Journal of Heat Transfer},
  volume  = {99},
  number  = {2},
  pages   = {187--195},
  year    = {1977},
  doi     = {10.1115/1.3450667}
}

@article{Nishimura1984,
  author  = {Nishimura, Tatsuo and Ohori, Yoshiji and Kawamura, Yuji},
  title   = {Flow Characteristics in a Channel with Symmetric Wavy Wall for Steady Flow},
  journal = {Journal of Chemical Engineering of Japan},
  volume  = {17},
  number  = {5},
  pages   = {466--471},
  year    = {1984},
  doi     = {10.1252/jcej.17.466}
}

@article{AmonMikic1990,
  author  = {Amon, Cristina H. and Mikic, Bora B.},
  title   = {Numerical Prediction of Convective Heat Transfer in Self-Sustained Oscillatory Flows},
  journal = {Journal of Thermophysics and Heat Transfer},
  volume  = {4},
  number  = {2},
  pages   = {239--246},
  year    = {1990},
  doi     = {10.2514/3.170}
}

@article{Fabbri2000,
  author  = {Fabbri, Giampietro},
  title   = {Heat Transfer Optimization in Corrugated Wall Channels},
  journal = {International Journal of Heat and Mass Transfer},
  volume  = {43},
  number  = {23},
  pages   = {4299--4310},
  year    = {2000},
  doi     = {10.1016/S0017-9310(00)00054-5}
}

@article{WangChen2002,
  author  = {Wang, C.-C. and Chen, C.-K.},
  title   = {Forced Convection in a Wavy-Wall Channel},
  journal = {International Journal of Heat and Mass Transfer},
  volume  = {45},
  number  = {12},
  pages   = {2587--2595},
  year    = {2002},
  doi     = {10.1016/S0017-9310(01)00335-0}
}

@article{KimKim2004,
  author  = {Kim, Hong-Min and Kim, Kwang-Yong},
  title   = {Design Optimization of Rib-Roughened Channel to Enhance Turbulent Heat Transfer},
  journal = {International Journal of Heat and Mass Transfer},
  volume  = {47},
  number  = {23},
  pages   = {5159--5168},
  year    = {2004},
  doi     = {10.1016/j.ijheatmasstransfer.2004.05.035}
}

@article{ZhangKunduManglik2004,
  author  = {Zhang, Jiehai and Kundu, Jaydeep and Manglik, Raj M.},
  title   = {Effect of Fin Waviness and Spacing on the Lateral Vortex Structure and Laminar Heat Transfer in Wavy-Plate-Fin Cores},
  journal = {International Journal of Heat and Mass Transfer},
  volume  = {47},
  number  = {8--9},
  pages   = {1719--1730},
  year    = {2004},
  doi     = {10.1016/j.ijheatmasstransfer.2003.10.006}
}

@article{Bahaidarah2007,
  author  = {Bahaidarah, Haitham M. S.},
  title   = {A Numerical Study of Fluid Flow and Heat Transfer Characteristics in Channels with Staggered Wavy Walls},
  journal = {Numerical Heat Transfer, Part A: Applications},
  volume  = {51},
  number  = {9},
  pages   = {877--898},
  year    = {2007},
  doi     = {10.1080/10407780600939644}
}

@article{Sato1992,
  author  = {Sato, Hiroshi and Hishida, Koichi and Maeda, Masanobu},
  title   = {Characteristics of Turbulent Flow and Heat Transfer in a Rectangular Channel with Repeated Rib Roughness},
  journal = {Experimental Heat Transfer},
  volume  = {5},
  number  = {1},
  pages   = {1--16},
  year    = {1992},
  doi     = {10.1080/08916159208946429}
}

@article{Elshafei2010,
  author  = {Elshafei, E. A. M. and Awad, M. M. and El-Negiry, E. and Ali, A. G.},
  title   = {Heat Transfer and Pressure Drop in Corrugated Channels},
  journal = {Energy},
  volume  = {35},
  number  = {1},
  pages   = {101--110},
  year    = {2010},
  doi     = {10.1016/j.energy.2009.08.031}
}

@article{Castelloes2010,
  author  = {Castell{\~o}es, Fernando V. and Quaresma, Jo{\~a}o N. N. and Cotta, Renato M.},
  title   = {Convective Heat Transfer Enhancement in Low {R}eynolds Number Flows with Wavy Walls},
  journal = {International Journal of Heat and Mass Transfer},
  volume  = {53},
  number  = {9--10},
  pages   = {2022--2034},
  year    = {2010},
  doi     = {10.1016/j.ijheatmasstransfer.2009.12.054}
}

@article{Sui2012,
  author  = {Sui, Y. and Teo, C. J. and Lee, P. S.},
  title   = {Direct Numerical Simulation of Fluid Flow and Heat Transfer in Periodic Wavy Channels with Rectangular Cross-Sections},
  journal = {International Journal of Heat and Mass Transfer},
  volume  = {55},
  number  = {1--3},
  pages   = {73--88},
  year    = {2012},
  doi     = {10.1016/j.ijheatmasstransfer.2011.08.041}
}

@article{Pehlivan2013,
  author  = {Pehlivan, H. and Taymaz, I. and {\.I}slamo{\u{g}}lu, Y.},
  title   = {Experimental Study of Forced Convective Heat Transfer in a Different Arranged Corrugated Channel},
  journal = {International Communications in Heat and Mass Transfer},
  volume  = {46},
  pages   = {106--111},
  year    = {2013},
  doi     = {10.1016/j.icheatmasstransfer.2013.05.016}
}

@article{Toppaladoddi2017,
  author  = {Toppaladoddi, Srikanth and Succi, Sauro and Wettlaufer, John S.},
  title   = {Roughness as a Route to the Ultimate Regime of Thermal Convection},
  journal = {Physical Review Letters},
  volume  = {118},
  number  = {7},
  pages   = {074503},
  year    = {2017},
  doi     = {10.1103/PhysRevLett.118.074503}
}

@article{MehtaPati2020,
  author  = {Mehta, Sumit Kumar and Pati, Sukumar},
  title   = {Numerical Study of Thermo-Hydraulic Characteristics for Forced Convective Flow Through Wavy Channel at Different {P}randtl Numbers},
  journal = {Journal of Thermal Analysis and Calorimetry},
  volume  = {141},
  number  = {6},
  pages   = {2429--2451},
  year    = {2020},
  doi     = {10.1007/s10973-020-09412-5}
}

@article{Esfandiary2025,
  author  = {Esfandiary, Mohsen and Saedodin, Seyfolah and Karimi, Nader},
  title   = {Characteristics of the Forced Convection of Heat in Wavy Channels Under a Transitional Flow Regime: A Numerical Study},
  journal = {Physics of Fluids},
  volume  = {37},
  number  = {6},
  pages   = {067137},
  year    = {2025},
  doi     = {10.1063/5.0269938}
}

@article{Hassanzadeh2014,
  author  = {Hassanzadeh, Pedram and Chini, Gregory P. and Doering, Charles R.},
  title   = {Wall to Wall Optimal Transport},
  journal = {Journal of Fluid Mechanics},
  volume  = {751},
  pages   = {627--662},
  year    = {2014},
  doi     = {10.1017/jfm.2014.306}
}

@article{TobascoDoering2017,
  author  = {Tobasco, Ian and Doering, Charles R.},
  title   = {Optimal Wall-to-Wall Transport by Incompressible Flows},
  journal = {Physical Review Letters},
  volume  = {118},
  number  = {26},
  pages   = {264502},
  year    = {2017},
  doi     = {10.1103/PhysRevLett.118.264502}
}

@article{Souza2020,
  author  = {Souza, Andre N. and Tobasco, Ian and Doering, Charles R.},
  title   = {Wall-to-Wall Optimal Transport in Two Dimensions},
  journal = {Journal of Fluid Mechanics},
  volume  = {889},
  pages   = {A34},
  year    = {2020},
  doi     = {10.1017/jfm.2020.42}
}

@article{Motoki2018,
  author  = {Motoki, Shingo and Kawahara, Genta and Shimizu, Masaki},
  title   = {Maximal Heat Transfer Between Two Parallel Plates},
  journal = {Journal of Fluid Mechanics},
  volume  = {851},
  pages   = {R4},
  year    = {2018},
  doi     = {10.1017/jfm.2018.557}
}

@article{WenGoluskinDoering2022,
  author  = {Wen, Baole and Goluskin, David and Doering, Charles R.},
  title   = {Steady {R}ayleigh--{B}{\'e}nard Convection between No-Slip Boundaries},
  journal = {Journal of Fluid Mechanics},
  volume  = {933},
  pages   = {R4},
  year    = {2022},
  doi     = {10.1017/jfm.2021.1042}
}

@article{Alben2017,
  author  = {Alben, Silas},
  title   = {Improved Convection Cooling in Steady Channel Flows},
  journal = {Physical Review Fluids},
  volume  = {2},
  number  = {10},
  pages   = {104501},
  year    = {2017},
  doi     = {10.1103/PhysRevFluids.2.104501}
}

@article{Alben2023,
  author  = {Alben, Silas},
  title   = {Transition to Branching Flows in Optimal Planar Convection},
  journal = {Physical Review Fluids},
  volume  = {8},
  number  = {7},
  pages   = {074502},
  year    = {2023},
  doi     = {10.1103/PhysRevFluids.8.074502}
}

@article{AlbenPrabalaGodek2024,
  author  = {Alben, Silas and Prabala, Shivani and Godek, Mitchell},
  title   = {Enhancing Heat Transfer in a Channel with Unsteady Flow Perturbations},
  journal = {Physical Review Fluids},
  volume  = {9},
  number  = {12},
  pages   = {124503},
  year    = {2024},
  doi     = {10.1103/PhysRevFluids.9.124503}
}

@article{PrabalaAlben2026,
  author  = {Prabala, Shivani and Alben, Silas},
  title   = {Wavy Optimal Flows for Heat Transfer in Channels},
  journal = {Physical Review Fluids},
  volume  = {11},
  number  = {2},
  pages   = {024502},
  year    = {2026},
  doi     = {10.1103/c6f4-55tl}
}

@book{nocedal2006numerical,
  author    = {Nocedal, Jorge and Wright, Stephen J.},
  title     = {Numerical Optimization},
  edition   = {2nd},
  publisher = {Springer},
  address   = {New York},
  year      = {2006},
  doi       = {10.1007/978-0-387-40065-5}
}

@article{Papanastasiou1992,
  author  = {Papanastasiou, Tasos C. and Malamataris, N. and Ellwood, K.},
  title   = {A New Outflow Boundary Condition},
  journal = {International Journal for Numerical Methods in Fluids},
  volume  = {14},
  number  = {5},
  pages   = {587--608},
  year    = {1992},
  doi     = {10.1002/fld.1650140506}
}

@book{martins2021engineering,
  author    = {Martins, Joaquim R. R. A. and Ning, Andrew},
  title     = {Engineering Design Optimization},
  publisher = {Cambridge University Press},
  address   = {Cambridge, UK},
  year      = {2021},
  doi       = {10.1017/9781108980647}
}

@book{deBoor2001,
  author    = {de Boor, Carl},
  title     = {A Practical Guide to Splines},
  edition   = {Revised},
  publisher = {Springer},
  address   = {New York},
  year      = {2001}
}

@article{TuckermanPease1981,
  author  = {Tuckerman, D. B. and Pease, R. F. W.},
  title   = {High-performance heat sinking for {VLSI}},
  journal = {IEEE Electron Device Letters},
  volume  = {2},
  number  = {5},
  pages   = {126--129},
  year    = {1981},
  doi     = {10.1109/EDL.1981.25367}
}

@article{HABIBIKHALAJ20171165,
title = {A Review on efficient thermal management of air- and liquid-cooled data centers: From chip to the cooling system},
journal = {Applied Energy},
volume = {205},
pages = {1165-1188},
year = {2017},
issn = {0306-2619},
doi = {https://doi.org/10.1016/j.apenergy.2017.08.037},
url = {https://www.sciencedirect.com/science/article/pii/S0306261917310541},
author = {Ali {Habibi Khalaj} and Saman K. Halgamuge}
}

@article{AZARIFAR2024123112,
title = {Liquid cooling of data centers: A necessity facing challenges},
journal = {Applied Thermal Engineering},
volume = {247},
pages = {123112},
year = {2024},
issn = {1359-4311},
doi = {https://doi.org/10.1016/j.applthermaleng.2024.123112},
url = {https://www.sciencedirect.com/science/article/pii/S1359431124007804},
author = {Mohammad Azarifar and Mehmet Arik and Je-Young Chang}
}

@article{HEYDARI2024122122,
title = {Experimental evaluation of direct-to-chip cold plate liquid cooling for high-heat-density data centers},
journal = {Applied Thermal Engineering},
volume = {239},
pages = {122122},
year = {2024},
issn = {1359-4311},
doi = {https://doi.org/10.1016/j.applthermaleng.2023.122122},
url = {https://www.sciencedirect.com/science/article/pii/S1359431123021518},
author = {Ali Heydari and Ahmad R. Gharaibeh and Mohammad Tradat and Qusai Soud and Yaman Manaserh and Vahideh Radmard and Bahareh Eslami and Jeremy Rodriguez and Bahgat Sammakia}
}

@article{chow1972laminar,
  title={Laminar flow in tubes with constriction},
  author={Chow, Joseph C. F. and Soda, Kunihisa},
  journal={The Physics of Fluids},
  volume={15},
  number={10},
  pages={1700--1706},
  year={1972},
  publisher={American Institute of Physics},
  doi={10.1063/1.1693765}
}

@article{chow1973heat,
  title={Heat or mass transfer in laminar flow in conduits with constriction},
  author={Chow, Joseph C. F. and Soda, Kunihisa},
  journal={Journal of Heat Transfer},
  volume={95},
  number={3},
  pages={352--356},
  year={1973},
  publisher={American Society of Mechanical Engineers},
  doi={10.1115/1.3450063}
}

@inproceedings{zhang2025dualms,
  title={{DualMS}: Implicit dual-channel minimal surface optimization for heat exchanger design},
  author={Zhang, Weizheng and Pan, Hao and Lu, Lin and Duan, Xiaowei and Yan, Xin and Wang, Ruonan and Du, Qiang},
  booktitle={SIGGRAPH Conference Papers '25},
  publisher={ACM},
  pages={1--10},
  year={2025},
  doi={10.1145/3721238.3730700}
}

@misc{jax2018github,
  author = {Bradbury, James and Frostig, Roy and Hawkins, Peter and Johnson, Matthew James and Katariya, Yash and Leary, Chris and Maclaurin, Dougal and Necula, George and Paszke, Adam and VanderPlas, Jake and Wanderman-Milne, Skye and Zhang, Qiao},
  title = {{JAX}: composable transformations of {P}ython+{N}um{P}y programs},
  howpublished = {\url{http://github.com/jax-ml/jax}},
  year = {2018}
}

@article{Sobey1980,
  author  = {Sobey, Ian J.},
  title   = {On Flow Through Furrowed Channels. {Part} 1. {Calculated} Flow Patterns},
  journal = {Journal of Fluid Mechanics},
  volume  = {96},
  number  = {1},
  pages   = {1--26},
  year    = {1980},
  doi     = {10.1017/S002211208000198X}
}

@article{Stephanoff1980,
  author  = {Stephanoff, K. D. and Sobey, Ian J. and Bellhouse, B. J.},
  title   = {On Flow Through Furrowed Channels. {Part} 2. {Observed} Flow Patterns},
  journal = {Journal of Fluid Mechanics},
  volume  = {96},
  number  = {1},
  pages   = {27--32},
  year    = {1980},
  doi     = {10.1017/S0022112080001991}
}

@article{Ghaddar1986,
  author  = {Ghaddar, N. K. and Magen, M. and Mikic, B. B. and Patera, A. T.},
  title   = {Numerical Investigation of Incompressible Flow in Grooved Channels. {Part} 2. {Resonance} and Oscillatory Heat-Transfer Enhancement},
  journal = {Journal of Fluid Mechanics},
  volume  = {168},
  pages   = {541--567},
  year    = {1986},
  doi     = {10.1017/S0022112086000502}
}

@article{WangVanka1995,
  author  = {Wang, G. and Vanka, S. P.},
  title   = {Convective Heat Transfer in Periodic Wavy Passages},
  journal = {International Journal of Heat and Mass Transfer},
  volume  = {38},
  number  = {17},
  pages   = {3219--3230},
  year    = {1995},
  doi     = {10.1016/0017-9310(95)00051-A}
}

@article{Rush1999,
  author  = {Rush, T. A. and Newell, T. A. and Jacobi, A. M.},
  title   = {An Experimental Study of Flow and Heat Transfer in Sinusoidal Wavy Passages},
  journal = {International Journal of Heat and Mass Transfer},
  volume  = {42},
  number  = {9},
  pages   = {1541--1553},
  year    = {1999},
  doi     = {10.1016/S0017-9310(98)00264-6}
}

@article{Comini2003,
  author  = {Comini, G. and Nonino, C. and Savino, S.},
  title   = {Effect of Aspect Ratio on Convection Enhancement in Wavy Channels},
  journal = {Numerical Heat Transfer, Part A: Applications},
  volume  = {44},
  number  = {1},
  pages   = {21--37},
  year    = {2003},
  doi     = {10.1080/713838173}
}

@article{Manglik2005,
  author  = {Manglik, Raj M. and Zhang, Jiehai and Muley, Arun},
  title   = {Low {Reynolds} Number Forced Convection in Three-Dimensional Wavy-Plate-Fin Compact Channels: Fin Density Effects},
  journal = {International Journal of Heat and Mass Transfer},
  volume  = {48},
  number  = {8},
  pages   = {1439--1449},
  year    = {2005},
  doi     = {10.1016/j.ijheatmasstransfer.2004.10.022}
}

@article{BejanSciubba1992,
  author  = {Bejan, A. and Sciubba, E.},
  title   = {The Optimal Spacing of Parallel Plates Cooled by Forced Convection},
  journal = {International Journal of Heat and Mass Transfer},
  volume  = {35},
  number  = {12},
  pages   = {3259--3264},
  year    = {1992},
  doi     = {10.1016/0017-9310(92)90213-C}
}

@article{MereuSciubbaBejan1993,
  author  = {Mereu, S. and Sciubba, E. and Bejan, A.},
  title   = {The Optimal Cooling of a Stack of Heat Generating Boards with Fixed Pressure Drop, Flowrate or Pumping Power},
  journal = {International Journal of Heat and Mass Transfer},
  volume  = {36},
  number  = {15},
  pages   = {3677--3686},
  year    = {1993},
  doi     = {10.1016/0017-9310(93)90047-A}
}

@article{AlexandersenAndreasen2020,
  author  = {Alexandersen, Joe and Andreasen, Casper Schousboe},
  title   = {A Review of Topology Optimisation for Fluid-Based Problems},
  journal = {Fluids},
  volume  = {5},
  number  = {1},
  pages   = {29},
  year    = {2020},
  doi     = {10.3390/fluids5010029}
}

@article{Zhu2017,
  author  = {Zhu, Xiaojue and Stevens, Richard J. A. M. and Verzicco, Roberto and Lohse, Detlef},
  title   = {Roughness-Facilitated Local 1/2 Scaling Does Not Imply the Onset of the Ultimate Regime of Thermal Convection},
  journal = {Physical Review Letters},
  volume  = {119},
  number  = {15},
  pages   = {154501},
  year    = {2017},
  doi     = {10.1103/PhysRevLett.119.154501}
}

@article{Alben2017JFM,
  author  = {Alben, Silas},
  title   = {Optimal Convection Cooling Flows in General {2D} Geometries},
  journal = {Journal of Fluid Mechanics},
  volume  = {814},
  pages   = {484--509},
  year    = {2017},
  doi     = {10.1017/jfm.2017.35}
}

@article{vanErp2020,
  author  = {van Erp, R. and Soleimanzadeh, R. and Nela, L. and Kampitsis, G. and Matioli, E.},
  title   = {Co-designing Electronics with Microfluidics for More Sustainable Cooling},
  journal = {Nature},
  volume  = {585},
  number  = {7824},
  pages   = {211--216},
  year    = {2020},
  doi     = {10.1038/s41586-020-2666-1}
}

@article{Sobol1967,
  author  = {Sobol', I. M.},
  title   = {On the distribution of points in a cube and the approximate evaluation of integrals},
  journal = {USSR Computational Mathematics and Mathematical Physics},
  volume  = {7},
  number  = {4},
  pages   = {86--112},
  year    = {1967},
  doi     = {10.1016/0041-5553(67)90144-9}
}

@article{Owen1998,
  author  = {Owen, A. B.},
  title   = {Scrambling {Sobol'} and {Niederreiter--Xing} points},
  journal = {Journal of Complexity},
  volume  = {14},
  number  = {4},
  pages   = {466--489},
  year    = {1998},
  doi     = {10.1006/jcom.1998.0487}
}

\end{document}